\documentclass[12pt]{article}
\pdfoutput=1
\usepackage{draft}
\usepackage{multirow}

\begin{document}

\begin{center}

\hfill \\
\hfill \\
\vskip 1cm

\title{On the classification of defects
}

\author{Du Pei$^{1}$ and Pavel Putrov$^{2}$}

\address{$^{1}$Centre for Quantum Mathematics, University of Southern Denmark,\\ Campusvej 55, 5230 Odense, Denmark}

\address{$^{2}$The Abdus Salam International Centre for Theoretical Physics,\\ Strada Costiera 11, 34151 Trieste, Italy}

\vspace{5mm}

\end{center}

\begin{abstract} We classify defects in quantum field theory and quantum gravity according to how they respond to a change of structures on their normal bundles. For framings, the classification is in terms of the dual of the homotopy groups of spheres, which we study in detail. From this perspective, we give physical interpretations of various operations among the homotopy groups, such as compositions and Whitehead products. We also discuss the classification for weaker structures, such as spin and orientation, with or without internal symmetries, via finite-rank Thom spaces.
\end{abstract}

 \tableofcontents

\section{Introduction}

Defects and extended operators provide valuable insights into the dynamics of quantum systems. Renowned examples include Kondo's magnetic impurities~\cite{Kondo:1964nea}, Wilson and 't Hooft lines~\cite{PhysRevD.10.2445,THOOFT19781}, flux tubes~\cite{Abrikosov:1956sx,Nielsen:1973cs} and surface operators~\cite{gukov2008gauge,Gukov:2013zka}.

As this is their most important application, the study of defects has hitherto been very ``bulk-centric''---one often first fixes a bulk theory and then analyzes defects and extended operators in the theory. One drawback of such a perspective is that the classification is far from universal but instead highly depends on the description of the bulk. Indeed, for a certain bulk theory, one can talk about monopoles and instantons, while such terms might no longer make sense in a different theory where one can instead have cosmic strings and vortices.

In this work, we are interested in obtaining a universal classification, and our approach is by studying and classifying the ``universal part'' of the defect--bulk interaction: how the defect responds to a change of certain structure on its normal bundle. 

One such structure is called ``framing''---a trivialization of the normal bundle that tells us how it is isomorphic to the trivial vector bundle over the defect. As an example, for one-dimensional defects (particles) winding around a circle $S^1$ in spacetime, a framing can be roughly thought of as an identification of its tubular neighborhood with the standard solid torus. This is illustrated below, where the identification is not the most obvious one but involves a Dehn twist so that the two blue circles are identified:
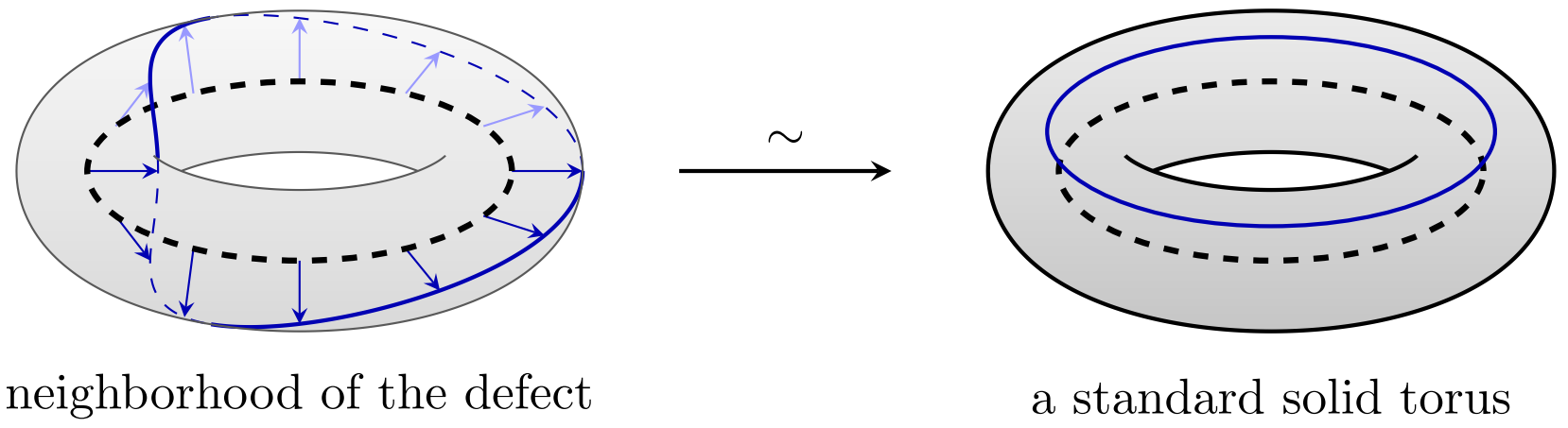
\begin{center}
\begin{tikzpicture}[>=stealth,scale=0.9]
\def\RR{1.65}\def\rr{0.55}\def\ca{0.4226}\def\sa{0.9063}\def\q{2.1445}%
\def\outerc{plot[domain=0:357.5,samples=144,smooth cycle,variable=\u]
    ({(\RR+\rr*cos(atan(\q*sin(\u))))*cos(\u)},{\ca*(\RR+\rr*cos(atan(\q*sin(\u))))*sin(\u)+\sa*\rr*sin(atan(\q*sin(\u)))})}%
\def\innerc#1#2{plot[domain=#1:#2,samples=60,smooth,variable=\u]
    ({(\RR-\rr*cos(atan(\q*sin(\u))))*cos(\u)},{\ca*(\RR-\rr*cos(atan(\q*sin(\u))))*sin(\u)-\sa*\rr*sin(atan(\q*sin(\u)))})}%
\def\innercl#1#2{-- plot[domain=#1:#2,samples=60,smooth,variable=\u]
    ({(\RR-\rr*cos(atan(\q*sin(\u))))*cos(\u)},{\ca*(\RR-\rr*cos(atan(\q*sin(\u))))*sin(\u)-\sa*\rr*sin(atan(\q*sin(\u)))})}%
\def\torusregion{\outerc \innerc{47.30}{132.70} \innercl{227.30}{312.70} -- cycle}%
\def\torusoutline#1{\draw[#1] \outerc; \draw[#1] \innerc{199.55}{340.45}; \draw[#1] \innerc{47.30}{132.70};}%
\def\rt{0.55}%
  \begin{scope}
    \shade[top color=gray!5,bottom color=gray!30,even odd rule] \torusregion;
    \draw[blue!70!black,dashed] plot[domain=176.00:248.75,samples=80,smooth,variable=\u] ({(\RR+\rt*cos((\u+0+51.566*sin(\u-180))))*cos(\u)},{\ca*(\RR+\rt*cos((\u+0+51.566*sin(\u-180))))*sin(\u)+\sa*\rt*sin((\u+0+51.566*sin(\u-180)))});
    \draw[blue!70!black,dashed] plot[domain=0.00:111.50,samples=80,smooth,variable=\u] ({(\RR+\rt*cos((\u+0+51.566*sin(\u-180))))*cos(\u)},{\ca*(\RR+\rt*cos((\u+0+51.566*sin(\u-180))))*sin(\u)+\sa*\rt*sin((\u+0+51.566*sin(\u-180)))});
    \draw[->,blue!70!black] ({\RR*cos(0)},{\ca*\RR*sin(0)}) -- ({(\RR+\rt*cos(-0.00))*cos(0)},{\ca*(\RR+\rt*cos(-0.00))*sin(0)+\sa*\rt*sin(-0.00)});
    \draw[->,blue!40] ({\RR*cos(30)},{\ca*\RR*sin(30)}) -- ({(\RR+\rt*cos(4.22))*cos(30)},{\ca*(\RR+\rt*cos(4.22))*sin(30)+\sa*\rt*sin(4.22)});
    \draw[->,blue!40] ({\RR*cos(60)},{\ca*\RR*sin(60)}) -- ({(\RR+\rt*cos(15.34))*cos(60)},{\ca*(\RR+\rt*cos(15.34))*sin(60)+\sa*\rt*sin(15.34)});
    \draw[->,blue!40] ({\RR*cos(90)},{\ca*\RR*sin(90)}) -- ({(\RR+\rt*cos(38.43))*cos(90)},{\ca*(\RR+\rt*cos(38.43))*sin(90)+\sa*\rt*sin(38.43)});
    \draw[->,blue!40] ({\RR*cos(120)},{\ca*\RR*sin(120)}) -- ({(\RR+\rt*cos(75.34))*cos(120)},{\ca*(\RR+\rt*cos(75.34))*sin(120)+\sa*\rt*sin(75.34)});
    \draw[->,blue!40] ({\RR*cos(150)},{\ca*\RR*sin(150)}) -- ({(\RR+\rt*cos(124.22))*cos(150)},{\ca*(\RR+\rt*cos(124.22))*sin(150)+\sa*\rt*sin(124.22)});
    \draw[->,blue!70!black] ({\RR*cos(180)},{\ca*\RR*sin(180)}) -- ({(\RR+\rt*cos(180.00))*cos(180)},{\ca*(\RR+\rt*cos(180.00))*sin(180)+\sa*\rt*sin(180.00)});
    \draw[->,blue!70!black] ({\RR*cos(210)},{\ca*\RR*sin(210)}) -- ({(\RR+\rt*cos(235.78))*cos(210)},{\ca*(\RR+\rt*cos(235.78))*sin(210)+\sa*\rt*sin(235.78)});
    \draw[->,blue!70!black] ({\RR*cos(240)},{\ca*\RR*sin(240)}) -- ({(\RR+\rt*cos(284.66))*cos(240)},{\ca*(\RR+\rt*cos(284.66))*sin(240)+\sa*\rt*sin(284.66)});
    \draw[->,blue!70!black] ({\RR*cos(270)},{\ca*\RR*sin(270)}) -- ({(\RR+\rt*cos(321.57))*cos(270)},{\ca*(\RR+\rt*cos(321.57))*sin(270)+\sa*\rt*sin(321.57)});
    \draw[->,blue!70!black] ({\RR*cos(300)},{\ca*\RR*sin(300)}) -- ({(\RR+\rt*cos(344.66))*cos(300)},{\ca*(\RR+\rt*cos(344.66))*sin(300)+\sa*\rt*sin(344.66)});
    \draw[->,blue!70!black] ({\RR*cos(330)},{\ca*\RR*sin(330)}) -- ({(\RR+\rt*cos(355.78))*cos(330)},{\ca*(\RR+\rt*cos(355.78))*sin(330)+\sa*\rt*sin(355.78)});
    \draw[very thick,dashed] (0,0) ellipse ({\RR} and {\ca*\RR});
    \draw[thick,blue!70!black] plot[domain=248.75:360.00,samples=80,smooth,variable=\u] ({(\RR+\rt*cos((\u+0+51.566*sin(\u-180))))*cos(\u)},{\ca*(\RR+\rt*cos((\u+0+51.566*sin(\u-180))))*sin(\u)+\sa*\rt*sin((\u+0+51.566*sin(\u-180)))});
    \draw[thick,blue!70!black] plot[domain=111.50:176.00,samples=80,smooth,variable=\u] ({(\RR+\rt*cos((\u+0+51.566*sin(\u-180))))*cos(\u)},{\ca*(\RR+\rt*cos((\u+0+51.566*sin(\u-180))))*sin(\u)+\sa*\rt*sin((\u+0+51.566*sin(\u-180)))});
    \torusoutline{gray!70!black}
    \node[font=\footnotesize] at (0,-1.75) {neighborhood of the defect};
  \end{scope}
  \draw[->,thick] (2.95,0) -- node[above,font=\footnotesize] {$\sim$} (4.6,0);
  \begin{scope}[xshift=7.55cm]
    \shade[top color=gray!15,bottom color=gray!45,even odd rule] \torusregion;
    \draw[very thick,dashed] (0,0) ellipse ({\RR} and {\ca*\RR});
    \draw[thick,blue!70!black] (0,{\sa*0.35*sin(75)}) ellipse ({\RR+0.35*cos(75)} and {\ca*(\RR+0.35*cos(75))});
    \torusoutline{thick}
    \node[font=\footnotesize] at (0,-1.75) {a standard solid torus};
  \end{scope}
\end{tikzpicture}
\end{center}

For a massive particle, its response to a change of framing would lead to a phase $e^{i\theta}$ where $\theta$ is the anyonic spin of the particle. In 4d or higher, $\theta$ has to be either $0$ or $\pi$, and the particle is respectively a boson or a fermion, while in 3d, the phase can be U(1)-valued, as the particle can be a genuine anyon, as illustrated below:
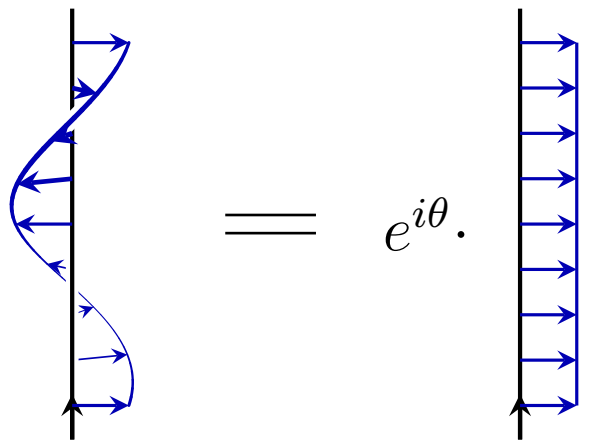
\begin{center}
\centering
\label{fig:framing}%
\begin{tikzpicture}[>=stealth,scale=0.75]
  \def\e{0.50}\def\h{1.60}\def\kx{0.376}\def\ky{0.137}
  \def\helix{plot[domain=\ta:\tb,samples=3,smooth,variable=\t] ({\e*(cos(180*(\t+1))+\kx*sin(180*(\t+1)))},{\h*\t+\ky*\e*sin(180*(\t+1))})}%
  \begin{scope}
    \foreach \i in {0,...,23} {\pgfmathsetmacro\ta{-1+\i/24}\pgfmathsetmacro\tb{-1+(\i+1)/24}\pgfmathsetmacro\lw{0.6-0.4*sin(90*(\ta+\tb)+180)}\draw[blue!70!black,line width=\lw pt,line cap=round] \helix;}
    \draw[->,blue!70!black,line width=0.32pt] (0,{\h*-0.75}) -- ({\e*(cos(45)+\kx*sin(45))},{\h*-0.75+\ky*\e*sin(45)});
    \draw[->,blue!70!black,line width=0.20pt] (0,{\h*-0.50}) -- ({\e*(cos(90)+\kx*sin(90))},{\h*-0.50+\ky*\e*sin(90)});
    \draw[->,blue!70!black,line width=0.32pt] (0,{\h*-0.25}) -- ({\e*(cos(135)+\kx*sin(135))},{\h*-0.25+\ky*\e*sin(135)});
    \draw[thick,preaction={draw=white,line width=2.4pt}] (0,{-\h-0.3}) -- (0,{\h+0.3});
    \draw[thick,->] (0,{-\h-0.3}) -- (0,{-\h+0.1});
    \draw[white,line width=3pt] plot[domain=0:1,samples=60,smooth,variable=\t] ({\e*(cos(180*(\t+1))+\kx*sin(180*(\t+1)))},{\h*\t+\ky*\e*sin(180*(\t+1))});
    \foreach \i in {0,...,23} {\pgfmathsetmacro\ta{0+\i/24}\pgfmathsetmacro\tb{0+(\i+1)/24}\pgfmathsetmacro\lw{0.6-0.4*sin(90*(\ta+\tb)+180)}\draw[blue!70!black,line width=\lw pt,line cap=round] \helix;}
    \draw[->,blue!70!black,line width=0.60pt] (0,{\h*-1.00}) -- ({\e*(cos(0)+\kx*sin(0))},{\h*-1.00+\ky*\e*sin(0)});
    \draw[->,blue!70!black,line width=0.60pt] (0,{\h*0.00}) -- ({\e*(cos(180)+\kx*sin(180))},{\h*0.00+\ky*\e*sin(180)});
    \draw[->,blue!70!black,line width=0.88pt] (0,{\h*0.25}) -- ({\e*(cos(225)+\kx*sin(225))},{\h*0.25+\ky*\e*sin(225)});
    \draw[->,blue!70!black,line width=1.00pt] (0,{\h*0.50}) -- ({\e*(cos(270)+\kx*sin(270))},{\h*0.50+\ky*\e*sin(270)});
    \draw[->,blue!70!black,line width=0.88pt] (0,{\h*0.75}) -- ({\e*(cos(315)+\kx*sin(315))},{\h*0.75+\ky*\e*sin(315)});
    \draw[->,blue!70!black,line width=0.60pt] (0,{\h*1.00}) -- ({\e*(cos(360)+\kx*sin(360))},{\h*1.00+\ky*\e*sin(360)});
  \end{scope}
  \draw[line width=0.5pt] (1.35,0.08) -- (2.15,0.08); \draw[line width=0.5pt] (1.35,-0.08) -- (2.15,-0.08);
  \node[anchor=east] at (3.7,0) {$e^{i\theta}\cdot$};
  \begin{scope}[xshift=3.95cm]
    \draw[thick] (0,{-\h-0.3}) -- (0,{\h+0.3});
    \draw[thick,->] (0,{-\h-0.3}) -- (0,{-\h+0.1});
    \draw[->,blue!70!black,line width=0.6pt] (0,{\h*-1.00}) -- (\e,{\h*-1.00});
    \draw[->,blue!70!black,line width=0.6pt] (0,{\h*-0.75}) -- (\e,{\h*-0.75});
    \draw[->,blue!70!black,line width=0.6pt] (0,{\h*-0.50}) -- (\e,{\h*-0.50});
    \draw[->,blue!70!black,line width=0.6pt] (0,{\h*-0.25}) -- (\e,{\h*-0.25});
    \draw[->,blue!70!black,line width=0.6pt] (0,{\h*0.00}) -- (\e,{\h*0.00});
    \draw[->,blue!70!black,line width=0.6pt] (0,{\h*0.25}) -- (\e,{\h*0.25});
    \draw[->,blue!70!black,line width=0.6pt] (0,{\h*0.50}) -- (\e,{\h*0.50});
    \draw[->,blue!70!black,line width=0.6pt] (0,{\h*0.75}) -- (\e,{\h*0.75});
    \draw[->,blue!70!black,line width=0.6pt] (0,{\h*1.00}) -- (\e,{\h*1.00});
    \draw[blue!70!black,line width=0.6pt] (\e,-\h) -- (\e,\h);
  \end{scope}
\end{tikzpicture}
\end{center}

The goal of this work is to generalize the boson-fermion-anyon trichotomy of particles to objects in quantum field theory and quantum gravity of arbitrary dimensions. 

We will interchangeably refer to these objects as defects or extended operators depending on the context. These two terms are often used in related but slightly different contexts, while what we will classify in a sense lives in the region where the two notions overlap, as illustrated below.
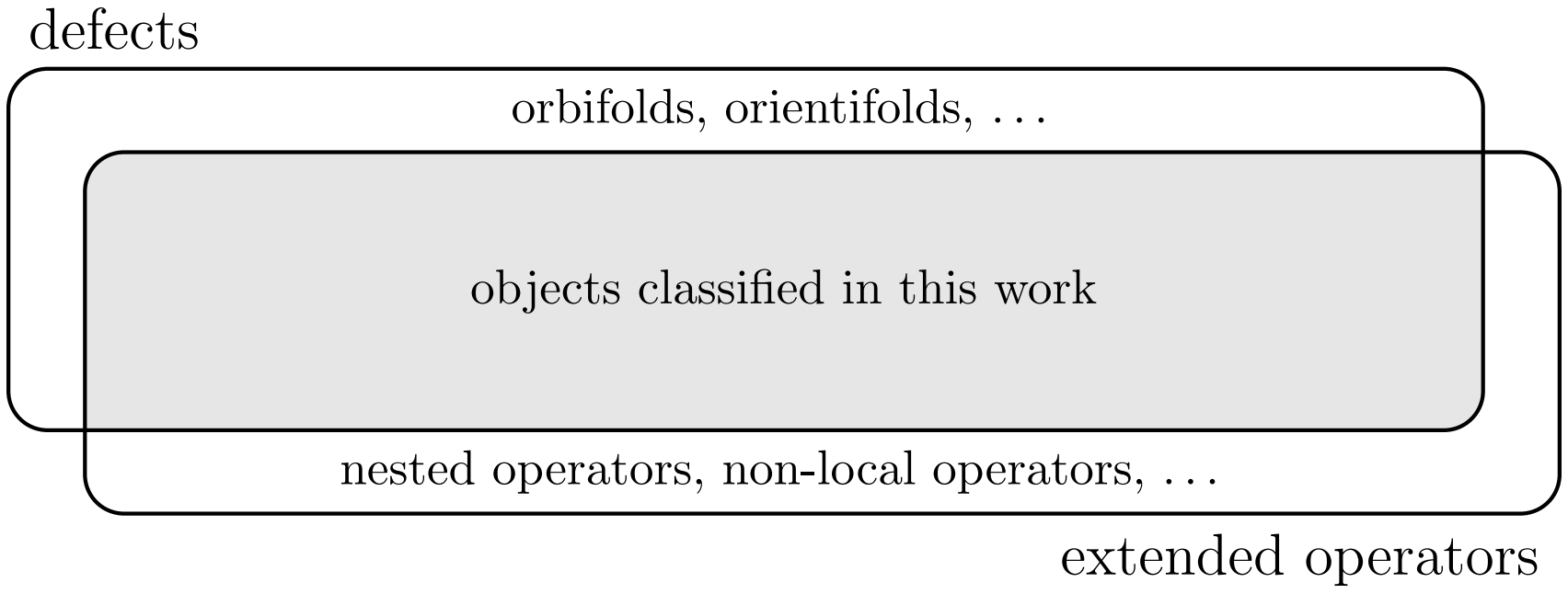
\begin{center}
\begin{tikzpicture}[rc/.style={rounded corners=8pt}]
  \def\W{10.60}\def\H{2.60}\def\dx{0.55}\def\dy{0.60}
  \begin{scope}
    \clip[rc] (0,\dy) rectangle (\W,\H+\dy);
    \fill[gray!20,rc] (\dx,0) rectangle (\W+\dx,\H);
  \end{scope}
  \draw[thick,rc] (0,\dy) rectangle (\W,\H+\dy);
  \draw[thick,rc] (\dx,0) rectangle (\W+\dx,\H);
  \node[anchor=south west] at (0,\H+\dy) {defects};
  \node[anchor=north east] at (\W+\dx,0) {extended operators};
  \node[font=\footnotesize] at ({(\W+\dx)/2},{\H+\dy/2}) {orbifolds, orientifolds, \ldots};
  \node[font=\footnotesize] at ({(\W+\dx)/2},{\dy/2}) {nested operators, non-local operators, \ldots};
  \node[font=\footnotesize] at ({(\W+\dx)/2},{(\H+\dy)/2}) {objects classified in this work};
\end{tikzpicture}
\end{center}

We often also refer to these objects as ``excitations,'' and the property that a defect/\allowbreak operator/\allowbreak excitation needs to obey for it to be subject to our classification will be discussed in more detail in Section~\ref{sec:assumptions}.

Throughout the paper, we will use $d$ for the dimension of the defect, $n$ for the dimension of the bulk, and $k:=n-d$ for the codimension, which is also the dimension of the normal bundle. As we will argue in Section~\ref{sec:assumptions} and discuss in greater detail in Section~\ref{sec:classification} (see also \cite[Sec.~3.5]{Gukov:2025dol}), framed defects are classified by the Pontryagin dual of the (unstable) homotopy groups of spheres. These groups for various dimensions and codimensions are summarized in Table~\ref{tab:spheres}.

\begin{table}[h]
\centering
\footnotesize
\begin{tikzpicture}[x=1.25cm,y=-0.6cm]
  \foreach \d/\a in {0/2,1/3,2/4,3/5,4/6,5/7,6/8,7/9,8/10,9/11}
    \fill[gray!15] (\a-0.5,\d-0.5) rectangle (11.5,\d+0.5);
  \foreach \n/\lo in {1/1,2/1,3/1,4/1,5/1,6/1,7/1,8/1,9/1,10/1,11/2} {
    \draw[densely dotted,gray!60!black] (\n+0.42,-0.42) -- (\lo,\n-\lo);
    \node[gray!60!black,anchor=south west,inner sep=0.5pt] at (\n+0.4,-0.5) {\scriptsize $n=\n$};
  }
  \foreach \n/\lo in {12/3,13/4,14/5,15/6,16/7,17/8,18/9,19/10,20/11} {
    \draw[densely dotted,gray!60!black] (11.42,\n-11.42) -- (\lo,\n-\lo);
    \node[gray!60!black,anchor=south west,inner sep=0.5pt] at (11.4,\n-11.4) {\scriptsize $n=\n$};
  }
  \node at (0,-1.5) {$d\,\backslash\, k$};
  \foreach \k in {1,...,11} \node at (\k,-1.5) {$\k$};
  \foreach \d in {0,...,9} \node at (0,\d) {$\d$};
  \draw (-0.55,-1.05) -- (11.5,-1.05);
  \draw (0.5,-1.95) -- (0.5,9.5);
  \node[fill=white,inner sep=1pt] at (1,0) {$\U(1)$}; \node[fill=gray!15,inner sep=1pt] at (2,0) {$\U(1)$}; \node[fill=gray!15,inner sep=1pt] at (3,0) {$\U(1)$}; \node[fill=gray!15,inner sep=1pt] at (4,0) {$\U(1)$}; \node[fill=gray!15,inner sep=1pt] at (5,0) {$\U(1)$}; \node[fill=gray!15,inner sep=1pt] at (6,0) {$\U(1)$}; \node[fill=gray!15,inner sep=1pt] at (7,0) {$\U(1)$}; \node[fill=gray!15,inner sep=1pt] at (8,0) {$\U(1)$}; \node[fill=gray!15,inner sep=1pt] at (9,0) {$\U(1)$}; \node[fill=gray!15,inner sep=1pt] at (10,0) {$\U(1)$}; \node[fill=gray!15,inner sep=1pt] at (11,0) {$\U(1)$};
  \node[fill=white,inner sep=1pt] at (1,1) {0}; \node[fill=white,inner sep=1pt] at (2,1) {$\U(1)$}; \node[fill=gray!15,inner sep=1pt] at (3,1) {$\bZ_2$}; \node[fill=gray!15,inner sep=1pt] at (4,1) {$\bZ_2$}; \node[fill=gray!15,inner sep=1pt] at (5,1) {$\bZ_2$}; \node[fill=gray!15,inner sep=1pt] at (6,1) {$\bZ_2$}; \node[fill=gray!15,inner sep=1pt] at (7,1) {$\bZ_2$}; \node[fill=gray!15,inner sep=1pt] at (8,1) {$\bZ_2$}; \node[fill=gray!15,inner sep=1pt] at (9,1) {$\bZ_2$}; \node[fill=gray!15,inner sep=1pt] at (10,1) {$\bZ_2$}; \node[fill=gray!15,inner sep=1pt] at (11,1) {$\bZ_2$};
  \node[fill=white,inner sep=1pt] at (1,2) {0}; \node[fill=white,inner sep=1pt] at (2,2) {$\bZ_2$}; \node[fill=white,inner sep=1pt] at (3,2) {$\bZ_2$}; \node[fill=gray!15,inner sep=1pt] at (4,2) {$\bZ_2$}; \node[fill=gray!15,inner sep=1pt] at (5,2) {$\bZ_2$}; \node[fill=gray!15,inner sep=1pt] at (6,2) {$\bZ_2$}; \node[fill=gray!15,inner sep=1pt] at (7,2) {$\bZ_2$}; \node[fill=gray!15,inner sep=1pt] at (8,2) {$\bZ_2$}; \node[fill=gray!15,inner sep=1pt] at (9,2) {$\bZ_2$}; \node[fill=gray!15,inner sep=1pt] at (10,2) {$\bZ_2$}; \node[fill=gray!15,inner sep=1pt] at (11,2) {$\bZ_2$};
  \node[fill=white,inner sep=1pt] at (1,3) {0}; \node[fill=white,inner sep=1pt] at (2,3) {$\bZ_2$}; \node[fill=white,inner sep=1pt] at (3,3) {$\bZ_{12}$}; \node[fill=white,inner sep=1pt] at (4,3) {$\U(1){\times}\bZ_{12}$}; \node[fill=gray!15,inner sep=1pt] at (5,3) {$\bZ_{24}$}; \node[fill=gray!15,inner sep=1pt] at (6,3) {$\bZ_{24}$}; \node[fill=gray!15,inner sep=1pt] at (7,3) {$\bZ_{24}$}; \node[fill=gray!15,inner sep=1pt] at (8,3) {$\bZ_{24}$}; \node[fill=gray!15,inner sep=1pt] at (9,3) {$\bZ_{24}$}; \node[fill=gray!15,inner sep=1pt] at (10,3) {$\bZ_{24}$}; \node[fill=gray!15,inner sep=1pt] at (11,3) {$\bZ_{24}$};
  \node[fill=white,inner sep=1pt] at (1,4) {0}; \node[fill=white,inner sep=1pt] at (2,4) {$\bZ_{12}$}; \node[fill=white,inner sep=1pt] at (3,4) {$\bZ_2$}; \node[fill=white,inner sep=1pt] at (4,4) {$\bZ_2^2$}; \node[fill=white,inner sep=1pt] at (5,4) {$\bZ_2$}; \node[fill=gray!15,inner sep=1pt] at (6,4) {$0$}; \node[fill=gray!15,inner sep=1pt] at (7,4) {0}; \node[fill=gray!15,inner sep=1pt] at (8,4) {0}; \node[fill=gray!15,inner sep=1pt] at (9,4) {0}; \node[fill=gray!15,inner sep=1pt] at (10,4) {0}; \node[fill=gray!15,inner sep=1pt] at (11,4) {0};
  \node[fill=white,inner sep=1pt] at (1,5) {0}; \node[fill=white,inner sep=1pt] at (2,5) {$\bZ_2$}; \node[fill=white,inner sep=1pt] at (3,5) {$\bZ_2$}; \node[fill=white,inner sep=1pt] at (4,5) {$\bZ_2^2$}; \node[fill=white,inner sep=1pt] at (5,5) {$\bZ_2$}; \node[fill=white,inner sep=1pt] at (6,5) {$\U(1)$}; \node[fill=gray!15,inner sep=1pt] at (7,5) {0}; \node[fill=gray!15,inner sep=1pt] at (8,5) {0}; \node[fill=gray!15,inner sep=1pt] at (9,5) {0}; \node[fill=gray!15,inner sep=1pt] at (10,5) {0}; \node[fill=gray!15,inner sep=1pt] at (11,5) {0};
  \node[fill=white,inner sep=1pt] at (1,6) {0}; \node[fill=white,inner sep=1pt] at (2,6) {$\bZ_2$}; \node[fill=white,inner sep=1pt] at (3,6) {$\bZ_3$}; \node[fill=white,inner sep=1pt] at (4,6) {$\bZ_{24}{\times}\bZ_3$}; \node[fill=white,inner sep=1pt] at (5,6) {$\bZ_2$}; \node[fill=white,inner sep=1pt] at (6,6) {$\bZ_2$}; \node[fill=white,inner sep=1pt] at (7,6) {$\bZ_2$}; \node[fill=gray!15,inner sep=1pt] at (8,6) {$\bZ_2$}; \node[fill=gray!15,inner sep=1pt] at (9,6) {$\bZ_2$}; \node[fill=gray!15,inner sep=1pt] at (10,6) {$\bZ_2$}; \node[fill=gray!15,inner sep=1pt] at (11,6) {$\bZ_2$};
  \node[fill=white,inner sep=1pt] at (1,7) {0}; \node[fill=white,inner sep=1pt] at (2,7) {$\bZ_3$}; \node[fill=white,inner sep=1pt] at (3,7) {$\bZ_{15}$}; \node[fill=white,inner sep=1pt] at (4,7) {$\bZ_{15}$}; \node[fill=white,inner sep=1pt] at (5,7) {$\bZ_{30}$}; \node[fill=white,inner sep=1pt] at (6,7) {$\bZ_{60}$}; \node[fill=white,inner sep=1pt] at (7,7) {$\bZ_{120}$}; \node[fill=white,inner sep=1pt] at (8,7) {$\U(1){\times}\bZ_{120}$}; \node[fill=gray!15,inner sep=1pt] at (9,7) {$\bZ_{240}$}; \node[fill=gray!15,inner sep=1pt] at (10,7) {$\bZ_{240}$}; \node[fill=gray!15,inner sep=1pt] at (11,7) {$\bZ_{240}$};
  \node[fill=white,inner sep=1pt] at (1,8) {0}; \node[fill=white,inner sep=1pt] at (2,8) {$\bZ_{15}$}; \node[fill=white,inner sep=1pt] at (3,8) {$\bZ_2$}; \node[fill=white,inner sep=1pt] at (4,8) {$\bZ_2$}; \node[fill=white,inner sep=1pt] at (5,8) {$\bZ_2$}; \node[fill=white,inner sep=1pt] at (6,8) {$\bZ_{24}{\times}\bZ_2$}; \node[fill=white,inner sep=1pt] at (7,8) {$\bZ_2^3$}; \node[fill=white,inner sep=1pt] at (8,8) {$\bZ_2^4$}; \node[fill=white,inner sep=1pt] at (9,8) {$\bZ_2^3$}; \node[fill=gray!15,inner sep=1pt] at (10,8) {$\bZ_2^2$}; \node[fill=gray!15,inner sep=1pt] at (11,8) {$\bZ_2^2$};
  \node[fill=white,inner sep=1pt] at (1,9) {0}; \node[fill=white,inner sep=1pt] at (2,9) {$\bZ_2$}; \node[fill=white,inner sep=1pt] at (3,9) {$\bZ_2^2$}; \node[fill=white,inner sep=1pt] at (4,9) {$\bZ_2^3$}; \node[fill=white,inner sep=1pt] at (5,9) {$\bZ_2^3$}; \node[fill=white,inner sep=1pt] at (6,9) {$\bZ_2^3$}; \node[fill=white,inner sep=1pt] at (7,9) {$\bZ_2^4$}; \node[fill=white,inner sep=1pt] at (8,9) {$\bZ_2^5$}; \node[fill=white,inner sep=1pt] at (9,9) {$\bZ_2^4$}; \node[fill=white,inner sep=1pt] at (10,9) {$\U(1){\times}\bZ_2^3$}; \node[fill=gray!15,inner sep=1pt] at (11,9) {$\bZ_2^3$};
\end{tikzpicture}
\caption{Classification of $d$-dimensional framed defects of codimension $k$ by $\Omega^{\Fr}_d(S^n)^\vee=\pi_{d+k}(S^k)^\vee$. Dotted lines join the entries with the same dimension $n=d+k$. Shaded entries are in the stable range $k\ge d+2$, where they are the duals of the stable homotopy groups $\pi_d(\bS)$.}
\label{tab:spheres}
\end{table}

The ring of homotopy groups of spheres has intricate algebraic structures, such as smash products, compositions and Whitehead products, which we will connect with the rich physics of defects in Section~\ref{sec:structures}.

Framing is the strongest possible structure, and one can also consider weaker structures on the normal bundle. In Section~\ref{sec:generalizations} we replace framing with structures such as orientation or spin (which are associated with trivializations of stable characteristic classes) and argue that the classification will then be given by the Pontryagin dual of the homotopy groups of certain finite-rank Thom spaces. This choice allows one to induce a tangential structure on the defect from that of the ambient space. A different generalization, considered in \cite{porciani2023framing}, would be replacing the framing with a choice of $r\leq k$ linearly independent sections of the normal bundle, with the framing recovered at $r=k$. The latter is natural from the point of view of regularization of the path integral of a quantum field theory with the defect being the support of the source. In particular, for a theory with a quadratic action and no interaction terms one can expect that a choice of a single non-vanishing section is sufficient, as it allows one to separate the defect support into two copies, which regularizes the value of the propagator between two points on the defect. We do not pursue this latter generalization in this paper.

In the same section, we also consider more general $G$-structures on the normal bundle, and classify defects with symmetries (either internal or spacetime symmetries, e.g.~defects with Pin$^\pm$-structures). These are summarized in Table~\ref{tab:structures}. Many of the relevant homotopy groups do not seem to be available in the literature, and we computed them with AI coding agents. More details can be found in \cite{Note}.

\begin{table}[ht]
\centering
\small
\begin{tabular}{c|c|cccccc|c}
$d$ & $k$ & O & SO & Spin & Pin$^+$ & Pin$^-$ & Spin$^c$ & framing\\\hline
$0$ & $\ge1$ & $\bZ_2$ & $\U(1)$ & $\U(1)$ & $\bZ_2$ & $\bZ_2$ & $\U(1)$ & $\U(1)$\\\hline
 & $1$ & 0 & 0 & $(\bZ_2^{\bZ})^\vee$ & $\bZ_2$ & $\bZ_2$ & 0 & 0\\
$1$ & $2$ & 0 & 0 & $\bZ_2$ & 0 & $\bZ_2$ & 0 & $\U(1)$\\
 & $\ge3$ & 0 & 0 & $\bZ_2$ & 0 & $\bZ_2$ & 0 & $\bZ_2$\\\hline
\rule{0pt}{2.9ex} & $1$ & 0 & 0 & \raisebox{-0.6ex}{$(\bZ_2^{\bZ}\oplus\bZ_2^{\binom{\bZ}{2}})^\vee$} & $\bZ_2$ & $\bZ_2$ & $(\bZ^{\bZ})^\vee$ & 0\\
 $2$& $2$ & $\U(1)$ & 0 & $\bZ_2$ & $\U(1)\times\bZ_2$ & $\U(1)\times\bZ_4$ & $\U(1)$ & $\bZ_2$\\
 & $\ge3$ & $\bZ_2$ & 0 & $\bZ_2$ & $\bZ_2$ & $\bZ_8$ & $\U(1)$ & $\bZ_2$\\\hline
 & $1$ & 0 & 0 & $C^\vee$ & $\bZ_4$ & $\bZ_4$ & 0 & 0\\
 & $2$ & $\bZ_2$ & 0 & $\bZ_8$ & $\bZ_2\times\bZ_4$ & $\bZ_2^4$ & 0 & $\bZ_2$\\
 $3$& $3$ & 0 & 0 & 0 & $\bZ_2$ & $\bZ_2$ & 0 & $\bZ_{12}$\\
 & $4$ & 0 & 0 & 0 & $\bZ_2$ & 0 & 0 & $\U(1)\times\bZ_{12}$\\
 & $\ge5$ & 0 & 0 & 0 & $\bZ_2$ & 0 & 0 & $\bZ_{24}$
\end{tabular}
\caption{Classification of defects with a normal $G$-structure via the Pontryagin duals of the homotopy groups of the rank-$k$ Thom spaces of normal $G$-structures. The last row for each $d$ gives the stable groups. The column ``framing'' repeats Table~\ref{tab:spheres} for reference. Pin$^\pm$ refers to the structure induced on the tangent bundle (a normal Pin$^\mp(k)$-structure). In the table, the duals of $\bZ_2^{\bZ}$ and $\bZ^{\bZ}$ are the infinite products of copies of $\bZ_2$, respectively $\U(1)$, one for each integer, and for the dual of $\bZ_2^{\binom{\bZ}{2}}$ we have one copy of $\bZ_2$ for each pair of integers $i<j$, while $C=\bZ_4^{\bZ}\oplus\bZ_4^{\binom{\bZ}{2}}\oplus\bZ_2^{\mathcal B_3}$, with $\mathcal B_3=\{(i,j,k)\in\bZ^3\,|\,i<j,\ i\le k\}$ consisting of triples of integers.
An extended table also covering other structures is in \cite{Note}. Note that the groups $\bZ_m^{S}$ for fixed $m$ and different countably infinite $S$ are all isomorphic (and similarly for $\bZ^{S}$). Particular choices of $S$ here and in other parts of the paper correspond to natural collections of generators.}
\label{tab:structures}
\end{table}

In Section~\ref{sec:applications}, we discuss some possible applications, both in physics and in mathematics, and some future directions.

\section{Assumptions}\label{sec:assumptions}

As what can be viewed as ``objects'' in a quantum theory is not at all universally agreed upon, to have any meaningful classification, one needs to first make precise what we will actually study in this work. In fact, our classification scheme relies on several assumptions that exclude certain objects (such as orientifolds in string theory). The most important ones are the following.

\subsection{Weak coupling}

By weak coupling, we mean that it is possible to separate the degrees of freedom on the object and the bulk, and the combined system can be regarded as a coupled defect--bulk system. 

One example is the electron in the Standard Model, whose world-line action contains the following bulk coupling term
\begin{equation}
    e\int A+\ldots
\end{equation}
Here, the action makes sense for arbitrary values of the coupling $e$ (the inverse of which also appears as the coefficient in the $\U(1)$ gauge transformation of $A$, $A\to A+e^{-1}d\lambda$ with $\lambda\sim\lambda+2\pi$), so ``weak coupling'' in this case is a slight misnomer. 

This condition is often implicit when discussing defects, but there are some notable exceptions, where one cannot expect to have a well-behaved defect--bulk coupling:

\begin{itemize}
    \item Orbifold singularities in spacetime. These are often expected to be well defined as defects in QFT and QG, but do not admit a weak coupling limit.
    \item Orientifolds in string theory. This is related to the previous case, and similarly it is expected that orientifolds themselves do not have any world-volume degrees of freedom.
    \item Certain operators in strongly coupled limits where they proliferate. Related to this are excitations that become unstable with average life-time approaching zero. 
    \item Confined excitations. Examples include quarks in the Standard Model at low energy, which do not have a well-defined coupling with the bulk $\U(1)$ electric-magnetic gauge fields, as their electric charges are not properly quantized. On the other hand, it becomes allowed at high energy as the hypercharges of quarks are properly quantized (even though often conventionally written in terms of fractional numbers).
    \item Operators that can only live on the boundary of other operators (i.e.~nested operators). This would include those with ``fractional'' charges. For example, in QED this excludes the creation and annihilation operators for the electron and, in QCD,  't Hooft lines with non-integral monopole charge.
\end{itemize}

If, furthermore, the world-volume theory is described by a path integral---an assumption that is convenient but we don't really need---we have then
\begin{equation}
    Z[\Phi]=\int D\phi\, e^{iS[\phi,\Phi]}
    \label{defect-p-f}
\end{equation}
where $\phi$ is a field defined on the defect and agnostic to the bulk, while $\Phi$ is coupled to the bulk. 

How could this path integral, which we refer to below as the \textit{defect partition function}, depend on $\Phi$?

\subsection{SPTs from superselection sectors}
\label{sec:framed-spt}

While for different defects, the relevant $\Phi$ can be very different, there are some universal parts. One is the ``sigma field''
\begin{equation}
    \sigma: \quad M\longrightarrow X
\end{equation}
giving the embedding of the world volume $M$ into the spacetime manifold $X$.\footnote{Although we will not pursue it in greater depth in this work, one can consider more general maps. Then at loci where it fails to be an embedding or even an immersion, there can be additional data needed to specify the defect, and these defects-in-defect can also have interesting classifications.} The sigma field also pulls back the metric on $X$ to give one on $M$, which the world volume theory in general can depend on. While we will discuss generalizations with $X$ being non-trivial later, for most of the time we will consider the case of $M\simeq \bR^d\subset X\simeq \bR^n$, often with the infinity added so that $M$ is actually $\bR^d\cup\{\infty\}\simeq S^d$. One reason for this is that we are first looking for ``local'' classifications that are independent of the choice of $M$ and $X$.

After freezing the sigma field and hence the metric, the defect theory can still depend on some additional bulk fields that specify certain structures on the (stable) tangent and normal bundle. The familiar example is that the defect partition function of an electron on $S^1$ would take the form $\sim (-1)^s\cdot e^{-2\pi r(S^1)}$ where $s=0,1$ is a choice of spin structure on $S^1$. 

We will start with one of the strongest possible structures---the framing of the normal bundle $\nu\simeq \underline{\bR}^{k}$, as it often determines weaker structures. In particular, such a normal framing gives a framing of the stable tangent bundle (hence orientation, spin, stable string structures, etc.), as the sum of the normal and tangent bundle is the trivial bundle $TX\simeq T\bR^n$. We remark that the existence of a normal framing is not automatic, and can fail in sufficiently high dimensions even if the ambient space is $\bR^n$ and the defect support is orientable. As a counterexample one can take $n=7$ and $M\simeq \CP^2$ (so that $d=4$), which has non-vanishing second Stiefel--Whitney class $w_2(TM)\in H^2(M,\bZ_2)$ and thus a non-trivial stable tangent bundle.

One can then ask about what happens to the defect theory when such a framing is changed. As the choices of framing on $M\simeq S^d$ form a torsor over the group $[M,\SO(k)]\simeq\pi_d(\SO(k))$, the simplest possibility is to have 
\begin{equation}\label{Zcharacter}
    Z[\gamma']=\chi(\gamma'-\gamma)\cdot Z[\gamma]
\end{equation}
with $\gamma,\gamma'\in \Fr(\nu)$ and $\chi\in \pi_d(\SO(k))^\vee$ a character of $\pi_d(\SO(k))$. This might not be the case in general, as $Z[\gamma]$ can have a more interesting dependence on $\gamma$. However, at low energy, one expects that it is always possible to project out different charge sectors and decompose the defect as the composite of simple defects, each of which satisfies \eqref{Zcharacter}.

At the level of the defect partition function, for each character $\chi$, the subsector is constructed via
\begin{equation}\label{ZProject}
    Z_\chi[\gamma]=\frac{1}{|\Fr(\nu)|}\sum_{\delta\in \Fr(\nu)} \chi(\gamma-\delta)\cdot Z[\delta].
\end{equation}
This is well defined when $\pi_d(\SO(k))$ is finite, while, for infinite groups such as $\bZ$, it is understood either with a regularization or as the decomposition into the sectors labeled by characters.

From now on, we will consider such simple defects, and we will further assume that the dependence of $Z[\gamma]$ on the framing is captured by a ``framed SPT in $X$.'' By this we mean an invertible topological field theory defined on the bordism category of framed submanifolds of $X$. Namely, let $X=\bR^{n-1}\times \bR$, with the last factor playing the role of time (the case of a general $X$ is similar, with the time slices replaced by hypersurfaces in $X$). The objects of the category are closed $(d-1)$-dimensional submanifolds of a time slice $\bR^{n-1}$ equipped with a framing of the normal bundle. A morphism is a compact $d$-dimensional submanifold of $\bR^{n-1}\times [t_0,t_1]$, again with a framing of the normal bundle, interpolating between two such objects. A framed SPT assigns a one-dimensional vector space to each object and an invertible linear map to each morphism, in a way compatible with gluing. In particular, it assigns a number $Z[M,\gamma]$ to a closed $M\subset X$ with a normal framing $\gamma$. We also assume that the framed SPT is reflection positive, as is the case for a defect in a unitary theory. Here a reflection of $X$ acts on a framed submanifold together with its framing.

Note that such a theory is local with respect to cutting the spacetime $X$ together with the defect, but in general not with respect to cutting the world volume $M$ alone. In other words, in general it is not an invertible QFT on $M$ in which the normal framing plays the role of a background field, in the way a principal $G$-bundle with a connection does for a $G$-SPT. As we explain in Section~\ref{sec:framed-spt-classification}, it reduces to such a theory only in special cases. In this setting the classification of defects becomes a classification of framed SPTs. The difference with the classification via characters of $\pi_d(\SO(k))$ is that we are allowed to have a topologically non-trivial $M$ and to change its topology.

One can again try to justify this assumption in a way analogous to \eqref{ZProject}, but it would then involve summations over different cobordism classes which become harder to control. Therefore, we will simply treat it as an assumption. Notice that this is only reasonable if the defect theory is gapped, which we also assume throughout this paper.

\subsection{Classification of invertible theories}
\label{sec:framed-spt-classification}

The final major assumption is that such ``framed SPTs'' are, in a style similar to the classification of other types of SPTs (see e.g.~\cite{Gu:2009dr,fidkowski2011topological,Kapustin:2014tfa,Kapustin:2014dxa,Freed:2016rqq,Yonekura:2018ufj}), classified by the Pontryagin dual of cobordism groups, but now of framed submanifolds in $S^n$, $\Omega^{\Fr}_d(S^n)$,\footnote{\label{fn:euler}Notice that here, in the infrared limit, ``deformations'' should be restricted to the Euler counter-terms $\lambda^{\chi(M)}$ with $\lambda\in\bR_+$, similarly to the usual case \cite{Freed:2016rqq,Yonekura:2018ufj}.
Such terms can be fixed by requiring the defect partition function on $S^d$ with the normal framing from the standard embedding $S^d\subset S^n$ to be 1. Note that reflection positivity already requires this partition function to be positive, since the standard $S^d$ is obtained by gluing a hemisphere with its mirror image. This excludes, for example, the theory with the framing-independent partition function $(-1)^{\chi^*(M)}$ for odd $d$, where $\chi^*(M):=\sum_{i=0}^{(d-1)/2}\dim H_i(M,\bZ_2) \mod 2$ is the Kervaire semi-characteristic \cite{kervaire1956courbure}. We will elaborate on this later after seeing some examples. We also restrict ourselves to purely topological invertible theories. This results in classification by the Pontryagin dual group, as in \cite{Yonekura:2018ufj}, instead of the Anderson dual as in \cite{Freed:2016rqq} (the two agree when the relevant bordism groups are finite).}
\begin{equation}\label{FSPTClass}
    \{\text{framed SPT with $n$-dimensional bulk}\}/\text{deformations} \; \simeq \; \Omega^{\Fr}_d(S^n)^\vee:=\Hom\left(\Omega^{\Fr}_d(S^n),\U(1)\right).
\end{equation}
Namely, the partition function of a framed SPT on a closed $M\subset S^n$ with a normal framing $\gamma$ is an invariant of framed cobordism,
\begin{equation}\label{FSPTPartitionFunction}
    Z[M,\gamma]=\chi([M,\gamma]),\qquad \chi\in \Omega^{\Fr}_d(S^n)^\vee,
\end{equation}
and the character $\chi$ labels the deformation class of the framed SPT.

From a mathematical point of view, \eqref{FSPTClass} is closely related to the results of \cite{galatius2009homotopy,galatius2010monoids,randal2011embedded} on the homotopy type of the classifying space of the category of embedded bordisms. Those results are formulated for manifolds with a tangential structure, and we expect an analogous statement to hold for submanifolds of $\bR^n$ with a normal framing.

In general, the value \eqref{FSPTPartitionFunction} cannot be produced by a theory on the world volume $M$ alone. For example, when $M$ has multiple connected components, it can depend on their linking. What a theory on $M$ coupled to the normal framing can capture is the response to the change of framing for a fixed support $M$, that is the ratios $Z[M,\gamma]/Z[M,\gamma_0]$. A framed SPT reduces to an invertible QFT on $M$, depending on the embedding only through the stable tangential framing of $M$ induced by $\gamma$, when $\chi$ factors through the stable homotopy group $\pi_d(\bS)$. Namely, the stabilization map $\pi_n(S^k)\to\pi_d(\bS)$ sends $[M,\gamma]$ to the bordism class of $M$ with this stable framing, and a character of $\pi_d(\bS)$ is the partition function of an invertible theory of stably framed $d$-manifolds (cf.~\cite{Freed:2016rqq,Yonekura:2018ufj}). Otherwise, the dependence of \eqref{FSPTPartitionFunction} on the embedding of $M$ has to be supplied by the bulk. In most of the examples with $d>0$ considered in Section~\ref{sec:classification} the ratios determine $\chi$ uniquely.

By the Pontryagin--Thom construction, the set of cobordism classes of framed submanifolds in $X$ is given by the $k$-th cohomotopy set of $X$,
\begin{equation}
    \Omega^{\Fr}_d(X)\simeq [X,S^k].
\end{equation}
When $X=\bR^n\cup \{\infty\}\simeq S^n$, this becomes the homotopy group $\pi_n(S^k)$, which we will examine more closely in the next section. Before that we will give some remarks.

The classification by characters of $\pi_d(\SO(k))$ is related to the one above via the $J$-homomorphism, 
\begin{equation}
    J:\quad \pi_d(\O(k))\longrightarrow \pi_{n}(S^{k}),
\end{equation}
which is a group homomorphism for $d>0$ (the degenerate case $d=0$ is discussed in the next section). Therefore, one has the reduction
\begin{equation}\label{ClassReduct}
    \pi_{n}(S^{k})^\vee \longrightarrow \pi_d(\O(k))^\vee .
\end{equation}

One might conclude from the map above that the classification of $\pi_{n}(S^{k})^\vee$ is ``better,'' as it captures more information. However, the two sides should be understood as different classifications for different types of objects---$\pi_{n}(S^{k})^\vee$ classifies ``light'' (but still massive) defects in the theory that can undergo topological changes (more like excitations or dynamical objects), whereas $\pi_d(\O(k))^\vee$ classifies ``heavy'' defects where such changes are not allowed. 

Notice that \eqref{ClassReduct} is in general neither surjective nor injective, therefore allowing and disallowing such topological changes could both lead to richer types of defects.

\section{Classification}\label{sec:classification}
In this section we go through the groups $\pi_n(S^k)$ in low dimensions and, for the elements of $\pi_n(S^k)^\vee$, describe the response of the corresponding framed SPTs (in the sense of Section~\ref{sec:framed-spt}) to the change of framing for a fixed support $M$. In most, but not all, cases this response distinguishes all the elements of $\pi_n(S^k)^\vee$ (cf.~the remark below \eqref{FSPTClass}). Note that in general (specifically when the corresponding character does not factor through the stable homotopy group) this does not provide the full partition function \eqref{FSPTPartitionFunction} of the framed SPT, that is the value of the character on the class of the framed defect in $\pi_n(S^k)$. In particular, if there are multiple connected components, in general there is also a contribution from the linking of components, which, in a quantum field theory, must be realized via the bulk propagation. We leave the corresponding stronger realization problem to future work. We expect that (higher) gauge theories, with continuous or finite gauge groups and different topological terms, are sufficient, the defects being generalized electric and magnetic operators.

\subsection{Point operators}
For a point operator, we have $d=0$, which seems trivial but on the other hand is also very special, due to the fact that the zeroth homotopy group behaves differently compared to higher ones. Therefore we will treat it first. 

The defect partition function for a point defect is a number, $Z\in\bC$. If one inserts a collection of such defects in the bulk and keeps them well separated, by the assumption that they are coupled weakly to the bulk, one expects that the correlation function is multiplied by $Z^n$.

The choice of framing for each individual defect is still non-trivial, but now simply becomes the orientation of the normal bundle, with the two choices acted upon by $\pi_0(\O)\simeq \bZ_2$. Notice that this homotopy group under
\begin{equation}
    J:\quad \pi_d(\O(k))\longrightarrow \pi_{n}(S^{k})
\end{equation}
is mapped to $\{\pm1\}\subset \pi_n(S^n)\simeq \bZ$, where the $J$-homomorphism actually fails to be a group homomorphism, causing the two classifications to be quite different.

For the classification by cohomotopy groups, we would allow two operators with opposite orientations to cancel each other, which is the only type of topological change for 0-dimensional objects. This forces $Z$ to be non-zero, and the defect partition function for a point with negative orientation to be $Z^{-1}$. For a point defect in a unitary theory, one should also have $Z(-\mathrm{pt})=\overline{Z(\mathrm{pt})}$ by reflection positivity (the Euclidean version of unitarity). Combined with $Z(-\mathrm{pt})=Z^{-1}$ this forces $Z$ to be U(1)-valued, thus recovering the classification by $\pi_n(S^n)^\vee=\U(1)$.\footnote{\label{fn:point}Notice that $Z(-\mathrm{pt})=Z^{-1}$ doesn't have to be put in by hand. As explained in Footnote~\ref{fn:euler}, we allow a deformation by an Euler term, which for the present case is given by \[Z({\rm pt})\mapsto \lambda \cdot Z({\rm pt})\] with $\lambda\in\bR_+$ a positive real number. This can always deform $Z$ to be U(1)-valued, and then, combined with reflection positivity, we have $Z(-\mathrm{pt})=Z^*=Z^{-1}$. Equivalently, we pick a representative of the deformation class of 0d invertible framed SPT by requiring the defect partition function on $S^0$ to be 1. Then $Z(S^0)=ZZ^*=1$ will demand that $Z$ is a phase. Notice that what is not allowed here is a deformation that changes the phase of $Z$---such a deformation is not by an Euler term but a ``theta angle.''}

Although in general we assume $n>0$, here we are allowed to have $n=0$, and $\pi_0(S^0)=\{0,1\}$ can be identified with $S^0$ itself, which is a set as opposed to a group. Still, the Pontryagin--Thom isomorphism applies in this special case, and the two elements are identified with the empty submanifold of $X\simeq *$ and $X$ itself. 

As it is no longer a group, there is no reason for $Z$ to be invertible or of unit norm. Instead, it can be a general complex number, and each such $Z$ gives a ``representation'' of $\pi_0(S^0)$. This naturally becomes a representation of the monoid $\bZ_{\ge 0}$, which describes what happens if one stacks the same point operator multiple times in a non-interacting manner---one simply gets powers of $Z$.

The suspension map 
\begin{equation}
    \pi_0(S^0)\longrightarrow \pi_1(S^1)
\end{equation}
still exists, but it ceases to be a group homomorphism and instead hits only the $0$ and $1$ in $\pi_1(S^1)\simeq \bZ$. Nonetheless one can pull back a character of the latter, which classifies point operators in the 0d theory obtained from point operators in a 1d theory on a circle.

After dealing with this degenerate case, we will assume from now on that $n>d>0$.\footnote{Another degenerate case this avoids is that of ``space-time filling objects'' with $d=n$. They can hardly be called objects or defects in the theory as they would change the theory. The relevant homotopy group is $\pi_n(S^0)=0$ so the classification in terms of normal framing is trivial---expected from the fact that there are no normal directions left. Also notice that, to actually get a space-filling object, one should really add a disjoint base point to the space time $X$. Denoting the result by $X_+$, the set $[X_+,S^0]\simeq \{0,1\}^{\pi_0(X)}$ exactly gives the information about which connected components of $X$ support the spacetime-filling object.} This, in particular, ensures that the homotopy groups are genuinely groups and various maps are group homomorphisms.

\subsection{Line operators}

For line operators, one has $d=1$ and $k=n-1$. Therefore, we have three cases
\begin{equation}
    \pi_n(S^{k})= \begin{cases}0,&n=1,2;\\
    \bZ,& n=3;\\
    \bZ_2,&  n>3.\\
    \end{cases}
\end{equation}
\subsubsection*{Stable range}

In the stable range $n>3$, the $\bZ_2$ corresponds to changing the spin structure on the world line, and its two characters given by the trivial and the sign representation respectively correspond to bosons and fermions. 

The defect path integral $Z[A_{\SO(n-1)}]$ now, after fixing a trivialization, depends on the connection $A_{\SO(n-1)}$ of the normal bundle. The $\bZ_2$ classification is then realized by the topological term $\int A_{\Spin(n-1)}$ in the action where $A_{\Spin(n-1)}$ is the spin lift of $A_{\SO(n-1)}$. Indeed, when the world line is a circle $S^1$, as $A_{\SO(n-1)}$ is pure gauge, its holonomy is $e^{i\int_{S^1} A_{\SO(n-1)}}=1\in \SO(n-1)$, but the lift to the spin group can be $\{\pm 1\}\in \Spin(n-1)$.

Therefore, this topological term leads to a non-trivial response of the defect path integral $Z$ to a change of a spin structure of $\nu$, which in the stable range is equivalent to a change of spin structure of the world line itself.

A nice example of a fermionic line is simply one given by a 1d massive fermion with negative mass. The defect partition function of such a fermion on a circle with size $\beta$ is 
\begin{equation}
    Z_{S^1}(\beta,m,s)=\left(\mathrm{sgn}(m)\right)^s \left(1+(-1)^se^{-\beta |m|} \right)
\end{equation}
with $s=0,1$ respectively for the bounding (NS) and non-bounding (R) spin structures. In the infrared with $\beta|m|\to\infty$, when the mass $m$ is positive, we have a bosonic line operator with $Z_{S^1}= 1$, while for negative $m$ we have $Z_{S^1}= (-1)^s$.\footnote{Notice that the choice of positive vs.~negative is a convention. One can switch to the opposite convention at the expense of adding a background term given by $(-1)^s$. We will encounter similar phenomena in higher dimensions where we will spare the reader by not reiterating this point again.} So we see that it indeed becomes the characters of $\Omega^\Fr_1$. 

In this example, it is also clear why we want the defect theory to be gapped: if we were to allow $m=0$, the defect will be exactly at the transition point between being bosonic and fermionic, and, although it again becomes independent of $\beta$ as it is conformal, it acquires a more complicated behavior under the change of framing (in this case spin structure).\footnote{In the normalization used above, $Z_{S^1}(\beta,0,s)=1+(-1)^s$, which vanishes for the non-bounding spin structure due to a fermionic zero mode. The $m=0$ theory is therefore not an invertible theory, and its response to a change of spin structure is not a phase. Such behavior is what the gap assumption excludes.}

\subsubsection*{Anyons in 3d}

When $n=3$, one has $\pi_3(S^2)=\bZ$ generated by the Hopf fibration. The dual is now valued in $\U(1)$. The topological term can be written down in a way similar to the previous case, but instead of lifting from  $\SO(2)$ to the double cover $\Spin(2)$, one lifts all the way to the universal cover $\bR$, and the term
\begin{equation}
    \theta\int A_{\bR},
\end{equation}
instead of having a $\bZ_2$-valued coefficient, allows an $\bR/2\pi\bZ$-valued coefficient $\theta$.\footnote{In 1d, there is no Euler term that can be used to deform the action in the IR, and we are not supposed to deform the angle $\theta$ (cf.~Footnotes~\ref{fn:euler} and~\ref{fn:point}).
At finite energy scale, we do have other allowed deformations such as $Z\mapsto f(L)Z$ with $f(L)$ being certain real functions of the size of the circle $L$.  }

The value of $\theta$ determines the phase $e^{i\theta n}$ after changing the framing of the normal bundle by $n$ units, and is therefore exactly the anyonic spin, as illustrated below using the ``blackboard framing'' (i.e.~choosing the framing vector to be sideways within the projection plane, cf.~the illustration on page~\pageref{fig:framing}):
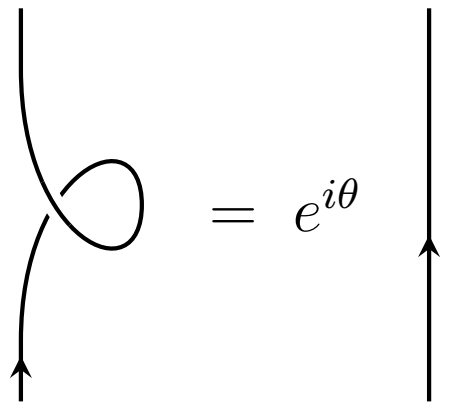
\begin{center}
\begin{tikzpicture}[>=stealth,thick]
  \draw[->] (0,-1.3) -- (0,-1.0);
  \draw (0,-1.05) -- (0,-0.9) .. controls (0,0.25) and (0.8,0.6) .. (0.8,0) .. controls (0.8,-0.6) and (0,-0.25) .. (0,0.9) -- (0,1.3);
  \begin{scope}
    \clip (0.22,0) circle (0.17);
    \draw[preaction={draw=white,line width=4pt}] (0.8,0) .. controls (0.8,-0.6) and (0,-0.25) .. (0,0.9);
  \end{scope}
  \node at (1.75,0) {$=\;e^{i\theta}$};
  \draw[->] (2.7,-1.3) -- (2.7,-0.2);
  \draw (2.7,-0.25) -- (2.7,1.3);
\end{tikzpicture}
\end{center}

If the bulk theory is a nice TQFT (e.g.~one described by a modular tensor category), all anyons must have rational spins, $\theta\in 2\pi\bQ/2\pi\bZ$ 
\cite{Vafa1988}. However, if the bulk theory has dynamical degrees of freedom, one expects that $\theta$ is genuinely $\U(1)$-valued.

Both in this and the previous case, the fact that we can write down a world-line action using the connection of the normal bundle to capture the classification is related to the fact that the $J$-homomorphism
\begin{equation}
   J: \quad \pi_1(\SO(n-1))\longrightarrow \pi_n(S^{n-1})
\end{equation}
is always an isomorphism.

\subsubsection*{Domain walls in 2d}
When $n=1$ or $2$, the classification collapses as the corresponding homotopy group becomes trivial. This is in fact a general feature for space-filling ($k=0$) ``defects'' and domain walls ($k=1$), as
\begin{equation}
    \pi_n(S^0)=\pi_n(S^1)=0,\quad \text{when $n>1$}.
\end{equation}

While it is hardly a surprise for space-filling objects, which have no normal bundle, it is a slightly more interesting statement for domain walls, which do have normal bundles. However, their normal bundle is one-dimensional, with the structure group being $\O(1)\simeq \bZ_2$, and the framing involves a binary choice. Looking at $M$ from one side of it, the two choices respectively make it an incoming and outgoing boundary. 

Naively, this is similar to the $d=0$ case, but unlike the situation there, any closed codimension-one submanifold $M$ of $X\simeq S^n$ is null-cobordant (by either the ``inside'' or ``outside'' region) regardless of the choice of this framing.\footnote{One way to see that $d=0$ and $n=1$ is special is via the Alexander duality, $\tilde H_0(S^n\backslash M)\cong \tilde H^{d}(M)$. This proves that any codimension-one $M\subset S^n$ is separating except when $d=0$ and one has to remove a copy in the reduced cohomology group $\tilde H^0(M)$.} 

\subsection{Surface operators}

For surface operators (a.k.a.~strings), we have $d=2$ with the relevant homotopy groups being
\begin{equation}
    \pi_{n}(S^{n-2})=\begin{cases}0,& n=3;\\
    \bZ_2,&  n>3.
    \end{cases}
\end{equation}
While the $n=3$ case is again about domain walls having a trivial classification in terms of framing of normal bundle, the $n>3$ case is rather interesting, as it is one of the simplest examples where this classification differs from the one given by $\pi_d(\SO(k))^\vee$. Indeed, we have $\pi_2(\SO(k))$ being trivial for any $k$, and the entire $\pi_{n}(S^{n-2})^\vee$ is in the kernel of the dual of the $J$-homomorphism.

Therefore, any \textit{local} change of framing (i.e.~those being non-trivial only inside a small neighborhood of a point on the defect) is homotopic to the identity, but there can still be a non-trivial global change, which is captured by the Arf invariant. 

Indeed, a framing $f$ of the normal bundle gives a spin structure $s_f$ of $M$, leading to a quadratic form $q_f$ on $H_1(M,\bZ_2)$, and Arf$(q_f)\in\bZ_2$ is an invariant that completely characterizes the class of $M$ in $\Omega^\Fr_2(S^n)\simeq \bZ_2$ when $n>3$. 

When $M=S^2$, it cannot have a non-trivial Arf invariant and will be always null-cobordant. When $M=T^2$, the Arf invariant is only non-trivial when $q_f(\gamma)=1$ for every non-zero $\gamma\in H_1(M,\bZ_2)$. In general, $q_f(\gamma)$ is given by the framed cobordism class of a representative of $\gamma$, whose framing is determined by that of $M$. Under a change of framing given by $M\to \SO(k)$, $q_f$ also changes by
\begin{equation}
    q_{f'}(\gamma)=q_f(\gamma)+\int_\gamma A_{\Spin(n-2)} \bmod 2
\end{equation}
where $A_{\Spin(n-2)}$ is the spin lift of the corresponding pure-gauge $\SO(n-2)$ connection. The second term is naturally valued in $\bZ_2$ when $n>4$ as the holonomy takes value in a central $\bZ_2$ subgroup of Spin$(n-2)$, but one should take the mod-2 reduction when $n=4$.

Under such a change of framing, the Arf invariant can change, and the defect can either be oblivious or sensitive to such a change. For defects labeled by the two characters of the cobordism group $\Omega^\Fr_2(S^n)\simeq \bZ_2$, it makes sense to refer to them respectively as bosonic and fermionic strings. From the point of view of the defect path integral, their difference is a term $\pi\cdot$Arf$(q_f)$ in the defect action. Notice that, unlike the previous cases, this is in a sense a ``non-local term'' that cannot be written in terms of the local field $A_{\SO(k)}$.\footnote{Despite the lack of a description in terms of a local action, the theory is still local as a quantum field theory. For example, it has a path integral presentation given by first introducing a Majorana fermion and taking the limit that the mass goes to $-\infty$. 
This example is analogous to the 1d fermion that we analyzed previously except that the partition function depends on more parameters and becomes more complicated when the mass is kept finite.} This appears to be a general feature for classes in the kernel of $\pi_n(S^k)^\vee \to \pi_d(\SO(k))^\vee$ whenever the $J$-homomorphism fails to be surjective. 

\subsection{Membranes}

For $d=3$, the relevant homotopy groups become more interesting, with
\begin{equation}
    \pi_n(S^{n-3})= \begin{cases}0,\quad &n=3,4;\\
    \bZ_2,\quad &n=5;\\
    \bZ_{12},\quad  &n=6;\\
    \bZ_{12}\times \bZ,& n=7;\\
        \bZ_{24},& n>7.
    \end{cases}
\end{equation}
The first interesting one is $\pi_5(S^2)=\bZ_2$, generated by the three-fold composition of the Hopf map and its suspensions, $S^5\to S^4\to S^3\to S^2$, which is again not in the image of the $J$-homomorphism similar to its counterpart for surface operators. In fact, it is the only class outside the image of $J$ in the list above, which deserves our special attention after we first discuss the stable case.

\subsubsection*{Membranes in the stable range}

For membranes in 8d theories and above, we have reached the stable range, and the framing of the normal bundle is equivalent to a stable tangent framing of $M$, which in turn determines a (stable) string structure on $M$, and we have $\Omega^{\Fr}_3(S^n)=\pi_3(\bS)= \bZ_{24}$, which is also the string cobordism group in three dimensions (the forgetful map $\Omega^{\Fr}_3\to\Omega^{\mathrm{String}}_3$ is an isomorphism).

The stable $J$-homomorphism in this degree is surjective, 
\begin{equation}
   \pi_3(\SO)=\bZ \quad \longrightarrow\quad  \pi_3(\bS)=\bZ_{24}\;.
\end{equation}
To detect the cobordism class, one can consider the gravitational Chern--Simons functional\footnote{
To actually detect the cobordism class, not just the difference between two classes, one in fact needs a combination of $I_{\text{grav}}$ and the $\eta$-invariant, known as Adams' $e$-invariant \cite{Adams1966}. The $\eta$-invariant cancels the metric dependence of $I_{\text{grav}}$ leaving only the dependence on the choice of framing (see \cite{WittenJones,Atiyah1990Framings} for relevant discussions). For us, we don't mind the dependence on the metric, and, in fact, it is often more natural to keep it. }
\begin{equation}\label{gCS}
    I_{\text{grav}}=\frac{1}{8\pi}\int_M \Tr \left(\omega\wedge d\omega+\frac{2}{3}\omega\wedge\omega\wedge\omega \right) 
\end{equation}
where $\omega$ is the spin connection. Under a change of framing by $n$ units, the spin connection undergoes a gauge transformation, and $I_{\text{grav}}$ will be shifted by an integer multiple of $2\pi$,\footnote{\label{fn:normIgrav}Notice that the normalization of $I_{\text{grav}}$ might differ by a factor of two with the one that the reader prefers (e.g.~in \cite{WittenJones}). The present choice is such that it is associated with the anomaly polynomial $-p_1/2$, which is more natural in our setting as one unit change of framing (connected sum with an $S^3$ with the Lie group framing)  shifts the relative $p_1$ by two units---one can check this by noticing that K3 has $p_1=48$ while it gives a framed null-cobordism for 24 such spheres. See \cite{KirbyMelvin1999} for an in-depth discussion of framing on stable tangent bundle (used here), honest framing on $TM$, and the Atiyah 2-framing on $TM\oplus TM$.}
\begin{equation}
    I_{\text{grav}}\mapsto I_{\text{grav}} + 2\pi n.
\end{equation}
Therefore, $e^{ikI_{\text{grav}}}$ will be framing independent (``gauge invariant'') if $k$ is an integer. As the goal here is to detect the framing, one should instead consider $k$ being a general real number. In fact, the integral part is actually uninteresting for us and only the fractional part gives a non-trivial response to a change of framing. This agrees with the classification of heavy defects according to $\pi_3(\SO)^\vee \simeq \U(1)$.

For light objects, we want to allow topological changes, and one such change is via the cobordism $(M\times I)\# \mathrm{K3}$, which changes the framing of $M$ by 24 units. Demanding that $e^{ikI_{\text{grav}}}$ is invariant under this process leads to the constraint $24 k\in \bZ$. Therefore, the fractional part of $k$ gives the classification $\pi_3(\bS)^\vee\simeq \bZ_{24}$.

Therefore, there is a $\bZ_{24}$ classification of membranes, with a charge-$m$ brane picking up a phase $e^{2\pi i mn/24}$ under an $n$-unit change in framing. Such defect theories can again be obtained from free fermions. Indeed, for a 3d Majorana fermion, changing its mass from negative to positive generates a gravitational Chern--Simons term corresponding to $c=\frac{1}{2}$ in the 2d convention. Its anomaly polynomial is  $-\frac{p_1}{48}$, corresponding to level $k=\frac{1}{24}$, which exactly generates $\pi_3(\bS)^\vee$.

\subsubsection*{Membranes in 5d theories}

Notice that there are at least two maps that can relate $\pi_5(S^2)$ to what we can more readily interpret. One is the suspension map to $\pi_6(S^3)$, after which it lives in the image of the $J$-homomorphism, and one expects that it can be captured by a Chern--Simons-like local expression of the $\SO(3)$-connection. Another is the isomorphism $\pi_5(S^3)\simeq \pi_5(S^2)$ given by the Hopf fibration. Therefore, one also expects that there is an interpretation of Arf invariant as in the case of surface operators. It is of course natural to expect that these two are related since the Chern--Simons and Arf invariant are related by dimensional reduction.

We will first give the interpretation via the Arf invariant as follows. For a framed 3-manifold $M$ inside $S^5$, it gives a map $S^5\to S^2$ which can always be factored through an $S^3$ via the Hopf fibration $S^3\to S^2$. Therefore, there is a map $M\to S^1$ to the Hopf fiber, and at a regular value $p\in S^1$ one gets a framed 2-manifold $\Sigma_p\subset S^5$, whose Arf invariant then determines the $\bZ_2$ class of $M$ in the cobordism group.

Another, and perhaps better, way to think about the $S^1$-valued function is by comparing a given framing with a trivial (i.e.~bounding) one, and, at each point, their difference is a gauge transformation valued in $\SO(2)\simeq S^1$.

Notice that for $M$ to represent a non-trivial cobordism class, the map to $S^1$ has to be surjective, and the surface $\Sigma_p$ at all regular values has to be of higher genus in order to carry a non-trivial Arf invariant. The simplest option is thus $T^3$---which is indeed the fiber of the three-fold Hopf map---with the map to $S^1$ being the projection onto a factor, with the other two factors forming a torus with a non-trivial Arf invariant. 

The second interpretation is in terms of the gravitational Chern--Simons term \eqref{gCS} at level $k=\frac{1}{24}$. After stabilization the generator of $\pi_5(S^2)$ becomes the element of order two in $\pi_3(\bS)\simeq\bZ_{24}$, on which the corresponding character takes the value $-1$. One can then use this term to change the statistics of a membrane from ``bosonic'' to ``fermionic.'' To realize it in a more physical way, one can again use free fermions: as in the stable range above, a Majorana fermion on $M$ produces the gravitational Chern--Simons term at level $k=\frac1{24}$ when its mass changes sign.

It would be interesting to understand how the two interpretations above are related to invariants more familiar to mathematicians, such as the Rokhlin invariant (cf.~connection between the Rokhlin invariant and gravitational Chern--Simons term discussed in \cite[Sec.~5.4.2]{Gukov:2025dol}), which assigns an integer mod 16 to any spin structure of $M$. Indeed, for $T^3$ with the non-bounding framing, the corresponding spin structure would be the Lie-group spin structure (periodic in all three directions) and it has Rokhlin invariant $\mu=8$ (as it bounds ``half of a K3''). However, the $\bZ_2$-valued invariant cannot simply be $\mu/8$ in general and has to involve at least a correction term, as $\RP^3$ has a framed embedding in $S^5$ as a Stiefel manifold, representing the trivial cobordism class, but its Rokhlin invariant is $\pm 1$ for the two spin structures.

\subsubsection*{Intermediate dimensions}

Between $n=5$ and $n\ge 8$, we have the ``intermediate cases'' of $n=6,7$. Some useful maps between the relevant groups are illustrated below:
\[
\begin{tikzpicture}[
    xscale=0.98,
    >=stealth,
    every node/.style={inner sep=1pt},
    group/.style={font=\small},
    elt/.style={font=\scriptsize}
  ]

\node[group] (A0) at (-3.8,0)
  {$\pi_3(\SO(2))\simeq 0$\;};
\node[group] (A) at (0,0)
  {\;$\pi_3(\SO(3))\simeq\bZ$\;};
\node[group] (B) at (4.2,0)
  {\;$\pi_3(\SO(4))\simeq\bZ\oplus\bZ$\;};
\node[group] (C) at (8.4,0)
  {\;$\pi_3(\SO(5))\simeq\bZ$\;};

\node[group] (D0) at (-3.8,-2.5)
  {$\pi_5(S^2)\simeq\bZ_2$\;};
\node[group] (D) at (0,-2.5)
  {\;$\pi_6(S^3)\simeq\bZ_{12}$\;};
\node[group] (E) at (4.2,-2.5)
  {\;$\pi_7(S^4)\simeq\bZ\oplus\bZ_{12}$\;};
\node[group] (F) at (8.4,-2.5)
  {$\pi_8(S^5)\simeq\bZ_{24}$\;};

\node[group] (G) at (11,0) {\;$\ldots$};
\node[group] (H) at (11,-2.5) {\;$\ldots$};

\draw[->]
  (A0) -- node[above,font=\scriptsize,yshift=3pt] {$\mathrm{\iota_2}$} (A);
\draw[->]
  (A) -- node[above,font=\scriptsize,yshift=3pt] {$\mathrm{\iota_3}$} (B);
\draw[->]
  (B) -- node[above,font=\scriptsize,yshift=3pt] {$\mathrm{\iota_4}$} (C);

\draw[->]
  (D0) -- node[above,font=\scriptsize,yshift=3pt] {$\Sigma_2$} (D);
\draw[->]
  (D) -- node[above,font=\scriptsize,yshift=3pt] {$\Sigma_3$} (E);
\draw[->]
  (E) -- node[above,font=\scriptsize,yshift=3pt] {$\Sigma_4$} (F);

\draw[->,shorten <=6pt,shorten >=6pt]
  (A0) -- node[left,font=\scriptsize,xshift=-3pt] {$J_2$} (D0);
\draw[->,shorten <=6pt,shorten >=6pt]
  (A) -- node[left,font=\scriptsize,xshift=-3pt] {$J_3$} (D);
\draw[->,shorten <=6pt,shorten >=6pt]
  (B) -- node[left,font=\scriptsize,xshift=-3pt] {$J_4$} (E);
\draw[->,shorten <=6pt,shorten >=6pt]
  (C) -- node[right,font=\scriptsize,xshift=3pt] {$J_5$} (F);

\draw[->] (C) -- (G);
\draw[->] (F) -- (H);

\node[elt] at (0.95,-0.78) {$c$};
\node[elt] at (3.25,-0.78) {$(c,c)$};

\node[elt] at (0.95,-1.72) {$c$};
\node[elt] at (3.25,-1.72) {$(0,c)$};

\node[elt] at (2.1,-0.78)
  {$\hspace{10mm}\mapsto\hspace{10mm}$};
\node[elt] at (2.1,-1.72)
  {$\hspace{10mm}\mapsto\hspace{10mm}$};

\node[elt] at (0.95,-1.25)
  {\rotatebox{-90}{$\mapsto$}};
\node[elt] at (3.25,-1.25)
  {\rotatebox{-90}{$\mapsto$}};
\node[elt] at (-3.05,-1.72) {$d$};
\node[elt] at (-0.95,-1.72) {$6d$};

\node[elt] at (-2.0,-1.72)
  {$\hspace{10mm}\mapsto\hspace{10mm}$};

\node[elt] at (5.15,-0.78) {$(a,b)$};
\node[elt] at (7.45,-0.78) {$a+b$};

\node[elt] at (5.15,-1.72) {$(a-b,b)$};
\node[elt] at (7.45,-1.72) {$a+b$};

\node[elt] at (6.3,-0.78)
  {$\hspace{10mm}\mapsto\hspace{10mm}$};
\node[elt] at (6.3,-1.72)
  {$\hspace{10mm}\mapsto\hspace{10mm}$};

\node[elt] at (5.15,-1.25)
  {\rotatebox{-90}{$\mapsto$}};
\node[elt] at (7.45,-1.25)
  {\rotatebox{-90}{$\mapsto$}};

\end{tikzpicture}
\]
Both $J_3$ and $J_4$ are surjective, and one can understand these two cases again using Chern--Simons terms. For $n=6$, one convenient fact is that 
\begin{equation}
    \iota_4\circ \iota_3:\quad \pi_3(\SO(3)) \longrightarrow \pi_3(\SO(5))
\end{equation}
and 
\begin{equation}
    \Sigma_4\circ \Sigma_3:\quad \pi_6(S^3) \longrightarrow \pi_8(S^5)
\end{equation}
are injective and given by the multiplication by 2.

As a consequence, the minimal change of framing for a membrane in 6d theory is by two units in the normalization of the stable regime. As the cobordism given by K3 still changes the framing by 24 units, it is now only 12 times the minimal. Therefore, the fractional part of the gravitational Chern--Simons level is now valued in $\bZ_{12}$, since the level $k$ being half-integral is good enough for $e^{ikI_{\text{grav}}}$ to be framing independent. This then indeed gives the expected $\pi_6(S^3)^\vee\simeq \bZ_{12}$ classification. 

The case of $n=7$ is notably more interesting, as it no longer embeds into the stable homotopy group. Still, $J_4$ gives a surjection, and we should be able to detect the entire $\pi_7(S^4)$ via Chern--Simons terms. What is different now is that, as there is unstable information that would be lost when passing to the stable case, we should not use the gravitational Chern--Simons invariant for the spin connection, which is associated with the tangent bundle, but instead the connection of the normal bundle $A_{\SO(4)}$.

For $\SO(4)$, there are two levels, $k_L$ and $k_R$. To make them somewhat symmetrical, one can work instead with $\Spin(4)\simeq \SU(2)_L\times \SU(2)_R$, whose connection decomposes into the sum of $A_L$ and $A_R$. We then need to understand the behavior of $e^{i(k_LI_{L}+k_RI_R)}$ under change of framing.

Under a general Spin(4) gauge transformation, $I_L$ and $I_R$ can be shifted by $2\pi$ times two arbitrary integers $n_L$ and $n_R$. Since the covering map $\Spin(4)\to\SO(4)$ induces an isomorphism on $\pi_3$, every pair $(n_L,n_R)$ is already realized by an SO(4) gauge transformation. The lattice of possible changes of framing is therefore all of $\bZ^2$, and the fractional part of $(k_L,k_R)$ is valued in $\bR^2/\bZ^2$. This is the classification of heavy membranes by $\pi_3(\SO(4))^\vee\simeq \U(1)^2$. 

For dynamical objects, we require invariance under topological changes, which is generated again by the connected sum with K3. It now changes the framing by $(12,12)$,\footnote{The change of framing produced by this cobordism comes from the tangent bundle, and it is stably by $24$ units (cf.~Footnote~\ref{fn:normIgrav}). A change of framing coming from $TM$ lies in the image of the ``diagonal'' $\pi_3(\SO(3))\to\pi_3(\SO(4))$, and $24$ stable units correspond to $(12,12)$.} which is 12 times a generator. Invariance under this operation requires $12(k_L+k_R)\in\bZ$. Therefore, $(k_L,k_R)\in (1,-1)\bR + \left(\frac{1}{24},\frac1{24}\right)\bZ$ and there are 12 allowed values for the fractional part of  $k_L+k_R$, whereas $k_L-k_R$ is unconstrained. This indeed agrees with the classification by $\pi_7(S^4)^\vee\simeq \U(1)\times \bZ_{12}$.

The $\U(1)$ part is the analogue of the anyonic spin, but for membranes in 7d. To obtain the $\bQ/\bZ$ subgroup, one can consider abelian Chern--Simons theory of 3-form connections, where arbitrary rational values can be engineered (see e.g.~\cite{Witten:1996hc,Witten:1998wy} and \cite[App.~B]{Gukov:2025dol}). To have irrational spins, like the 3d case, it would be necessary to go beyond TQFTs that have finite-dimensional Hilbert spaces. 

How to physically engineer defects carrying a non-trivial character of $\bZ_{12}\subset\pi_7(S^4)$? This can again be achieved with free fermions as in the 6d case, since the $\bZ_{12}$ is isomorphic to $\pi_6(S^3)$ via $\Sigma_3$ and embeds into the stable group $\bZ_{24}$ via $\Sigma_4$. More concretely, a free fermion with positive and negative masses will differ by a phase $e^{i(I_{\text{grav}}+d_LI_{L}+d_RI_R)/24}$ with $d_L$ and $d_R$ related to the Dynkin indices of the $\Spin(4)\simeq \SU(2)_L\times \SU(2)_R$ representation. On the other hand, one has\footnote{One way to see this is that, in order to keep the trivialization on $TM\oplus\nu(M)$ invariant, one should turn on a connection for $\SO(3)\subset \SO(4)$ for the normal bundle to compensate for the connection on $TM$. This is the ``diagonal'' $\SO(3)$ with its Chern--Simons form being $I_{L}+I_R$.}
\begin{equation}
I_{\text{grav}}=I_{L}+I_R
\end{equation}
from triviality of $TM\oplus\nu(M)$. Therefore, one can simply keep $d_L=d_R=0$ while still generating $k_L=k_R=\frac{1}{24}$, thus shifting the charge of the defect in the $\bZ_{12}$ factor by 1.

\subsection{3-branes}

We now move to the $d=4$ case, for which we have 
\begin{equation}
    \pi_n(S^{n-4})= \begin{cases}
    \bZ_{12},\quad &n=6;\\
    \bZ_{2},\quad  &n=7;\\
    \bZ_2\times \bZ_2,& n=8;\\
        \bZ_{2},& n=9;\\ 0, &\text{$n\ge10$}.
    \end{cases}
\end{equation}
Notice that only the unstable ones are non-trivial. The unstable $J$-homomorphism turns out to be an isomorphism for $n\ge 7$, identifying these groups with 
\begin{equation}
    \pi_4(\SO(3))\simeq \bZ_2,\quad \pi_4(\SO(4))\simeq \bZ_2\times \bZ_2, \quad \text{and}\quad \pi_4(\SO(5))\simeq \bZ_2.
\end{equation}
These will be helpful later, but we will start with the case of $n=6$, for which $ \pi_4(\SO(2))=0$ and the $J$-homomorphism becomes trivial.

\subsubsection*{In 6d theories}

For 3-branes in 6d theories, they will be classified by characters of $\pi_6(S^2)\simeq \bZ_{12}$. One way to understand this charge is by using the isomorphism $\pi_6(S^3)
\simeq \pi_6(S^2)$. We have seen a similar approach for $\pi_5(S^2)$ in the last subsection, and, in fact, these are among the first cases of a general phenomenon
\begin{equation}\label{S2S3Iso}
    \pi_n(S^2)\simeq\pi_n(S^3)\oplus\pi_{n-1}(S^1) \simeq\pi_n(S^3) \quad \text{when $n\ge3$.}
\end{equation}

Just like in the previous case, we first consider the function $M\to \SO(2)\simeq S^1$ given by a change of framing. Take a generic point $p\in S^1$ and the pre-image would be a framed 3-dimensional submanifold in $S^6$, which has a $\bZ_{12}$ framed cobordism class that can be captured by a gravitational Chern--Simons term. Therefore, for the framed SPTs classified by $\pi_6(S^2)^\vee\simeq \bZ_{12}$ the response to the change of framing is captured by a local action of the form
\begin{equation}
    k\int_M A_{\SO(2)}\wedge \mathrm{gCS}(\omega),
\end{equation}
even though the $J$-homomorphism is trivial in this case. This is not a contradiction as the local action is not in terms of $A_{\SO(2)}$ of the normal bundle alone. Indeed, $\mathrm{gCS}(\omega)$ here is the gravitational Chern--Simons three-form written in terms of the spin connection $\omega$ of the tangent bundle, same as the integrand of \eqref{gCS}. Similar to the discussion of $n=6$ and $d=3$, the part of the level $k$ sensitive to change of framing is $\frac{1}{24}\bZ/\frac{1}{2}\bZ\simeq \bZ_{12}$.

The very first case of \eqref{S2S3Iso} is actually $\pi_3(S^2)\simeq \pi_3(S^3)$ which can also be understood in a similar fashion. One has a map $M\to S^1$ from the change of the framing, and the signed cardinality of the pre-image is the winding number. The anyonic spin can be understood as giving each point with positive orientation in the pre-image an $e^{i\theta}$ factor.

\subsubsection*{In 7, 8 and 9 dimensions}

As the $J$-homomorphism is surjective, the classification of defects in these dimensions captures their response to local gauge transformations, given by
\begin{equation}
    \pi_4(\SO(3))\simeq \pi_4(\SO(5))\simeq\bZ_2 , \quad \text{or}\quad \pi_4(\SO(4))\simeq \bZ_2\times \bZ_2.
\end{equation}
For $n=7$ and $8$, these groups are related to $\pi_4(\SU(2))\simeq \bZ_2$ and hence the Witten anomaly \cite{WITTEN1982324} (except that it is for a global symmetry from the point of view of the defect as opposed to a gauge symmetry). For $n=9$, it is associated with the non-triviality of the tangent bundle of $S^5$ by giving the clutching function at the equator $S^4\subset S^5$. For $n\ge 10$, it becomes trivial after stabilization, which can be understood from the fact that $T_{S^5}\oplus \underline{\bR}\simeq \underline{\bR^6}$ with $\underline{\bR}$ being the normal bundle of $S^5\subset \bR^6$.

The path integral of the 3-brane charged under these groups can pick up a minus sign after a large gauge transformation for the rank-$k$ normal bundle. Therefore, the classification by $\pi_{4}(\SO(k))^\vee$ is according to whether/how the defect theory is anomalous for the SO$(k)$ symmetry.

Since $\pi_n(S^{n-4})$ in these dimensions are in the image of the $J$-homomorphism, one expects that the response of the corresponding framed SPTs to the change of framing admits a description in terms of a local Lagrangian. However, as the class is torsion, it is not as straightforward as some of the previous cases. One way of achieving this is by choosing an embedding of the group SO($k$) into a bigger one with trivial $\pi_4$ and one auxiliary dimension. See \cite{ELITZUR1984205} for the original Witten anomaly using SU$(2)\subset\SU(3)$ and, e.g.,~\cite[App.~D]{Gukov:2025dol} for discussion about the Witten anomaly of Sp($N$) and chiral anomaly of SU$(2N+1)$. Here, our symmetry group is not simply connected, so we will instead use SO($k)\subset\SO(6)$ (for $k=4$ we will in fact need two copies of SO(6)). We will assume $k=5$ as the other two are largely similar.

Without loss of generality, one can also assume that $M=S^4$. Then after embedding into SO(6), the non-trivial gauge transformation $S^4\to \SO(5)$ can be homotoped to the identity, leading to a map 
\begin{equation}
    g:\quad B^5\to \SO(6).
\end{equation}
 Over this ball, one can consider the 5d Chern--Simons form
for the pure-gauge connection $A=g^{-1}dg$ of $\SO(6)$,  
\begin{equation}
   \mathrm{CS}_5(B^5,A):=\frac{1}{24\pi^2}\int_{B^5} \Tr \left(
A\,dA\,dA+\frac{3}{2}A^3dA+\frac{3}{5}A^5\right).
\end{equation}
For a pure gauge it can be rewritten in terms of a WZW term on $S^4$,
\begin{equation}
    \mathrm{CS}_5(A)=\Gamma_{\mathrm{WZW}}[g]:=\frac{1}{240\pi^2}\int_{B^5}
\Tr\left(g^{-1}d g\right)^5,
\end{equation}
which is a functional on just the boundary values of $g$, up to a shift of $2\pi\bZ$. Indeed, with a proper normalization of the $\Tr$, the Chern--Simons form on a closed 5-manifold is valued in $2\pi\bZ$ for a pure-gauge $A$. The configuration that we are interested in is given by $TS^5\oplus \nu (S^5)\simeq \underline{\bR^6}$, for which the clutching function for SO(5) on the equator becomes homotopic to identity when embedded into SO(6). In this case, $S^5\simeq \SO(6)/\SO(5)$ is the coset space, leading to a long exact sequence of homotopy groups, whose relevant part is
\begin{equation}
    \begin{tikzcd}%
\pi_5(\SO(6))
  \arrow[r, "p_*"]
  \arrow[d, phantom, "\rotatebox{270}{\scalebox{1.8}[1]{$\simeq$}}"]
&
\pi_5(S^5)
  \arrow[r, "\partial"]
  \arrow[d, phantom, "\rotatebox{-90}{\scalebox{1.8}[1]{$\simeq$}}"]
&
\pi_4(\SO(5))
  \arrow[r, "\iota"]
  \arrow[d, phantom, "\rotatebox{-90}{\scalebox{1.8}[1]{$\simeq$}}"]
&
\pi_4(\SO(6))
  \arrow[d, phantom, "\rotatebox{-90}{\scalebox{1.8}[1]{$\simeq$}}"]
\\
\bZ
  \arrow[r, "\times 2"]
&
\bZ
  \arrow[r, "\bmod 2"]
&
\bZ_2
  \arrow[r]
&
0
\end{tikzcd}
\end{equation}

The rightmost map $\iota$ being trivial tells us that any clutching function $S^4\to \SO(5)$ becomes null-homotopic after stabilization. Therefore, one can extend it to the interior of the 5-ball, $B^5\to \SO(6)$. On the boundary $S^4$, the image is in the $\SO(5)$ subgroup, and, after passing to the coset, hits the base point. Therefore, one can obtain a map $S^5 \to S^5$. However, there is ambiguity as the null-homotopy of $S^4\to \SO(6)$ is not unique and any two null-homotopies might not be homotopic themselves. Their difference gives a map $S^5\to \SO(6)$ which is the leftmost term. It fixes the ``gauge ambiguity'' of the lift along $\partial$.  

For $TS^5\oplus\nu(S^5)$, the map $S^5\to S^5$ is given by the direction of the normal vector, which is the generator of $\pi_5(S^5)$. As the Chern--Simons action shifts by $2\pi$ after a large gauge transformation generating $\pi_5(\SO(6))$, for the non-trivial clutching function, one has
\begin{equation}
    \Gamma_{\mathrm{WZW}}[g] \equiv \pi \pmod {2\pi}.
\end{equation}
Alternatively, one can take twice the clutching function, meaning that one puts the original $g$ on each hemisphere of $S^4$. The resulting $\SO(5)$ bundle on $S^5$ will be trivial, and one can obtain a map $S^5\to \SO(6)$, whose homotopy class doesn't depend on the choice of the trivialization of the $\SO(5)$ bundle as the image of $\pi_5(\SO(5))\simeq\bZ_2$ in $\pi_5(\SO(6))\simeq\bZ$ is trivial. The Chern--Simons invariant for this pure-gauge connection is $2\pi$ as it is the generator. Therefore, for a single $g$ one will have the action being $\pi$ instead. 

Therefore, the WZW action can change the $\pi_9(S^5)^\vee\simeq \bZ_2$ ``statistics'' of the defect.

\subsection{4-branes}
For five-dimensional objects (i.e.~4-branes), the relevant homotopy groups are
\begin{equation}
    \pi_n(S^{n-5})= \begin{cases}
    \bZ_{2},\quad &n=7;\\
    \bZ_{2},\quad  &n=8;\\
    \bZ_2\times \bZ_2,& n=9;\\
    \bZ_{2},\quad  &n=10;\\
        \bZ,& n=11;\\ 0, &\text{$n\ge12$}.
    \end{cases}
\end{equation}

These are in fact very analogous to the case of 3-branes, with every group except for $\pi_7(S^2)\simeq \bZ_2$ being in the image of the $J$-homomorphism from
\begin{equation}\label{Pi5SO}
    \pi_5(\SO(3))\simeq \bZ_2,\quad \pi_5(\SO(4))\simeq \bZ_2\times \bZ_2, \quad  \pi_5(\SO(5))\simeq \bZ_2 \quad \text{and}\quad \pi_5(\SO(6))\simeq \bZ.
\end{equation}
We will again start from the two ends and then look at the intermediate ones. 

\subsubsection*{In 7d theories}

Here, we again have the isomorphism $\pi_7(S^2)\simeq \pi_7(S^3)\simeq \bZ_2$, and it can be treated in ways similar to before. Namely, one can consider the map $M\to S^1$ given by a change of framing on the two-dimensional normal bundle. The pre-image of a generic point would be a framed 4-dimensional submanifold in $S^7$, and the WZW functional after embedding its $\SO(3)$-connection on the normal bundle into a bigger group (such as the SO(6) considered previously) can detect the change of framing.

\subsubsection*{In 11d theories}

A 4-brane in 11 dimensions can again have anyonic spin, and this can be captured by a worldvolume Chern--Simons term for the $\SO(6)$-connection on the normal bundle. With a proper normalization, under a large gauge transformation 
\begin{equation}
g: \,M\to \SO(6)
\end{equation}
representing $n\in \pi_5(\SO(6))$, we have the shift
\begin{equation}
    \mathrm{CS}(g\cdot A_{\SO(6)})= \mathrm{CS}(A_{\SO(6)}) +2\pi n.
\end{equation}
Therefore, the functional $e^{i k \mathrm{CS}(A_{\SO(6)})}$ would be invariant if $k$ is an integer, and the fractional part of $k$ valued in $\bR/\bZ$ will detect the framing change, giving the charge of the 4-brane as a character of $\pi_{11}(S^6)\simeq \pi_5(\SO(6))\simeq \bZ$.

Similar to the cases in 3d and 7d, one can engineer all the rational spins $\bQ/\bZ\subset \bR/\bZ$ with a topological bulk theory with abelian 5-form gauge fields $C_i$'s with an action of the form $\sum_{i,j}K_{ij}\int C_idC_j$.

\subsubsection*{In 8, 9 and 10 dimensions}

In these dimensions, one can try to mimic what we did for $d=4$ by finding an embedding of $\SO(k)$ into a bigger group $G$. One important difference is that $S^5$ has the wrong dimensions for us to use the WZW functional (or Chern--Simons functional in the bulk $B^6$). This is related to the fact that no compact Lie group $G$ has $\bZ$ summands in its $\pi_6$ (or in any positive even degree). Therefore, one would have to use a secondary invariant---or tertiary if one views the Chern--Simons invariant itself as secondary---associated with the torsion valued $\pi_6(G)$. This can get somewhat complicated, and we will not pursue it in full detail here. Instead, there is another approach that is slightly simpler, which is, in fact, analogous to how we dealt with the $\pi_n(S^2)$ case except we now use $S^3$ as the target. 

Notice that the first three homotopy groups in \eqref{Pi5SO} are related to $\pi_5(S^3)\simeq \bZ_2$. Indeed, for $\SO(3)$ and $\SO(4)$, one can simply take their double covers to obtain $S^3$ and $S^3\times S^3$, while, for $\SO(5)$, its double cover $\Sp(2)$ fits into a long exact sequence given by the coset $\Sp(2)/\Sp(1)\simeq S^7$,
\begin{equation}
    \pi_6(S^7)\to \pi_5(\Sp(1))\to\pi_5(\Sp(2))\to \pi_5(S^7),
\end{equation}
leading to $\pi_5(\Sp(2))\simeq \pi_5(S^3)\simeq \bZ_2$, allowing us to always find a lift of $S^5\to \Sp(2)$---or in fact any $M\to \Sp(2)$ for 5-manifold $M$---to $S^3$. As long as either $M$ is simply connected, or if the map to $\SO(k)$ is only non-trivial in a neighborhood, the gauge transformation can be lifted to the double cover group and to $S^3$ for $n=8$ and $10$ and $S^3\times S^3$ for $n=9$.

The pre-image of a generic point $p\in S^3$ would be a two-dimensional framed submanifold of $M$, and its Arf invariant will detect whether the gauge transformation is trivial. For $n=9$ and $k=4$, there are two such invariants as there are two copies of $S^3$, so one has $\bZ_2\times \bZ_2\simeq \pi_9(S^4)^\vee$ agreeing with the classification as well.

\subsection{Remaining cases with $n\le 11$}
To prevent the paper from getting infinitely long, we will only consider $n\leq 11$, with the choice motivated by the spacetime dimension of M-theory. 

\subsubsection*{5-branes}

For 5-branes ($d=6$), in fact we already have stabilization at $n=11$,
\begin{equation}
    \pi_n(S^{n-6})= \begin{cases}
    \bZ_{2},\quad &n=8;\\
    \bZ_{3},\quad  &n=9;\\
    \bZ_{24}\times \bZ_3,\quad  &n=10;\\
        \bZ_2,& n\ge 11.
    \end{cases}
\end{equation}

Here, the first and last cases are not captured by the $J$-homomorphism, as 
\begin{equation}
    \pi_6(\SO(2))\simeq 0, \quad  \pi_6(\SO(3))\simeq\bZ_{12},\quad \pi_6(\SO(4))=\bZ_{12}\times \bZ_{12},      \quad \text{and }\quad \pi_6(\SO(5))\simeq 0,
\end{equation}
which we will discuss first.

The group $\pi_8(S^{2})=\pi_8(S^{3})=\bZ_{2}$ can be understood in a similar manner as the previous cases involving $S^2$, but now there is an extra layer. One would first use the framing of the 2-dimensional normal bundle to define a map $f:\,M\to S^1$. Then, on $f^{-1}(p)$ for a generic $p\in S^1$, we define another map $f'$ to $\Spin(3)$ as follows. After adding to the normal framing of $M$ the vector normal to $f^{-1}(p)$ in $M$, we obtain a normal framing of $f^{-1}(p)$, and $f'$ is obtained by comparing it to a null-cobordant trivial framing that induces the same spin structure (hence $f'$ lifts to $\Spin(3)$). The pre-image of $f'$ over a generic point will be a framed 2-manifold. The Arf invariant of the 2-manifold then detects $\pi_8(S^2)$.

In this and the remaining cases, we will not try to engineer the defect for each charge, either directly as an invertible QFT or indirectly as the infrared of a dynamical theory with a mass gap, but instead leave it for future work and just comment briefly on how the defect should behave.

In the stable range $n\ge 11$, the generator for the framed cobordism is $S^3\times S^3$ with the Lie group framing. A defect carrying a non-zero charge under $\pi_n(S^{n-6})$ will pick up a minus sign in its path integral when the world volume is altered by an $S^3\times S^3$ bubble. When $n=10$, this becomes an order-24 operation associated with the $\bZ_{24}$ factor in $\pi_{10}(S^4)$. 

The kernel of $\pi_{10}(S^4)$ under suspension is $\bZ_{12}\times \bZ_3$, which is captured by the $J$-homomorphism from $\pi_6(\SO(4))\simeq \bZ_{12}\times\bZ_{12}$. For $n=9$, the entire $\pi_{9}(S^3)$ is captured by $\pi_6(\SO(3))$. For these classes, one way of detecting them is by considering the pre-image of a generic point in the double cover $\SU(2)$, which is a framed 3-manifold, and its cobordism class, given by the ``$H$-flux,'' will detect the change of framing after the large gauge transformation. For $k=4$, one gets two such classes from the two factors in $\Spin(4)=\SU(2)\times \SU(2)$. To obtain a local expression in terms of the connection, one can again use an embedding of $\SO(3)$ into a bigger group $G$ (e.g.~$\SU(4)$) with $\bZ\subset\pi_7(G)$ to capture these torsion classes on the 6-manifold $M$ via a WZW functional associated with a 7-form Chern--Simons invariant for $G$.

\subsubsection*{6-branes}

The non-zero homotopy groups for $n\le 11$ are
\begin{equation}
    \pi_n(S^{n-7})= \begin{cases}
    \bZ_{3},\quad &n=9;\\
    \bZ_{15}  &n=10,11.
    \end{cases}
\end{equation}
For $n=10$ and $11$, stabilization embeds them into the stable group $\pi_7(\bS)\simeq \bZ_{240}$, whereas for $n=9$ the suspension $\pi_9(S^2)\to\pi_{10}(S^3)$ is already zero. 

To detect the class of a framed 7-manifold in $\pi_7(\bS)$, one can use Adams' $e$-invariant in this dimension, given by the relative $\hat A$-genus 
\begin{equation}
\hat A_2=(7p_1^2-4p_2)/5760
\end{equation}
of a spin 8-manifold bounding $M$, which is $-p_2/1440$ when the $p_1^2$ term vanishes. Then a generator of $\pi_7(\SO)$ has relative $p_2=\pm6$, giving $\pm1/240$. Similar to the 3d case, it is a combination of a 7d gravitational Chern--Simons functional CS$_7(\omega)$ for the spin connection $\omega$ and the $\eta$-invariant of an appropriate Dirac operator, with the change of framing captured by CS$_7(\omega)$ alone. Therefore, for $n=10,11$, we do have a local-action description of the framed SPTs, although, as explained below, for a fixed $M$ it does not respond to a change of the normal framing (given by a map $M\to\SO(n-7)$).

The case of $n=9$ is similar to 3-branes in 6d theories. Using \eqref{S2S3Iso}, $\pi_9(S^2)\simeq\pi_9(S^3)\simeq\bZ_3$, and the pre-image of a generic point $p\in S^1$ under the function $M\to\SO(2)\simeq S^1$ given by a change of framing is a framed 6d submanifold of $S^9$, whose class in $\pi_9(S^3)$ is detected as described above via $\pi_6(\SO(3))$. Therefore, the charges of 6-branes in 9d theories can be captured by the wedge product of $A_{\SO(2)}$ and the local expression for these 5-branes, even though the $J$-homomorphism is trivial in this case.

Unlike the 3d case, a local change of framing acts trivially on these defects, since $J$ is trivial for $n\le 11$, and so does a global change except when $n=9$. For $n=10,11$, the charges are the $\bZ_{15}$ quotient of $\pi_7(\bS)^\vee$ dual to the injective stabilization map.\footnote{The $J$-homomorphism is trivial for $n=9,10,11$, but starts being surjective for $n\ge 12$. And the factor of 8 between $\pi_{12}(S^5)\simeq \bZ_{30}$ and the stable group is entirely captured by the stabilization map $\pi_7(\SO(5))\to \pi_7(\SO)$ given by $\bZ\xrightarrow{\times 8}\bZ$. For $n=9$, a global framing change can be ``reverse engineered'' from the discussion in the preceding paragraph, which we leave to the reader.
} 

\subsubsection*{7- and 8-branes}

The remaining three groups are 
\begin{equation}
    \pi_{10}(S^2)\simeq \bZ_{15},\quad \pi_{11}(S^3)\simeq \pi_{11}(S^2)\simeq \bZ_2.
\end{equation}
The first is isomorphic to $\pi_{10}(S^3)$ that we just studied. Therefore, charges for 7-branes in 10d theories can be captured by the local action given by the wedge product of $A_{\SO(2)}$ and the 7d gravitational Chern--Simons form. 

The last two groups classify 7-branes and 8-branes in 11 dimensions, and again it is sufficient to find a way to detect the former, which, conveniently, is stable. Its image in the stable homotopy group $\pi_8(\bS)\simeq \bZ_2\times \bZ_2$ can be represented by either the unique exotic 8-sphere, or simply $\SU(3)$ with a particular choice of framing \cite{Steer1976,Wood1976}.
This class can be detected by a $\bZ_2$-valued invariant from K-theory also known as Adams' $e$-invariant \cite{Adams1966}, which generates $\pi_{11}(S^3)^\vee\simeq \bZ_2$ and can be used to change the charges of a 7-brane (or of an 8-brane when ``wedged'' with $A_{\SO(2)}$) in 11d when regarded as a framed SPT.

\section{Structures}\label{sec:structures}

The homotopy groups of spheres have rich algebraic structures, and it is our goal in this section to connect some of them to defects in quantum theories. 

\subsection{Ring structure}

We start with addition in the ring structure of $\pi_\bullet (S^\bullet)$. In fact, we have made good use of the addition in $\pi_n(S^k)$ so that many computations can be done by working with generators. Also, quite importantly we have used the fact that the set of charges $\pi_n(S^k)^\vee$ is the dual of an abelian group and is itself an abelian group. The addition in $\pi_n(S^k)^\vee$ is simply given by stacking two defects together. For example, if the two defects are described by framed SPTs with local actions, one simply adds the two actions together.

So far this is very analogous to multiplication in the semi-ring of QFTs, which corresponds to stacking two theories in a given dimension on top of each other in a non-interacting way. For that semi-ring, there is an addition given by superposition (e.g.~get a bigger theory with two sectors described by the two theories), but this in our setting would turn two simple defects into a composite one without a well-defined charge. Of course one can still get a semi-ring by allowing the composite objects, but that simply corresponds to taking the group semi-ring $\bZ_{\ge 0}[\pi_n(S^k)^\vee]$, or equivalently, semi-ring of characters for $\pi_n(S^k)$, which doesn't really contain more information than the group itself.

However, there is a ring structure on homotopy groups of spheres given by the smash product,
\begin{equation}\label{Mult}
    \wedge: \quad \pi_{n_1}(S^{k_1})\times\pi_{n_2}(S^{k_2}) \longrightarrow \pi_{n_1+n_2}(S^{k_1+k_2}),
\end{equation}
which, after dualizing, becomes a co-multiplication
\begin{equation}\label{CoMult}
    \Delta: \quad \pi_{n_1+n_2}(S^{k_1+k_2})^\vee \longrightarrow \big(\pi_{n_1}(S^{k_1})\otimes\pi_{n_2}(S^{k_2})\big)^\vee\simeq\Hom\big(\pi_{n_1}(S^{k_1}),\pi_{n_2}(S^{k_2})^\vee\big) ,
\end{equation}
as opposed to a multiplication.\footnote{One might attempt to construct a multiplication given by creatively forming a new defect from two. However, there doesn't seem to be a natural way to achieve this in a Lorentz-invariant setting.} This is given by pulling back a character along the bilinear map \eqref{Mult} to a ``bicharacter'': a character in each argument when the other is fixed.\footnote{In general, it is not a character of the product $\pi_{n_1}(S^{k_1})\times\pi_{n_2}(S^{k_2})$. One example is given by the sign character of $\pi_6(S^4)\simeq\bZ_2$, whose pullback along \eqref{Mult} is the function $(a,b)\mapsto(-1)^{ab}$ on $\pi_3(S^2)\times\pi_3(S^2)$ that is not a character.} 

The intuitive meaning of the co-multiplication $\Delta$ is that, once we are given the charge of a codimension-$(k_1+k_2)$ defect in the $(n_1+n_2)$-dimensional bulk, we also know the behavior of this defect under a change of framing for each of the two parts of the normal bundle. 

Another way to think about the co-multiplication is to first fix an element $f\in \pi_m(S^j)$, leading to a map with degree $(-m,-j)$,
\begin{equation}\label{CoMultf}
    \Delta(f): \quad \pi_{n}(S^{k})^\vee \longrightarrow \pi_{n-m}(S^{k-j})^\vee,
\end{equation}
which---as a family parametrized by $f$---contains the same information, but is often slightly easier to work with compared to \eqref{CoMult}.

\subsection{Suspension and compactification}

One special case of the multiplication \eqref{Mult} in $\pi_\bullet (S^\bullet)$ is given by the smash product with the identity map of $S^m$, which gives the $m$-fold suspension,
\begin{equation}
    \Sigma^m:\quad  \pi_{n}(S^{k}) \longrightarrow \pi_{n+m}(S^{k+m}).
\end{equation}

For the dual of $\Sigma$, it will instead decrease the two degrees, each by one,
\begin{equation}
   \Delta(\mathrm{id}_{S^1}):\quad \pi_{n}(S^{k})^\vee \longrightarrow  \pi_{n-1}(S^{k-1})^\vee,
\end{equation}
which can be understood as how charges of defects in $n$ dimensions behave under the $S^1$-reduction of the bulk theory when the defect is not wrapping the $S^1$ direction. We will first explain it more precisely and then also comment on what happens if the defects can wrap the $S^1$. 

Naively, as there is a circle factor in the bulk, one should consider $X=S^1\times S^{n-1}$, and one has a commutative square of maps
\begin{equation}
\begin{array}{ccc}
\pi_{n-1}(S^{k-1})
& \xrightarrow{\ \mathrm{id}\times -\ } &
[X,\,Y]
\\[6pt]
\Big\downarrow{\scriptstyle \Sigma}
&&
\Big\downarrow{\scriptstyle q_Y\circ -}
\\[6pt]
\pi_n(S^k)
& \xrightarrow{\ q_X^*\ } &
[X,\,S^k]
\end{array}
\end{equation}
where $Y=S^1\times S^{k-1}$ and $q_X$ and $q_Y$ are the collapse maps to $S^n$ and $S^k$. In fact,
\begin{equation}
q^*_X:\quad     \pi_n(S^k)
 \xrightarrow{\ q_X^*\ } 
[X,\,S^k]
\end{equation}
is injective,\footnote{This follows from the fact that suspensions of Whitehead products are trivial. Another way to think about this is that when the defect doesn't wind around the $S^1$ factor, one can simply decompactify it by making it very large. Therefore the defect would look like one living in $\bR^n$ instead.} and we are not losing any information by replacing $S^n$ with $S^1\times S^{n-1}$. It might appear disappointing as we also don't gain any information due to the commutativity of the diagram---every class in $[X,\,S^k]$ that comes via $[X,Y]$ lives in $\pi_n(S^k)$ already---but this is a blessing in disguise as $[X,S^k]$ might not always have a group structure and it is convenient that one can just work with $\pi_n(S^k)$ when discussing the classification of defects. 

However, a defect can also wrap the $S^1$ direction, leading to a defect of the same codimension, as opposed to dimension, in the reduced theory. This is captured by the pull-back along the projection $p:X\to S^{n-1}$:
\begin{equation}
    p^*:\quad \pi_{n-1}(S^k)\longrightarrow  [X,S^k].
\end{equation}
The image of $p^*$ turns out to be the exact opposite of the previous case as $\mathrm{Im}(p^*)\cap\mathrm{Im}(q^*_X)=\{0\}$. Conceptually, this is because elements in the image of $q^*_X$ are those with the top cell of $X$ mapped non-trivially to $S^k$, while the image of $p^*$ uses only the $(n-1)$-dimensional cell. As a consequence, to classify the defects obtained by wrapping $S^1$, it is not sufficient to know the charge of the parent under $\pi_n(S^k)^\vee$, but one needs to examine the set $[X,S^k]$.

This inability of having a non-trivial charge of the defect after the reduction from just $\pi_{n}(S^{k})^\vee$ is related to the fact that, as any map $f: \, S^1\to S^0$ is trivial, the co-multiplication 
\begin{equation}
   \Delta(f):\quad \pi_{n}(S^{k})^\vee \longrightarrow  \pi_{n-1}(S^{k})^\vee,
\end{equation}
is just the zero map. 

Next we will look at some more general co-multiplications that actually can describe non-trivial compactifications.

\subsection{General (co-)multiplication}

One can also consider the smash product with a more general element in $\pi_\bullet(S^\bullet)$ that is not the identity. For $n\le 11$, it turns out that the only interesting ones are given by the smash product with $\eta\in \pi_3(S^2)$, and the non-trivial elements obtained in this way are $\eta\wedge \eta\in \pi_6(S^4)$ and $\eta\wedge \eta^2\in \pi_7(S^4)$, with $\eta^2\in\pi_4(S^2)$, together with their suspensions (e.g.~$\eta\wedge\eta\wedge \eta \in \pi_9(S^6)$ is the double suspension of $\eta\wedge\eta^2$). While there are more interesting cases once we allow $n\ge 12$, the (dual of the) smash product with $\eta$ still gives a good illustration of the physics interpretation of the co-multiplication $\Delta$. 

In this case, it decreases the two degrees by $(3,2)$,
\begin{equation}
    \Delta(\eta):\quad \pi_n(S^k)^\vee\longrightarrow \pi_{n-3}(S^{k-2})^\vee,
\end{equation}
and can be interpreted as a compactification on an $S^3$ but with the defect winding along the Hopf fiber, which is not null-cobordant as a framed submanifold but instead generates the framed cobordism group $\pi_3(S^2)\simeq \bZ$. In the remaining $n-3$ dimensions, one thus has a defect of dimension $d-1$ and codimension $k-2$, whose framing charge is given by the image under $\Delta(\eta)$.

To give a concrete example, we have 
\begin{equation}
    \Delta(\eta):\quad \pi_6(S^4)^\vee\simeq\bZ_2\longrightarrow \pi_{3}(S^{2})^\vee\simeq \U(1), 
\end{equation}
given by the sign representation, sending the non-trivial element in $\bZ_2$ to $-1\in\U(1)$. Therefore, it tells us that the fermionic string in a 6d theory reduces in this way to a fermion in a 3d theory. 

Similarly, 
\begin{equation}
\Delta(\eta):\pi_7(S^4)^\vee\simeq\U(1)\times\bZ_{12}\to\pi_4(S^2)^\vee\simeq\bZ_2
\end{equation}
sends $(\theta,q)$ to $(-1)^q$, telling us that membranes in a 7d theory with even and odd $\bZ_{12}$ charges reduce to, respectively, bosonic and fermionic strings in a 4d theory when compactified on the Hopf fiber of $S^3$.

As $\Delta$ is co-commutative, one can switch the role of the two factors. For example, we have the map
\begin{equation}
    \Delta: \quad \pi_9(S^6)^\vee\simeq\bZ_{24}\longrightarrow \big(\pi_{3}(S^{2})\otimes \pi_{6}(S^4)\big)^\vee \simeq \bZ_2
\end{equation}
given by reduction mod 2, as $\eta\wedge\eta\wedge\eta=12\nu$. Evaluated on the generators, i.e.~through $\Delta(\eta)$ and $\Delta(\eta\wedge\eta)$, it gives the mod-2 map to $\pi_6(S^4)^\vee\simeq\bZ_2$ and, for odd charge, the sign representation of $\pi_3(S^2)$. This tells us that a charge-$q$ membrane in a 9d theory, when reduced on $S^1\subset S^3$ with a non-bounding spin structure (e.g.~the Hopf fiber), becomes either a bosonic or fermionic string depending on whether $q$ is even or odd, and also it reduces to a bosonic or fermionic particle in 3d once reduced on $T^2\subset S^6$ with non-trivial Arf invariant.

Notice that the reductions relevant for the present discussion are ``spherical reductions,'' meaning that the spacetime fiber is $S^m$ with the defect being a framed submanifold of it.   

\subsection{A no-go theorem for obtaining anyons from reduction}

After connecting the ring structure on $\pi_\bullet(S^\bullet)$ with the behavior of defect under compactification, we can translate various statements about the algebraic structure of the ring of homotopy groups to defects. We now give a simple example of this.

\paragraph{No-go theorem.} One cannot obtain general anyons (i.e.~other than bosons and fermions) in 3d from spherical reductions of higher-dimensional theories.

\begin{proof}
     A general spherical reduction is labeled by an element $f\in\pi_m(S^j)$, with $m>0$. To prove this theorem, one just needs to show the dual statement: for any such $f$, the product $\eta\wedge f \in \pi_{m+3}(S^{j+2})$ is at most of order two, i.e.~$2\eta\wedge f=0$. This can be argued by factorizing $\eta\wedge f$ as 
     \begin{equation}
S^3\wedge S^m
\xrightarrow{\eta\wedge\mathrm{id}_{S^m}}
S^2\wedge S^m
\xrightarrow{\mathrm{id}_{S^2}\wedge f}
S^2\wedge S^j.
     \end{equation}
     However, $\eta\wedge \mathrm{id}_{S^m}$ is the suspension of $\eta$ which is of order two as long as $m>0$. After dualizing, the image of 
     \begin{equation}
         \Delta(f):\quad \pi_{m+3}(S^{j+2})^\vee \longrightarrow \pi_3(S^2)^\vee
     \end{equation}
     is then inside $\bZ_2\simeq \{1,-1\}\subset \pi_3(S^2)^\vee\simeq \U(1)$.
\end{proof}

We end this subsection with some remarks.
\begin{itemize}
    \item Notice that ``spherical'' is an essential qualification for this theorem, as otherwise one can obtain a 3-dimensional abelian Chern--Simons theory---which can contain non-trivial anyons---from a 7- or 11-dimensional one by reducing on a 4- or 8-manifold with a non-trivial intersection form (see e.g.~\cite{Gukov:2020btk,Gukov:2025dol}).
    \item A similar statement exists for anyonic spin of membranes in 7d theories: one cannot obtain general charges in $\pi_7(S^4)^\vee\simeq \U(1)\times \bZ_{12}$ outside the $\bZ_{24}$ subgroup of ``stable charges'' (i.e.~image of $\pi_3(\bS)^\vee\to \pi_7(S^4)^\vee$).
    \item The fact that $2\eta$ vanishes after suspension is related to the fact that it is a Whitehead product, which is what we will study next.   
\end{itemize}
 
\subsection{Whitehead product}

The Whitehead product $[f,g]\in\pi_{m+n-1}(Y)$ between two elements $f,g\in\pi_\bullet(Y)$ of degree $m$ and $n$ is obtained by pulling back their wedge sum $f\vee g$ along
\begin{equation}
    S^{m+n-1}\longrightarrow S^m\vee S^n \xrightarrow{f\vee g} Y
\end{equation}
with the first map being the gluing map of the top cell of $S^m\times S^n$. After dualizing, one can either view it as a map from $\pi_{m+n-1}(Y)^\vee$ to the bicharacters $\big(\pi_m(Y)\otimes \pi_n(Y)\big)^\vee$,\footnote{For general $Y$ (i.e.~not spheres), one also needs to assume $m,n\ge2$, such that the Whitehead product is bilinear.} or, after fixing $f\in\pi_m(Y)$, work instead with
\begin{equation}
    w(f):\quad \pi_{m+n-1}(Y)^\vee \longrightarrow \pi_n(Y)^\vee.
\end{equation}
For $Y=S^k$, this again describes a compactification, but one that preserves the codimension of the defect while decreasing the dimension by $m-1$. The difference between what $w(f)$ represents and the compactification on $S^{m-1}$ is that the Whitehead product is, in a sense, a commutator, corresponding to a linked configuration of the defect in $S^{m+n-1}$.

When $m=n=1$, the product $[f,g]\in \pi_1(Y)$ is literally $fgf^{-1}g^{-1}$. Even though this is trivial for $Y=S^k$ with any $k$, it is still somewhat informative to understand the configuration of the defect. Take $Y=S^1$, and $f$ and $g$ being of wrapping numbers $a$ and $b$. The pre-image over a point of $Y$ will then have $a+b$ points (counted with sign) in $S^1\vee S^1$, but along the source $X=S^1$, there will be the defect (now a domain wall) inserted first $a$ times, then $b$ times, then $-a$ times (e.g.~$a$ copies of anti-domain wall) and finally $-b$ times. Therefore, this is a configuration of $a$ $S^0$'s linking another set of $b$ $S^0$'s. In this case, as $m-1=0$, it is not really a compactification, but the map   
\begin{equation}
    w(f):\quad \pi_{1}(S^1)^\vee \longrightarrow \pi_1(S^1)^\vee
\end{equation}
being the zero map---no matter the choice of $f$---is consistent with the fact that the total charge of the domain wall in this configuration is 0.

We now look at the case of $m=n=2$ with $Y=S^2$. Without loss of generality we take $f$ and $g$ being the identity map $\mathrm{id}_{S^2}$, the generator for $\pi_2(S^2)$. The map $X=S^{m+n-1}= S^3 \to S^2\vee S^2$ is null-homotopic on each $S^2$, but a generic point in $Y$ will lift to a Hopf link in $S^3$, with the zero framing on each component.\footnote{\label{foot:Whitehead}Very concretely, one can think about this map as first decomposing $S^3$ as two solid tori, glued together ``via an $S$-transformation,'' and then map each solid torus $D^2\times S^1$ to the corresponding $S^2$ by collapsing $S^1$ and wrapping the $D^2$ factor along $S^2$ with all its boundary mapped to the pinched point. In general, the map to each summand of $S^{m+n-1}\to S^m\vee S^n$ being null-homotopic follows from the observation that the collapsing map of one summand extends over $S^m\times S^n$ as the projection onto the other factor. The extension over the top cell then gives a null-homotopy.} 

This submanifold indeed represents $2\eta \in \pi_3(S^2)$, as can be checked by pushing it off itself and finding the linking number with the original link. The map
\begin{equation}
    w(\mathrm{id}_{S^2}):\quad \pi_{3}(S^2)^\vee \longrightarrow \pi_2(S^2)^\vee
\end{equation}
is then the squaring map on $\U(1)$, which describes what happens to an anyon in 3d with spin $\theta$ when we reduce it to 2d via the Hopf link configuration: it becomes a point operator of charge $e^{2i\theta}$ via the mutual linking of the two components.

The Whitehead product becomes zero after suspension (conceptually because linking can be undone in higher dimensions), therefore, dually, we have a sequence of two maps of the following kind
\begin{equation}
        \pi_{m+n+p-1}(S^{k+p})^\vee \xrightarrow{\Delta(\mathrm{id}_{S^p})} \pi_{m+n-1}(S^k)^\vee \xrightarrow{w(f)} \pi_n(S^k)^\vee
\end{equation}
always composing to zero. This, for $m=n=k\in 2\bZ$ essentially reproduces the previous no-go theorem for anyons.

\subsection{Composition}

For stable homotopy groups of spheres, the composition of two maps $f$ and $g$ between spheres is the same as the smash product $f\wedge g$. However, these two operations are different for unstable homotopy groups. In particular, for $f\in \pi_n(S^\ell)$ and $g\in \pi_m(S^k)$ to be composable, one must have $m=\ell$. 

Previously, we have studied $\eta\wedge \eta\in \pi_6(S^4)$, and a close relative one can get from composition is $\eta\circ\Sigma\eta\in \pi_4(S^2)$, which cannot be obtained as a non-trivial smash product. Therefore, although stably they become the same class, the composition can sometimes get these classes ``earlier'' (i.e.~in a lower degree).

\subsubsection{Post-composition}

Like before, we want to fix either $f$ or $g$, and then try to interpret the dual of the map in terms of brane charges. However, the composition $g\circ f$ is not symmetric and also not linear in $g$. Therefore, it is easier to fix $g$, leading to a group homomorphism between $\pi_n(S^m)$ and $\pi_n(S^k)$, which can be dualized to get
\begin{equation}\label{CompCharge}
    c(g):\quad \pi_n(S^k)^\vee\longrightarrow \pi_n(S^m)^\vee.
\end{equation}
Notice that it decreases the dimension of the defect but doesn't decrease the dimension of the bulk, and is therefore quite different from the smash product.

The physics interpretation for this map is the following. For a defect in $\bR^n$, one can consider it on a framed submanifold $M$ with a fibration to a base $B$, with fibers $F$ also being framed submanifolds. In our setup, $B$ is fixed and given by the pre-image of a point under $g$, while we are allowed to vary the fiber, pre-image of $f$, and hence $M$, which is the pre-image of $g\circ f$. One can then make the size of the base $B$ very small (compared to the size of the intermediate $S^m$, where $B$ actually lives), without changing the homotopy class of $g$. After this procedure, effectively it can be regarded as a defect on a fiber $F$ only, and the map \eqref{CompCharge} is describing the charge of the defect obtained after this process.

Concretely, since $f$ identifies a tubular neighborhood of $F$ with $F\times D^m$ via the normal framing of $F$ and collapses its complement to the base point, the pre-image $M=f^{-1}(B)$ of the framed submanifold $B\subset S^m$ (which can be assumed to lie in the interior of $D^m$) is the product $F\times B$. Therefore, the ``fibration'' $M\to B$ is always a product and the process of shrinking the base $B$ is never ambiguous.

To give an example, one can take $f\in\pi_4(S^3)$ and $g=\eta\in\pi_3(S^2)$. Then $M$ can be chosen to be a $T^2$ with $B$ and $F$ being the two circle factors (although technically the lift of $B$ to $T^2$ is not canonical). While $B$ carries the non-bounding spin structure, the spin structure on $F$ is determined by $f$. After shrinking $B$, the charge carried by the compactified defect along $S^1$ is then determined by
\begin{equation}
    c(\eta):\quad \pi_4(S^2)^\vee\xrightarrow{\;\sim\;} \pi_4(S^3)^\vee.
\end{equation}
On the worldsheet, this map on the non-trivial element in $\pi_4(S^2)^\vee\simeq\bZ_2$ is simply sending the Arf theory that detects the spin structure on the 2d surface to the ``$(-1)^s$ theory'' that detects the spin structure on the 1d circle under the compactification along an $S^1$ with non-bounding spin structure.

\subsubsection{Pre-composition}

One might wonder about what happens if one fixes $f$ and tries to interpret the dual of the map
\begin{equation}\label{FiberComp}
    \pi_m(S^k) \longrightarrow \pi_n(S^k).
\end{equation}
Intuitively, this should tell us what would happen if we compactify the spacetime along the fibers of $f$. One might naively think that compactifying along the
fibers by making them very small is a more natural procedure, as the fibers are genuine submanifolds while the base is not. Indeed, when \eqref{FiberComp} is a group homomorphism, one can dualize it and the resulting map is describing how charges behave under such a compactification on $F$,
\begin{equation}\label{FiberCompDual}
    b(f):\quad \pi_n(S^k)^\vee \longrightarrow \pi_m(S^k)^\vee.
\end{equation}
As the defect also wraps $F$, this preserves the codimension.

In the previous example, the compactification on $F\simeq S^1$ with a non-bounding spin structure gives
\begin{equation}
    b(f):\quad \pi_4(S^2)^\vee \longrightarrow \pi_3(S^2)^\vee,
\end{equation}
resulting in the sign representation of $\pi_4(S^2)^\vee\simeq \bZ_2$ in $\pi_3(S^2)^\vee\simeq \U(1)$.

However, when $f$ is not a suspension, it is possible that \eqref{FiberComp} is not a group homomorphism, preventing us from dualizing to obtain \eqref{FiberCompDual}. The simplest instance of this is when $f\in\pi_3(S^2)$ and $g\in\pi_2(S^2)\simeq \bZ$.

Take $g=a\in\bZ\simeq \pi_2(S^2)$, and then the base $B$ could be $a$ points, with $F\simeq S^1$ and $M$ a collection of Hopf fibers. Compactification of $B$ means bringing the defects on those fibers close together so that they look like a single defect in 3d, whose charge is captured by the map $\pi_3(S^2)^\vee\to \pi_3(S^2)^\vee$ which is linear but depends on $a$ via $a^2$, as explained below, and hence one can still see the non-linearity in $g$. 

But now we are compactifying $F$ by making them small, which amounts to first fixing $f$ and studying---and potentially dualizing---the map
\begin{equation}\label{NonlinearHopf}
    \pi_2(S^2) \longrightarrow \pi_3(S^2).
\end{equation}
Now the dependence on $f$ will be linear---therefore we can fix it to be $f=\eta$---but the map itself will be non-linear. To see this, notice that, via the Pontryagin--Thom isomorphism, the image of $a$ is represented by $a$ Hopf fibers, which are all mutually linked. As a consequence, they represent actually $a^2$, making \eqref{NonlinearHopf} the squaring map $a\mapsto a^2$. Indeed, if one ignores the mutual linking, $a$ fibers might seem to just represent the class $a\in \pi_3(S^2)$. However, to compute the actual class, one can slightly deform the configuration by pushing along a chosen normal vector field and compute the linking number with the old configuration. Then every component in the deformed configuration is linked with every component in the original configuration, leading to $a^2\in \pi_3(S^2)$.

Notice that the linking part is exactly what we computed when discussing the Whitehead product (cf.~Footnote~\ref{foot:Whitehead}). In fact, it is what captures the correction term giving the non-linearity, 
\begin{equation}
    (g_1+g_2)\circ f= g_1\circ f+ g_2\circ f+ H(f)[g_1,g_2]
\end{equation}
with $H(f)$ being the Hopf invariant of $f$ (e.g.~the integer under the isomorphism $\pi_3(S^2)\simeq \bZ$). 

The three terms in this formula---coming from the three summands of $\pi_3(S^2\vee S^2)\simeq \bZ^3$---capture the framing of the two defects individually and their linking. This can be generalized to other degrees with the correction terms now given by iterated Whitehead products with coefficients being Hopf--Hilton invariants of $f$ \cite[Chap.~XI, Thm.~8.5]{Whitehead1978}. It would be interesting to interpret these higher correction terms (e.g.~in terms of higher linking of defects), but we leave that for future work.

But what is the consequence of the failure of composition being a group homomorphism in the dual/defect perspective? One can in a sense still dualize, but the target is no longer just $\pi_m(S^k)^\vee$, but instead we have a map between sets,
\begin{equation}
    \pi_n(S^k)^\vee \longrightarrow \mathrm{Map}(\pi_m(S^k),\U(1)).
\end{equation}
Therefore, what one gets after the compactification should not be another defect in the usual sense. Indeed, it should be at best interpreted as a ``nested defect'' to remember the linking in the original spacetime. In the example of the Hopf link, once we compactify along the Hopf fiber to get to two point operators, we need to remember not only that they each contribute to the path integral an $e^{i\theta}$ phase, but also that their linking gives an additional $e^{2i\theta}$. Therefore, it is better to represent the resulting defect in lower dimensions as an interval with the two end points connected (or, alternatively, one defect having a tail that lassos around the other defect). 

At the end of this section, we present a table to summarize the various structures on $\pi_\bullet(S^\bullet)$ and their counterparts for defects:
\begin{center}
    \begin{tabular}{c|c}
        homotopy groups of spheres & defects in QFT \\\hline\hline
        addition & stacking\\\hline
        suspension & compactification on $S^1$\\\hline
        smash product & spherical compactification\\\hline
        pre-composition & compactification along fibration\\\hline
        post-composition & shrinking defect\\\hline
        Whitehead product & linking of defects \\
    \end{tabular}
\end{center}

\section{Generalizations}\label{sec:generalizations}

In this section, we will consider generalizations in three different directions: considering a more general spacetime, including more symmetries, and replacing framing with other structures. 

\subsection{On general spacetime}

We have already encountered spacetime geometries $X$ that are slightly more general than simply $\bR^n$ or $S^n$ when discussing compactification. Now we will consider the case with $X$ being a general $n$-manifold. 

In such a case, one might be tempted to immediately generalize the equivalence \eqref{FSPTClass} to
\begin{equation}
    \{\text{framed SPT in $X$}\}/\text{deformations} \quad \simeq \quad \text{``$\Omega^{\Fr}_d(X)^\vee$''},
\end{equation}
but $\Omega^{\Fr}_d(X)$ is not in general an abelian group and the meaning of ``$\Omega^{\Fr}_d(X)^\vee$'' needs to be clarified. From the point of view of the Pontryagin--Thom isomorphism, this is related to the fact that the framed submanifolds (hence the defects) can either intersect or become linked. Therefore, in these cases, one needs to take into account such interaction of the defect, which would be additional data required to make sense of the notation ``$\Omega^{\Fr}_d(X)^\vee$''.

There are cases when $\Omega^{\Fr}_d(X)$ is naturally a group, including:
\begin{itemize}
\item $\dim X< 2k-1$. This is when the codimensions of the submanifolds and defects are large enough to avoid intersection and linking. In the boundary case of $\dim X= 2k-1$, although the defects are generically disjoint, they can be linked and hence intersect in one-parameter families. Therefore, one would have a problem defining the addition at the level of cobordism classes.
\item $k=1$ or 3. For $k=1$, one has $[X,S^1]\simeq H^1(X,\bZ)$. The submanifold is the Poincaré dual of the cohomology class, and when two such submanifolds intersect, one can still ``add'' them by taking a representative of the dual of the corresponding cohomology class. For $k=3$ and $S^k=\SU(2)$, the story appears to be quite rich with $[X,S^3]$ being not necessarily abelian. However, we will not investigate it further in this work.
    \item $X$ a co-$H$ space. One example is $X\simeq S^n$ being a homotopy sphere, which has been what we are interested in for most part of this work until now, but $X$ does not have to be a standard sphere. In fact, it can be either an exotic sphere, or exotic $\bR^n$. Here the group structure comes from pulling back along the pinching map $S^n\to S^n\vee S^n$, allowing one to canonically define the disjoint union of two framed submanifolds. In physics terms, one simply puts the two defects on the two hemispheres of $S^n$ (or two halves of $\bR^n$). One might wonder whether there are manifolds $X$ with a map to $X\vee X$ satisfying similar nice properties. Mathematically, spaces with such a map are known as co-$H$ spaces (see \cite{Arkowitz1995CoHSpaces} for an introduction), and one source of such spaces is given by suspensions of other topological spaces.\footnote{To really get a group structure one actually needs a co-$H$ group (i.e.~co-group), whose comultiplication is coassociative and has an inverse, both up to homotopy. And suspensions of topological spaces are co-$H$ groups.} It might be disappointing to learn that the only closed manifolds that are also co-$H$ spaces are spheres. However, if one allows manifolds with boundaries, then any finite co-$H$ space can be realized and many examples can be constructed. 
\end{itemize}

In fact, it can be sometimes even useful to consider non-manifold $X$ as we will discuss in an example next. 

\subsubsection{Non-manifold example: the Aharonov--Bohm geometry}
\begin{figure}[ht]
\centering
\begin{tikzpicture}[scale=0.9,>=stealth]
  \begin{scope}[xshift=0cm]
    \fill[gray!15] (0,1.2) .. controls (-1.75,0.95) and (-1.75,-0.95) .. (0,-1.2)
                   .. controls (-0.75,-0.55) and (-0.75,0.55) .. (0,1.2);
    \draw[thick] (0,1.2) .. controls (-1.75,0.95) and (-1.75,-0.95) .. (0,-1.2);
    \draw[thick] (0,1.2) .. controls (-0.75,0.55) and (-0.75,-0.55) .. (0,-1.2);
    \draw (-1.31,0) .. controls (-1.15,-0.17) and (-0.7,-0.17) .. (-0.56,0);
    \draw[dashed] (-1.31,0) .. controls (-1.15,0.13) and (-0.7,0.13) .. (-0.56,0);
    \draw[thick] (0,1.2) .. controls (1.35,0.95) and (1.35,-0.95) .. (0,-1.2);
    \fill (0,1.2) circle (1.6pt) node[above] {\footnotesize $\infty$};
    \fill (0,-1.2) circle (1.6pt) node[below] {\footnotesize $0$};
    \node[font=\footnotesize,anchor=west] at (1.05,0) {$\Sigma\{+\}$};
    \node[anchor=base] at (0,-2.1) {\footnotesize $\Sigma S^1_+$};
  \end{scope}
  \node at (2.55,0) {$\simeq$};
  \begin{scope}[xshift=4.6cm]
    \fill[gray!15,even odd rule] (0,0) circle (1.2) (0.5,0) circle (0.7);
    \draw[thick] (0,0) circle (1.2);
    \draw[thick] (0.5,0) circle (0.7);
    \draw (-1.2,0) .. controls (-1.08,-0.15) and (-0.32,-0.15) .. (-0.2,0);
    \draw[dashed] (-1.2,0) .. controls (-1.08,0.11) and (-0.32,0.11) .. (-0.2,0);
    \fill (1.2,0) circle (1.6pt);
    \node[font=\footnotesize,anchor=west] at (1.25,0) {$0\sim\infty$};
    \node[anchor=base] at (0,-2.1) {\footnotesize $S^2/(0\sim\infty)$};
  \end{scope}
  \node at (7.55,0) {$\simeq$};
  \begin{scope}[xshift=9.3cm]
    \fill[gray!15] (0,0) circle (0.95);
    \draw[thick] (0,0) circle (0.95);
    \draw (-0.95,0) arc (180:360:0.95 and 0.26);
    \draw[dashed] (0.95,0) arc (0:180:0.95 and 0.26);
    \draw[thick] (1.5,0) circle (0.55);
    \fill (0.95,0) circle (1.6pt);
    \node[anchor=base] at (0.3,-2.1) {\footnotesize $S^1\vee S^2$};
  \end{scope}
\end{tikzpicture}
\caption{The ``Aharonov--Bohm geometry'' is given by the suspension of $S^1_+=S^1\sqcup\{+\}$ (left)---the sphere $\Sigma S^1$ together with the suspension of the extra point, an arc, joining the two poles. Shrinking the arc gives the sphere with $0$ and $\infty$ identified (middle). It is also homotopy equivalent  to the wedge sum $S^1\vee S^2$ (right).}
\label{fig:pinched}
\end{figure}
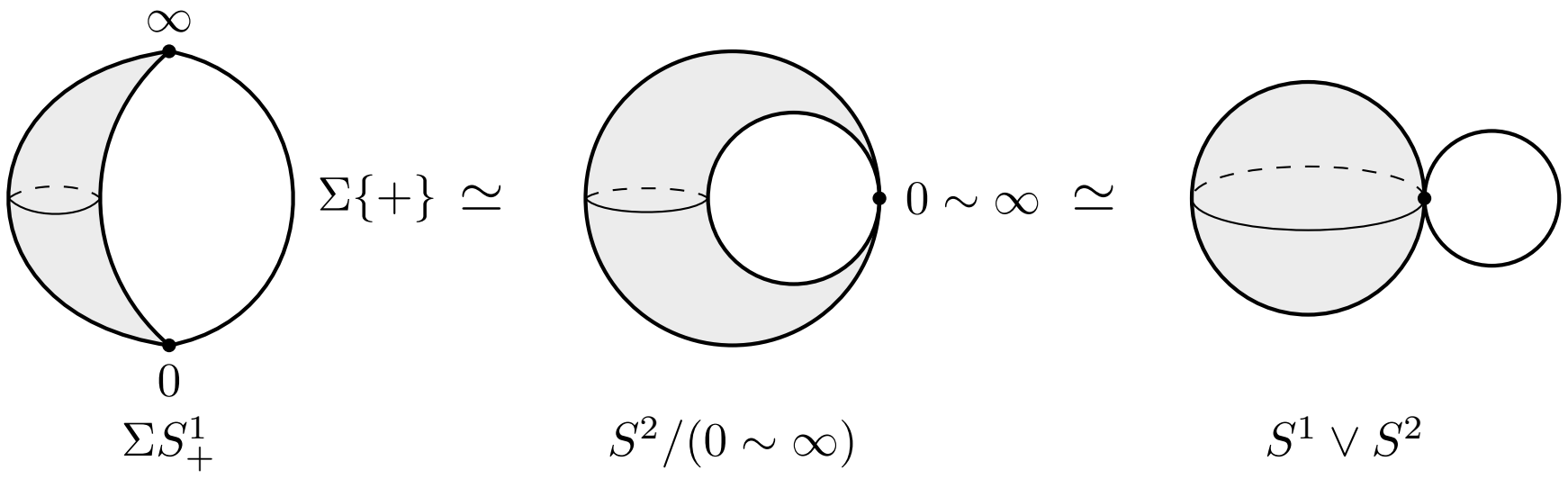

Consider $X=\Sigma S^1_+\simeq S^2/(0\sim\infty)$, which is $S^2$ with two points pinched together and is also homotopy equivalent to $S^1\vee S^2$, as illustrated in Figure~\ref{fig:pinched}. Here and below, $Y_+$ denotes a space $Y$ with a disjoint base point added. The space $X$ would be useful when considering a theory originally living in $\bR^2$, but with a region around $0\in\bR^2$ inaccessible (e.g.~the geometry for the Aharonov--Bohm effect). Then in the Pontryagin--Thom construction, one way to prevent the defect from appearing around $0$ is by identifying that region with the base point $\infty$, leading to such a non-manifold $X$.

As $X$ is a suspension and thus $[X,S^1]\simeq \bZ$ is a group, we have a $[X,S^1]^\vee\simeq \U(1)$ classification of line defects. What is this physically? 

A domain wall winding the origin would separate the plane into two regions. As the normal bundle has a framing, there is a ``higher'' region (normal vector pointing toward) and ``lower'' region (normal vector pointing away). When there are multiple domain walls, we can associate an integer number---which we refer to as ``height''---to each region, normalized such that the base point is at height zero. Notice that, even when all the domain walls are of the same type, now there are non-trivial configurations up to framed cobordisms, because regions of different heights can never be merged while keeping the framings on the domain walls consistent and, furthermore, one cannot shrink the highest region consecutively as in the $S^2$ or $\bR^2$ case. 

The cobordism classes are thus classified by $\bZ$, and $m\in\bZ$---the winding number---is represented by $m$ positively framed (or $-m$ negatively framed) concentric circles in the plane. From the dual perspective, given a framed SPT labeled by  $\theta\in \U(1)$, its partition function is then $e^{im\theta}$ with $m$ the winding number.

One can now relate to the Aharonov--Bohm effect considering an $\bR$-valued gauge field with flux tube through the forbidden region around $0$, and $\theta$ would then classify charges of its Wilson lines.

This is a good illustration of the physical meaning of additional pieces in ``$[X,S^k]^\vee$'' when $X$ has a more interesting topology, although we will not pursue more general $X$ in detail but instead move to the next topic: symmetry, where, somewhat surprisingly, the same non-manifold geometry would resurface in a similar way but via a different mechanism.

\subsection{Refinement by symmetry}\label{sec:symmetry}

We now consider the case where the defect also has a $G$-symmetry---in other words, we are looking at ``framed $G$-SPTs.'' Compared to the more familiar case of $G$-SPTs, we now need to be more precise about the fate of $G$ in the bulk. There are several scenarios as $G$ can either be related to a global internal symmetry in the bulk, a space-time symmetry, or not a global symmetry at all (either gauged or simply absent). Even in the first scenario, there are several possibilities (e.g.~a higher-form symmetry in the bulk descending to $G$), and in each case one needs to also specify the data for the related symmetry (e.g.~the $G$-bundle) over $X$. The second scenario would be relevant for orientifold and orbifold singularities, but as mentioned before, we will not study these due to the lack of a description in terms of a defect path integral. 

Therefore, our focus will be on the third scenario, where $G$ either becomes a gauge symmetry in the bulk or acts trivially. One way to have such a symmetry is when the bulk theory is a gauge theory with the gauge field satisfying a Dirichlet-like boundary condition, with the prototypical examples being Wilson lines.

The data for a $G$-bundle on $M$ can be captured by a map to $\rB G$, and it is in fact straightforward to generalize this to an arbitrary target $Y$, including the following special cases:
\begin{itemize}
    \item $Y=B^{p+1}(A)$, with $A$ an abelian group, for a $p$-form $A$-symmetry. When $A$ is discrete, this is the same as the Eilenberg--MacLane space $K(A,p+1)$.

    \item $Y$ a homotopy $m$-type, for an $m$-group symmetry. The simplest case for this is $m=1$, for which we have $Y=K(G,1)$ with $G=\pi_1(Y)$ a discrete group. The next simplest is when $m=2$, and the data for $Y$ is its $\pi_1$ and $\pi_2$ (as a module over the former), together with a Postnikov invariant $k_Y\in H^3(\pi_1,\pi_2)$.
    \item $Y=\rB G$, which is included in the previous cases if $G$ is either abelian or discrete. However, $G$ can also be a general continuous group.
    \item $Y$ is a manifold. This would naturally arise if the bulk theory is itself a sigma model to $Y$, and the sigma fields can become background fields from the point of view of the defect.
\end{itemize}

In such a setting, one has a generalized Pontryagin--Thom isomorphism identifying cobordism classes of submanifolds in $X$ with a $Y$-structure with the homotopy classes of maps from $X$ to $\Sigma^k Y_+$ (see e.g.~\cite[Prop.~4.1]{BuoncristianoRourkeSanderson1976}). Here,
\begin{equation}
    \Sigma^k Y_+\simeq S^k\wedge Y_+\simeq S^k\times Y/\{*\}\times Y\simeq \mathrm{Th}(\underline{\bR^k}\to Y) 
\end{equation}is the Thom space of the trivial rank-$k$ bundle over $Y$.\footnote{For this generalized version of Pontryagin--Thom isomorphism, in one direction, it is given by a collapse map similar to the original case except that the target is now naturally $\mathrm{Th}(\underline{\bR^k}\to Y)$. In the other direction, the pre-image of a generic $X\to \mathrm{Th}(\underline{\bR^k}\to Y)$ over the zero section gives the submanifold, equipped with the map to $Y$. }

When $X=S^n$, the set $[X,\Sigma^k Y_+]$ is a group, and one can dualize to obtain the following conjecture,
\begin{equation}
\left\{
\begin{gathered}
(n-k)\text{-dimensional framed SPT}\\[-0.3em]
\text{with }Y\text{-structure in an }\bR^n\text{ bulk}
\end{gathered}
\right\}/\text{deformations}
 \; \simeq \; \pi_n(\Sigma^kY_+)^\vee.
\end{equation}

In the stable range, $n\le 2k-2$, the right-hand side simply becomes the dual of the stable homotopy group $\pi_d^{\rm st}(Y_+)\simeq \pi_d^{\rm st}(Y)\oplus \pi_d(\bS)$, causing the framing part and the $Y$-structure part to completely decouple. When $Y$ is the projective space $\RP^\infty\simeq\rB\bZ_2,\;\CP^\infty\simeq \rB\U(1)$ and $\mathbb{HP}^\infty\simeq\rB\SU(2)$, the low-degree stable homotopy groups $\pi_d^{\rm st}(Y)$ of them can be found in \cite{Liulevicius1963Theorem}.

The story would be more interesting once we replace framing with a weaker structure, but for now, to get some interesting interplay between framing and $Y$-structure, one should look in the unstable range with $n>2k-2$.

\subsubsection{Examples with $\bZ_2$ symmetry}

For concreteness, we will now take $Y=\rB\bZ_2=\RP^\infty$. The lowest homotopy groups of $\Sigma^kY_+$, for which we use the shorthand $\Sigma^k_+Y$, are 
\begin{center}
        \begin{tabular}{c|c|c|c|c}
        $\pi_{d+k}(\Sigma^k_+\rB\bZ_2)$ & $k=0$ & 1 & 2 & 3 \\\hline
         $d=0$& $\{0,1\}$ & $\bZ$ & $\bZ$ &  $\bZ$ \\
         $d=1$& 0 & $\bZ_2^\bZ$ & $\bZ\oplus \bZ_2$ & $\bZ_2^2$ \\
         $d=2$& 0 & $\bZ_2^\bZ\oplus\bZ_2^{\binom{\bZ}{2}}$ & $\bZ_2^3$ &  $\bZ_2^2$
         \end{tabular}
\end{center}
where
\begin{equation}
    \bZ_2^\bZ=\bigoplus_{i\in \bZ}\bZ_2\quad \text{and}\quad \bZ_2^{\binom{\bZ}{2}}=\bigoplus_{\substack{i<j \\ i,j\in \bZ}}\bZ_2
\end{equation}
are infinite copies of $\bZ_2$'s, one for every integer or every pair of integers. Next we will break down some of the simplest cases in the dual/defect perspective.

\paragraph{Point operators.} For $d=0$, the classification is exactly the same as the cases without the $\bZ_2$ symmetry, which indicates that there is no way to use the $\bZ_2$ symmetry to obtain a more interesting framed SPT. In the special case of $k=0$, one has $\pi_0(\RP^{\infty}_+)$ which is not a group but a two-element set. This is also similar to before, with the two elements representing the empty and non-empty subset of $X=*$. Notice that the non-trivial element now represents a map of the ``non-zero point'' in $S^0$ to $\RP^{\infty}$, but it cannot avoid the zero section and thus represents the non-empty configuration. For higher values of $k$, the homotopy group $\pi_k(S^k\vee\Sigma^k\RP^\infty)\simeq\bZ$ is generated by maps to the first summand, while $\Sigma^k\RP^\infty$ is $k$-connected. 

\paragraph{Line operators in 3d or higher.} For $d=1$, one certainly expects the classification to be richer, as, at the very least, one can have a 1d $\bZ_2$ SPT---given by the $\bZ_2$ Wilson line for the sign representation---stacked on top of a framed SPT to at least get a $\bZ_2$ factor. This is indeed what happens for $n=3$ or higher, where one just has the anyon-boson-fermion trichotomy together with the additional $\bZ_2$. 

\paragraph{Domain walls in 2d.} For $n=2$, instead of a single $\bZ_2$ from Wilson lines for the $\bZ_2$ gauge theory, one gets infinite copies, due to a non-trivial interplay between the two summands in $\Sigma\RP^\infty_+\simeq S^1\vee\Sigma\RP^\infty$. Namely, the map from $S^2$ can first wind $m\in\bZ$ times along $S^1$, before wrapping the $\Sigma\RP^\infty$ part, which has $\pi_2(\Sigma\RP^\infty)\simeq \bZ_2$. As long as it wraps non-trivially on $\Sigma\RP^\infty$, one gets a generator $e_m$ that is different for each $m$. In this way, given any finite subset of $\bZ$, one can construct a ``bundle of balloons'' from the sum of the above procedures, giving $\bZ_2^\bZ=\bigoplus_{m\in \bZ}\bZ_2$. 

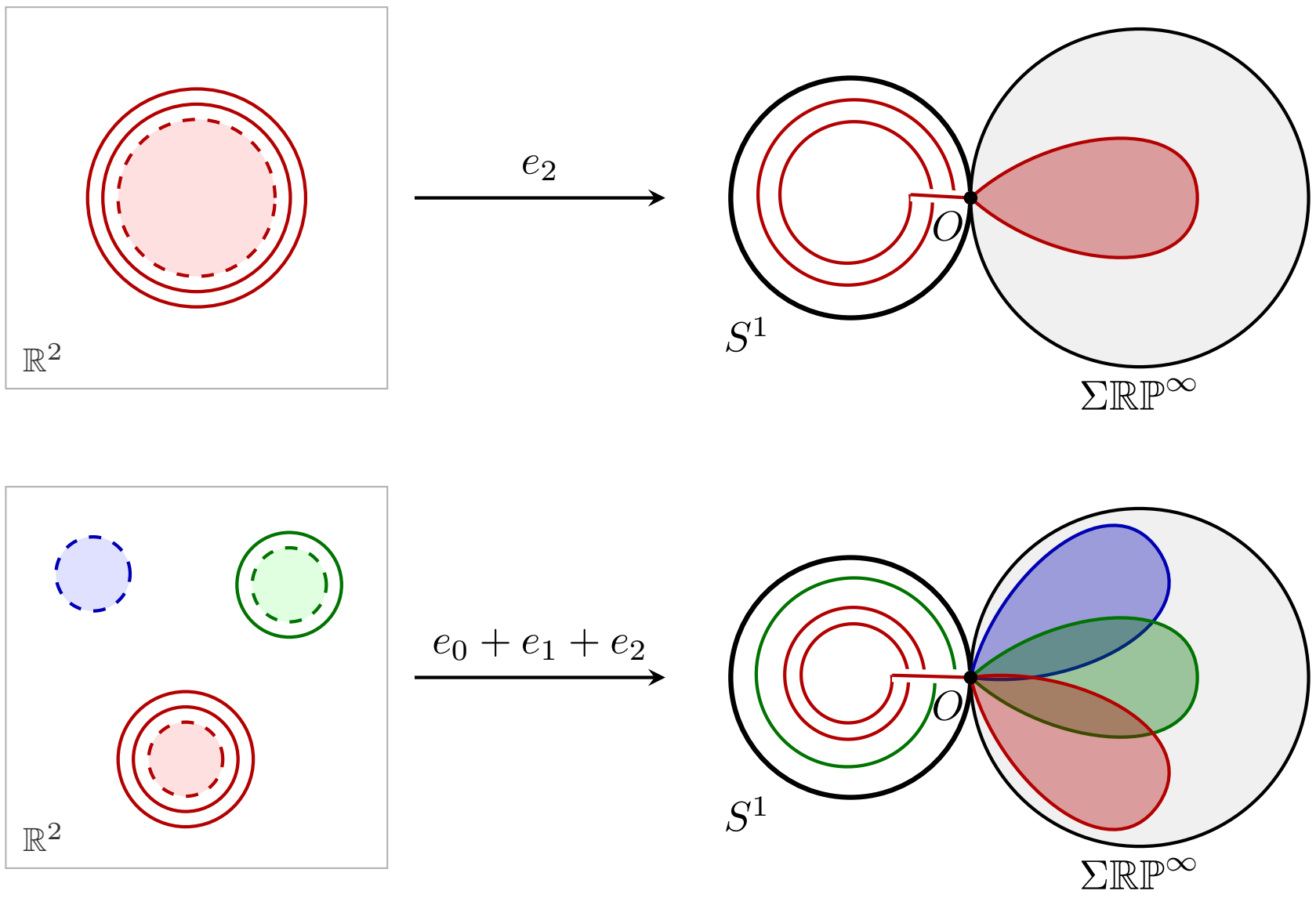
\begin{figure}[ht]
\centering
\begin{tikzpicture}[scale=0.92,>=stealth,
  h0/.style={blue!70!black}, h1/.style={green!45!black}, h2/.style={red!70!black},
  over/.style={preaction={draw=white,line width=3.2pt}},
  balloon/.style={thick,fill opacity=0.35,draw opacity=1}]
  \def\balloon#1#2{\draw[balloon,draw=#1,fill=#1,rotate around={#2:(1.1,0)},scale around={1.3:(1.1,0)}]
      (1.1,0) .. controls (1.65,0.5) and (2.7,0.62) .. (2.7,0) .. controls (2.7,-0.62) and (1.65,-0.5) .. (1.1,0);}
  \begin{scope}[yshift=0cm]
    \begin{scope}[xshift=0cm]
      \draw[gray!60] (-1.75,-1.75) rectangle (1.75,1.75);
      \node[font=\scriptsize,anchor=south west,gray!40!black] at (-1.75,-1.75) {$\bR^2$};
      \draw[thick,h2] (0,0) circle (1.0);
      \draw[thick,h2] (0,0) circle (0.86);
      \draw[thick,h2,dashed,fill=red!12] (0,0) circle (0.72);
    \end{scope}
    \draw[->,thick] (2.0,0) -- node[above,font=\footnotesize] {$e_2$} (4.3,0);
    \begin{scope}[xshift=6.0cm]
      \draw[very thick] (0,0) circle (1.1);
      \draw[thick,fill=gray!12] (2.65,0) circle (1.55);
      \node[font=\footnotesize] at (-0.95,-1.25) {$S^1$};
      \node[font=\footnotesize] at (2.65,-1.8) {$\Sigma\RP^\infty$};

      \draw[thick,h2] (1.1,0) -- (0.95,0.06)
        plot[domain=0.06:12.63,samples=180,smooth,variable=\t] ({(0.95-0.032*\t)*cos(\t r)},{(0.95-0.032*\t)*sin(\t r)});
      \draw[thick,h2,over] (0.55,0.03) -- (1.1,0);
      \balloon{red!70!black}{0}
      \fill (1.1,0) circle (1.8pt);
      \node[font=\footnotesize,anchor=north east,inner sep=0.5pt] at (1.07,-0.1) {$O$};
    \end{scope}
  \end{scope}
  \begin{scope}[yshift=-4.4cm]
    \begin{scope}[xshift=0cm]
      \draw[gray!60] (-1.75,-1.75) rectangle (1.75,1.75);
      \node[font=\scriptsize,anchor=south west,gray!40!black] at (-1.75,-1.75) {$\bR^2$};
      \draw[thick,h0,dashed,fill=blue!12] (-0.95,0.95) circle (0.34);
      \draw[thick,h1] (0.85,0.85) circle (0.48);
      \draw[thick,h1,dashed,fill=green!12] (0.85,0.85) circle (0.34);
      \draw[thick,h2] (-0.1,-0.75) circle (0.62);
      \draw[thick,h2] (-0.1,-0.75) circle (0.48);
      \draw[thick,h2,dashed,fill=red!12] (-0.1,-0.75) circle (0.34);
    \end{scope}
    \draw[->,thick] (2.0,0) -- node[above,font=\footnotesize] {$e_0+e_1+e_2$} (4.3,0);
    \begin{scope}[xshift=6.0cm]
      \draw[very thick] (0,0) circle (1.1);
      \draw[thick,fill=gray!12] (2.65,0) circle (1.55);
      \node[font=\footnotesize] at (-0.95,-1.25) {$S^1$};
      \node[font=\footnotesize] at (2.65,-1.8) {$\Sigma\RP^\infty$};
      \draw[thick,h1] (1.1,0) -- (0.96,0.06)
        plot[domain=0.06:6.34,samples=110,smooth,variable=\t] ({(0.96-0.03*\t)*cos(\t r)},{(0.96-0.03*\t)*sin(\t r)});
      \draw[thick,h1,over] (0.77,0.03) -- (1.1,0);
      \draw[thick,h2] (1.1,0) -- (0.68,0.04)
        plot[domain=0.06:12.63,samples=180,smooth,variable=\t] ({(0.68-0.024*\t)*cos(\t r)},{(0.68-0.024*\t)*sin(\t r)});
      \draw[thick,h2,over] (0.38,0.02) -- (1.1,0);
      \balloon{blue!70!black}{34}
      \balloon{green!45!black}{0}
      \balloon{red!70!black}{-34}
      \fill (1.1,0) circle (1.8pt);
      \node[font=\footnotesize,anchor=north east,inner sep=0.5pt] at (1.07,-0.1) {$O$};
    \end{scope}
  \end{scope}
\end{tikzpicture}
\caption{``Bundle of balloons'' for domain walls in 2d with a $\bZ_2$ symmetry. Left: the pre-image pattern in $\bR^2$, with framed circles (pre-image of the meeting point $O$) carrying trivial (solid) or non-trivial (dashed) $\bZ_2$ holonomy. Right: the corresponding map to $\Sigma\RP^\infty_+\simeq S^1\vee\Sigma\RP^\infty$, following a path from $\infty$ to the center: each solid circle crossed makes the ``string'' wind once around the $S^1$ summand, and the disk inside the dashed circle wraps the $\Sigma\RP^\infty$ summand, the ``balloon.'' Top: the generator $e_2$, whose string winds twice. Bottom: three separate sets of concentric circles give $e_0+e_1+e_2$, three balloons whose strings wind $0$ ({\color{blue!70!black}blue}), $1$ ({\color{green!45!black}green}) and $2$ ({\color{red!70!black}red}) times.}
\label{fig:balloons}
\end{figure}

The cobordism class of $e_m$ can be represented by $m$ positively framed concentric circles with trivial $\bZ_2$ holonomy and an additional innermost circle with a non-trivial $\bZ_2$ holonomy. This is very similar to the Aharonov--Bohm geometry, but what prevents the innermost circle from contracting in the present case is the non-trivial $\bZ_2$ connection. This is illustrated in Figure~\ref{fig:balloons}.

Each such configuration represents an order-2 operation as $2e_m=0$, and is not purely a change of framing, but instead ``turning on/off the $\bZ_2$ holonomy at height $m$.'' The behavior of the domain wall under all these operations is thus characterized by a $\bZ$-collection of $\bZ_2$ charges, living exactly in $(\bZ_2^\bZ)^\vee\simeq \prod_{i\in \bZ}\bZ_2$.

\paragraph{Strings in 5d or higher.} We will finish the discussion of framed $G$-SPTs with $d=2$ for string defects. For $k\ge 3$, we have  $\pi_{d+k}(\Sigma^k_+\rB\bZ_2)^\vee\simeq \bZ_2\oplus\bZ_2$, with the two copies given by respectively Arf invariant of the spin structure of the surface and that of the $\bZ_2$-twisted spin structure.\footnote{Alternatively, via a change of basis, the second factor can be parametrized by the relative Arf invariant $q(A_{\bZ_2})$, which is the difference between two Arf invariants, so that it is zero for the trivial connection. This is exactly the quadratic form on $H^1(M,\bZ_2)$ given by the spin structure, evaluated at the $\bZ_2$-connection $A_{\bZ_2}$.}

\paragraph{Strings in 4d.} For $n=4$ and $k=2$, there is an additional $\bZ_2$ for the following reason. Recall that the $\SO(2)$-connection of the normal bundle gives a map $M\to S^1$, and the pre-image of a generic point can have either trivial or non-trivial cobordism class classified by $\pi_4(S^3)\simeq \bZ_2$. Without the $\bZ_2$ symmetry, this is just a different way to reproduce the Arf invariant of the surface, but now, the pre-image can also carry $\bZ_2$-holonomy, which turns out to be independent of the Arf invariant of the $\bZ_2$-twisted spin structure on the string worldsheet.\footnote{To see this, one can assume that $M=T^2$ with $\gamma\subset T^2$ being the pre-image. Notice that if the other cycle has non-bounding spin structure and non-trivial $\bZ_2$-holonomy, the Arf invariant of the $\bZ_2$-twisted spin structure is zero, but one can still have either trivial or non-trivial holonomy along $\gamma$.}  

This physics analysis is in parallel with the computation of the homotopy group via the Hilton--Milnor theorem, which gives
\begin{equation}
\pi_4(\Sigma^2_+\rB\bZ_2)=\pi_4(S^2\vee\Sigma^2\rB\bZ_2)=\pi_4(S^2)\oplus\pi_4(\Sigma^2\rB\bZ_2)\oplus \pi_4(\Sigma(S^1\wedge \Sigma\rB\bZ_2))
\end{equation}
being three copies of $\bZ_2$ from the framing $\pi_4(S^2)$, the $\bZ_2$-connection $\pi_4(\Sigma^2\rB\bZ_2)$, and a mixed term $\pi_4(\Sigma(S^1\wedge \Sigma\rB\bZ_2))=\pi_4(\Sigma^3\rB\bZ_2)$. These are expected to be exactly what are detected by the two Arf invariants and the procedure proposed above using both the framing and the $\bZ_2$-connection.

\paragraph{Domain walls in 3d.} For $n=3$, the string defects are again domain walls, and via a procedure similar to the domain walls in the $n=2$ case, one can turn on a $\bZ_2$-twisted spin Arf invariant at height $m$ for any $m\in \bZ$. The corresponding cobordism class can be represented by the configuration of $m$ concentric spheres with an innermost Riemann surface with non-trivial $\bZ_2$-twisted spin Arf invariant (and hence not contractible). One can also choose the representative to be $m+1$ concentric tori with only the innermost one supporting a non-trivial connection. These operators give charges again in $(\bZ_2^\bZ)^\vee$. But in addition to such a ``bundle of balloons'' configuration, one can also have a collection of Hopf links of such tori with different heights. The response of the framed $\bZ_2$-SPT on the defect under connected sums with these configurations is given by the charges in the dual of $\bZ_2^{\binom{\bZ}{2}}$. 

Again this analysis exactly parallels the computation of the homotopy group via the Hilton--Milnor theorem,
\begin{equation}
\pi_3(\Sigma^1_+\rB\bZ_2)=\pi_3\left(\bigvee_{i\in\bZ}\Sigma\rB\bZ_2\right)=\bigoplus_{i\in\bZ}\pi_3(\Sigma\rB\bZ_2)\oplus\bigoplus_{\substack{i<j \\ i,j\in \bZ}}\pi_3(\Sigma\rB\bZ_2\wedge \rB\bZ_2).
\end{equation}
Here we have used the fact that the higher homotopy groups of $\Sigma^1_+\rB\bZ_2$ are identical to those of its universal cover, which is homotopy equivalent to $\bZ$-copies of $\Sigma\rB\bZ_2$. The summand $\pi_3(\Sigma\rB\bZ_2\wedge \rB\bZ_2)$ can be computed by noticing that this space is 2-connected, and the Hurewicz isomorphism identifies its $\pi_3$ with $H_3$, which is also $\bZ_2$ via a computation using the Künneth theorem. 

Notice that it is not a coincidence that the Hopf link appears again. In fact, each mixed term is obtained by post-composing the Whitehead product map $S^3\to S^2\vee S^2$ with a map to two summands in $\bigvee_{i\in\bZ}\Sigma\rB\bZ_2$. Identifying the pre-image of the zero sections then leads exactly to two tori living inside the two linked solid tori in the Heegaard decomposition of $S^3$. Notice that it is then easy to see that we only need to count unordered pairs of $(i,j)$, as the two components of the Hopf link can be swapped in a continuous manner. 

In fact, the mixed term for the $n=4$ case also has an interpretation via Whitehead product, which we will leave to the reader.

\subsection{Other structures}

So far we have been focusing on the classification of defects according to their response to a change in the normal framing. As framing is the strongest type of structure, defects that only require weaker structure can also be classified in this way, but the resulting classification can be superfluous (i.e.~many charges not realizable) and ineffective (i.e.~many classes are grouped together). In this section, we will ``go down the Whitehead tower'' and discuss the classification when only a string structure, spin structure, or orientation on the normal bundle is needed (or even just unoriented). We will in fact start the discussion with a general $G$-structure, in a sense generalizing the previous discussion when $G$ is only a global symmetry on the defect.

\subsubsection{Defect with normal $G$-structure}

A normal $G$-structure for a submanifold $M\subset X$ is given by a map 
\begin{equation}
   \phi_{G,k}:\quad  \rB G\longrightarrow \BO(k)
\end{equation}
together with a lift of the classifying map $M\to \BO(k)$ to $\rB G$. This becomes framing when $G$ is trivial and an internal $G$-symmetry when $\phi_{G,k}$ is trivial. The $G=\O(k)$ case is when the normal bundle is allowed to be unoriented, with no reduction of the structure group, and what we refer to as a normal orientation, spin, and string structure is when $G$ is taken to be SO$(k)$, Spin$(k)$ and String$(k)$ with $\phi_{G,k}$ being the maps in the ``Whitehead tower'' of $\BO(k)$,\footnote{Notice that it only becomes the literal Whitehead tower for large $k$. Also, for String$(k)$, we take $\rB\mathrm{String}(k)$ to be the homotopy fiber of $p_1/2:\rB\Spin(k)\to K(\bZ,4)$, so that a normal String$(k)$-structure is a trivialization of $p_1/2$ of the normal bundle, i.e.~a string structure on the stable normal bundle. For small $k$ this differs from defining String$(k)$ as the 3-connected cover of the group $\Spin(k)$. For instance, $p_1/2$ restricts to twice a generator of $H^4(\rB\Spin(3);\bZ)$, so that $\pi_3(\rB\mathrm{String}(3))\simeq\bZ_2$ with our choice, whereas it vanishes for the 3-connected cover. The two choices give different homotopy groups for most of the entries with $k\le2$, and for $d=3$ also for $k=3,4$ \cite{Note}.}
\begin{equation}
    \ldots\to \rB\mathrm{String}(k)\to\rB\Spin(k)\to\rB\SO(k)\to\BO(k).
\end{equation}

Pulling back the universal rank-$k$ vector bundle over $\BO(k)$ along $\phi_{G,k}$, one has a bundle $V_{G,k}$ over B$G$, and one can consider its Thom space Th$(V_{G,k})$, given by first taking the one-point compactification of each fiber and identifying all the new points to a base point at $\infty$. Then any submanifold $M\subset X$ (avoiding the base point) with a normal $G$-structure gives a map $X\to \mathrm{Th}(V_{G,k})$. The Pontryagin--Thom isomorphism in this generalized setting would assert that the homotopy classes of such maps $[X, \mathrm{Th}(V_{G,k})]$ are in bijection with cobordism classes of codimension-$k$ submanifolds with normal $G$-structure in $X$. The proof follows from the usual argument in the framed case but adapted to the case with normal $G$-structures~\cite{Note} (cf.~\cite{Thom1954,Stong1968,Lashof1963} for proofs of closely related statements).

Stated in this generality, there are also many other possibilities beyond the examples given before, including Pin$^+(k)$, Pin$^-(k)$, Spin$^c(k)$, Spin-SU(2), etc., where the global symmetry combines non-trivially with the structure group.\footnote{There is another interesting possibility to also involve the tangent bundle in a non-trivial way, in addition to the structure obtained by demanding that it is the orthogonal complement of the normal bundle. For example, one can require a certain relation between the tangent and normal bundle. This would be relevant when, e.g.,~$M$ is a calibrated submanifold of $X$. However, it is not clear to us whether the Pontryagin--Thom isomorphism still holds in this more general setting, and therefore we will leave it to future work.} While these are no doubt interesting, we will be primarily concerned with the case that $G$ is either O$(k)$, SO$(k)$, Spin$(k)$, String$(k)$, or these times a $\bZ_2$ factor, for which computation is still manageable. We will also restrict ourselves to the trivial bulk geometry with $X=S^n\simeq \bR^n\cup \{\infty\}$. Then the Thom space will be MO($k$), MSO($k$), MSpin($k$), MString($k$), or these smashed with $\RP^\infty_+$, and we will discuss some of their homotopy groups and the implied classification.

Extended results, maps between the groups, details of calculations and references can be found in \cite{Note}.

\subsubsection{The unoriented case}

Allowing unoriented normal bundle (and hence tangent bundle) would restrict us to those operators that are invariant under time-reversal. We have the following homotopy groups for $d\le 2$:

\begin{center}
        \begin{tabular}{c|c|c|c|c}
        $\pi_{d+k}(\mathrm{MO}(k){\color{blue}\wedge \RP^\infty_+})$ & $k=0$ & 1 & 2 & 3 \\\hline
         $d=0$& $\{0,1\}$ & $\bZ_2$ & $\bZ_2$ &  $\bZ_2$ \\
         $d=1$& 0 & 0 ({\color{blue}$\bZ_2$}) & 0 ({\color{blue}$\bZ_2$}) & 0 ({\color{blue}$\bZ_2$}) \\
         $d=2$& 0 & 0 ({\color{blue}$\bZ_2$}) & $\bZ$ ({\color{blue}$\bZ\oplus\bZ_4$}) &  $\bZ_2$ ({\color{blue}$\bZ_2^2$})
         \end{tabular}
\end{center}
Here the blue entries are for the case with a $\bZ_2$ symmetry.

The $d=0$ row is almost identical to that for the framed case, except that $\bZ$ is reduced mod-2 to $\bZ_2$, as two unoriented points can bound an interval. In the dual picture, this reduction is stating that a topological point operator can only have defect partition function $\pm1$ to be time-reversal invariant.

For $d=1$, a circle can now be capped off by a disk, unless it has a $\bZ_2$ holonomy. The sign representation of this $\bZ_2$ can be thought of as the non-trivial Wilson line of the $\bZ_2$ gauge theory, which indeed has time-reversal symmetry as it is a real representation.

For $d=2$ without the $\bZ_2$ symmetry, the stable group is $\bZ_2$, represented by $\RP^2$. Notice that any oriented 2-manifold bounds a handlebody, while $\RP^2\# \RP^2\simeq \partial(D^2\tilde\times S^1)$ is a Klein bottle, which is the boundary of a twisted disk bundle over a circle.

However, $\RP^2$, or any closed non-orientable 2-manifold, cannot be embedded in $\bR^3$, hence we get 0 for $n=3$. A more interesting case is when $n=4$, where one actually gets $\bZ$---in sharp contrast with the familiar fact in the stable range where $\pi_d(\mathrm{MO})$ is a $\bZ_2$-vector space detected by Stiefel--Whitney numbers.

This $\bZ$ summand is related to the existence of the twisted Euler class of the normal bundle $\chi(\nu)\in H^2(M,\tilde\bZ)\simeq \bZ$ as a cobordism invariant. This invariant is given by a signed count of a transverse section of the normal bundle, and it is $\bZ$ valued as the counting actually only depends on the orientation of $\bR^4$, not the local orientation of $\nu$ and $T_M$ individually.\footnote{This is also a good example for structures on the normal bundle better behaving than those on the tangent bundle (e.g.~Euler number of the tangent bundle won't be preserved), due to the fact that the normal bundle extends over the family $M\times [0,1]\subset X\times [0,1]$, while the tangent bundle doesn't---at least without adding another direction.  } It is actually always even, as the mod-2 intersection number of $M\subset \bR^4$ vanishes. The dual of this group will be the $\U(1)$ charges of an anyon-like string in 4d, captured by a topological term $\frac{1}{2}\theta\cdot \chi(\nu)$. This is a local expression, as $\chi(\nu)$ can be expressed as an integral of the local curvature 2-form of the normal bundle, but it would be interesting to realize this with a physical system without putting in this term by hand.

With a $\bZ_2$ symmetry, one has $\bZ_2^2$ in the stable range, with the additional generator represented by $\RP^2$ with a non-trivial $\bZ_2$ holonomy. This generator is also of order two, as the connected sum with itself gives a Klein bottle with a trivial $\bZ_2$-connection. However, if one takes the connected sum with an $\RP^2$ equipped with a trivial $\bZ_2$ holonomy, then one will get a Klein bottle with a non-trivial holonomy along the fiber $S^1$, preventing it from being null-cobordant (note that a non-trivial $\bZ_2$ holonomy over the base $S^1$ would extend to the twisted disk bundle). This is ``the third element'' in $\bZ_2\times \bZ_2$. 

In 3d, now an $\RP^2$ cannot embed, but a torus (or any Riemann surface of non-zero genus) in $\bR^3$ with a $\bZ_2$ holonomy along a cycle that is contractible inside is not null-cobordant, as the connection cannot extend over the inside. This is a purely unstable phenomenon, as this $\bZ_2$ becomes zero after stabilization, and therefore it would be very interesting to understand from the physics side how to detect it via a topological term on the string worldsheet. 

In 4d, instead of an additional $\bZ_2$, one has a $\bZ_4$ factor, measured by the Rokhlin--Guillou--Marin quadratic form \cite{GuillouMarin1986}. This can be understood as the quadratic refinement 
\begin{equation}
    q_M:\quad H^1(M,\bZ_2) \longrightarrow \bZ_4 
\end{equation}
of the intersection form of $M$ associated with a canonical Pin$^-$ structure of this embedded surface in $S^4$ \cite{KirbyTaylor1990}. The quadratic form has an ABK invariant $\beta(q_M)\in\bZ_8$, which gives the $\bZ_8$-valued Pin$^-$-cobordism class of $M$. However, this turns out to be simply the mod-8 reduction of $\chi(\nu)/2$ (up to a sign convention), while the additional $\bZ_4$ is given by evaluating $q_M$ on the $\bZ_2$ gauge field $A$. Alternatively, it is half of the difference between the ABK invariants of the natural Pin$^-$ structure $s$ and the shifted one $s+A$, 
\begin{equation}\label{KirbyTaylor}
    \beta(q_{M,s})-\beta(q_{M,s+A})\equiv 2q_M(A) \pmod 8.
\end{equation}
This is very similar to some of the previous cases where we used the Arf invariant for a shifted spin structure to obtain the invariant for framed cobordism classes.

\subsubsection{With orientation}

The orientation of the normal bundle gives the orientation of $M$. Therefore, in a sense, this is the most ``minimal'' and familiar case, as a usual physical theory almost by definition requires an orientation (e.g.~to write down an action functional), and it in general does not have time-reversal symmetry to be defined on an unorientable worldvolume. The relevant homotopy groups are
\begin{center}
        \begin{tabular}{c|c|c|c|c}
        $\pi_{d+k}(\mathrm{MSO}(k){\color{blue}\wedge \RP^\infty_+})$ & $k=0$ & 1 & 2 & 3 \\\hline
         $d=0$& $\{0,1\}$ & $\bZ$ & $\bZ$ &  $\bZ$ \\
         $d=1$& 0 & 0 ({\color{blue}$\bZ_2^\bZ$}) & 0 ({\color{blue}$\bZ_2$}) & 0 ({\color{blue}$\bZ_2$}) \\
         $d=2$& 0 & 0 ({\color{blue}$\bZ_2^\bZ\oplus\bZ_2^{\binom{\bZ}{2}}$}) & 0 ({\color{blue}$\bZ_2$}) &  0 
         \end{tabular}
\end{center}
For $d=0$, the groups are identical to the framed case. Without the $\bZ_2$-connection, the oriented cobordism groups are trivial for $d=1$, 2, and 3. With a $\bZ_2$ symmetry, we have some non-trivial homotopy groups, but all the blue entries of the table are almost exactly the same as the additional summands acquired when we turn on the $\bZ_2$-connection in the framed case, and their explanations are also the same, which we will not repeat here except for $d=k=2$. There, one only acquires a single copy of $\bZ_2$, which disappears in the stable range, instead of adding two copies with one of them disappearing after stabilization.

For $M\subset \bR^4$, one might wonder whether one can still define a $\bZ$-invariant from the twisted Euler number. Unfortunately, this simply vanishes as it would measure the self intersection of $M$ in this case, which is zero as it lives in $\bR^4$. This is similar to the non-orientable case, but there, only the mod-2 intersection number vanishes, leading to $\chi(\nu)\equiv 0\pmod2$ only.

In fact, as MSO$(2)\simeq\CP^\infty\simeq K(\bZ,2)$ using the contractibility of the unit circle bundle (which is $S^{\infty}$), the entire $k=2$ column vanishes except for $d=0$. (The same applies to MSO$(1)\simeq S^1\simeq K(\bZ,1)$.) 

The Pin$^-$-structure on $M$ just becomes a spin structure, and the quadratic refinement $q_M$ only hits the even numbers $\bZ_2\subset\bZ_4$, giving the information of which cycles in $H_1(M,\bZ_2)$ are bounding. Therefore, if we turn on the $\bZ_2$ background gauge field, one now only has a $\bZ_2$-valued invariant given by $q_M(A_{\bZ_2})$. If $q_M(A_{\bZ_2})\neq 0$, the Poincaré-dual of $A_{\bZ_2}$ is non-bounding hence not shrinkable. But a cycle that intersects it would have non-trivial $\bZ_2$ holonomy, hence also not shrinkable. Therefore, $M$ cannot be null-cobordant. This is in fact the same as the Arf invariant of the $\bZ_2$-twisted spin structure, as $\beta(q_{M,s})=4\mathrm{Arf}(s)$, and \eqref{KirbyTaylor} becomes 
\begin{equation}
    \mathrm{Arf}(s)-\mathrm{Arf}(s+A)\equiv \frac{q_{M,s}(A)}{2}\pmod 2.
\end{equation}

Similar to the unoriented case, as the induced spin structure on $M$ and $q_M$ can only be defined for surfaces in 4-manifolds, this $\bZ_2$ disappears after moving to $k=3$.

\subsubsection{String and spin structure}

As we are only considering $d\le 2$ to simplify the discussion, there is no difference between string and spin structures for our purposes. As a spin structure on the normal bundle also gives a spin structure on the tangent bundle, one might expect that the homotopy groups would look like $\Omega^\Spin_d$. However, it turns out that we will have some very large groups for $k=1$:
\begin{center}
        \begin{tabular}{c|c|c|c|c}
        $\pi_{d+k}(\mathrm{MSpin}(k){\color{blue}\wedge \RP^\infty_+})$ & $k=0$ & 1 & 2 & 3 \\\hline
         $d=0$& $\{0,1\}$ & $\bZ$ & $\bZ$ &  $\bZ$ \\
         $d=1$& 0 & $\bZ_2^\bZ$ ({\color{blue}$\bZ_2^{2\bZ}$}) & $\bZ_2$ ({\color{blue}$\bZ_2^2$}) & $\bZ_2$ ({\color{blue}$\bZ_2^2$}) \\
         $d=2$& 0 & $\bZ_2^\bZ\oplus\bZ_2^{\binom{\bZ}{2}}$ ({\color{blue}$\bZ_2^{4\bZ}\oplus\bZ_2^{4\cdot\binom{\bZ}{2}}$}) & $\bZ_2$ ({\color{blue}$\bZ_2^3$}) &  $\bZ_2$ ({\color{blue}$\bZ_2^2$}) 
         \end{tabular}
\end{center}
Here the notation $\bZ_2^{2\bZ}$ means that we have a copy of $\bZ_2^2$ for each integer $i\in\bZ$, and similarly $\bZ_2^{4\cdot\binom{\bZ}{2}}$ means that we have $\bZ_2^{4}$ for each pair of integers satisfying $i<j$.

Much of this table is identical to the framed case, and we only remark about entries that are different.

For $k\ge2$, the only difference happens at $(d,k)=(1,2)$. There, we no longer have more general anyons in 3d, which requires a normal framing, but instead only bosons and fermions. As a consequence, the $\bZ$ (change of framing of $S^1\subset \bR^3$) becomes $\bZ_2$ (change of spin structure) for the cases with and without the $\bZ_2$ symmetry. These groups are already stable unlike their framed cousins.

The case when $k=1$ without the $\bZ_2$ is very similar to the framed case \emph{with} the $\bZ_2$. Recall that in the framed case, we have a balloon for each height $i$, and, when $d=2$, ``linked balloons'' for each pair $i<j$. There, what prevents the inner circle or torus from collapsing is the $\bZ_2$ holonomy (in fact, in the torus case, it is the same $q_M\in\bZ_2$ as in the last subsection). Now, it is the spin structure that does the job, with the inner circle/torus having a non-bounding spin structure. 

When we allow a $\bZ_2$ background field, we need to put these possibilities together. In the $d=1$ case, the inner circle can have a non-bounding spin structure, a non-trivial $\bZ_2$ holonomy, or both. This gives $\bZ_2\times \bZ_2$ at each height.

For $d=2$, there are more ways to prevent the inner surface $M_0$ from collapsing. It can either have a non-bounding spin structure, or, even with a bounding spin structure, the holonomy can still prevent it from collapsing---similar to the $d=1$ case now in more ways, as $M_0$ now is separating and has an interior. Using this fact, one can construct more invariants.

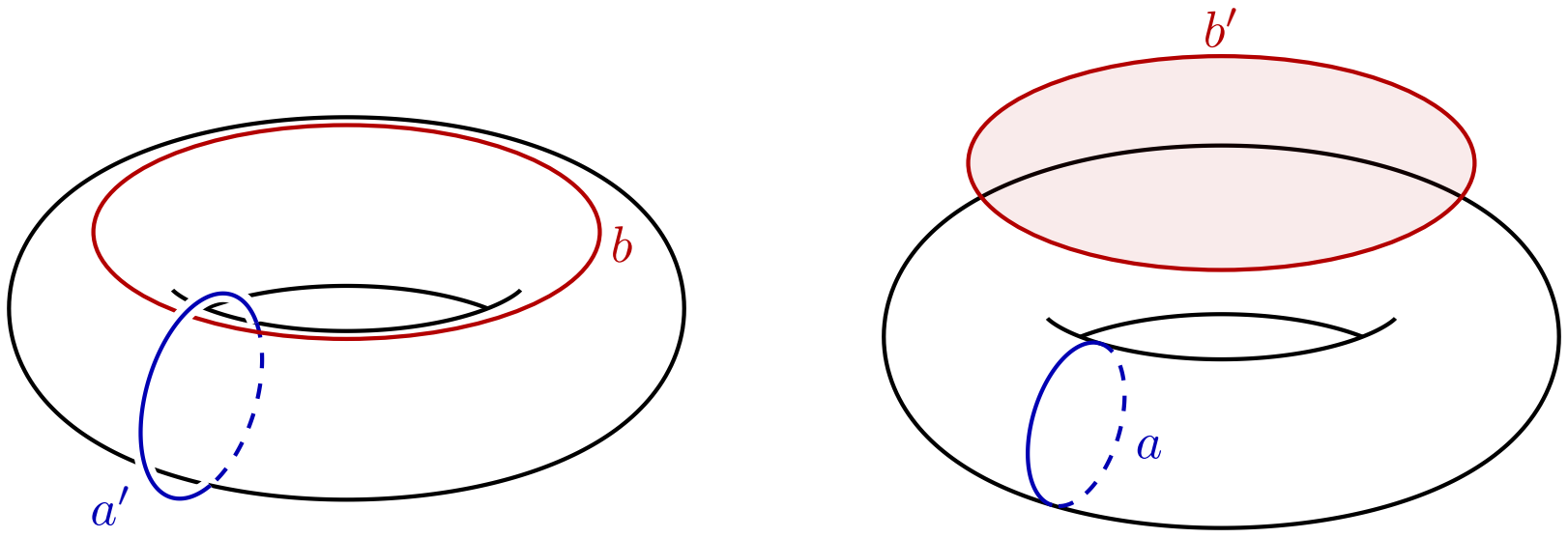
\begin{figure}[ht]
\centering
\def\RR{1.65}\def\rr{0.55}\def\ca{0.4226}\def\sa{0.9063}\def\q{2.1445}%
\def\outerc{plot[domain=0:357.5,samples=144,smooth cycle,variable=\u]
    ({(\RR+\rr*cos(atan(\q*sin(\u))))*cos(\u)},{\ca*(\RR+\rr*cos(atan(\q*sin(\u))))*sin(\u)+\sa*\rr*sin(atan(\q*sin(\u)))})}%
\def\innerc#1#2{plot[domain=#1:#2,samples=60,smooth,variable=\u]
    ({(\RR-\rr*cos(atan(\q*sin(\u))))*cos(\u)},{\ca*(\RR-\rr*cos(atan(\q*sin(\u))))*sin(\u)-\sa*\rr*sin(atan(\q*sin(\u)))})}%
\def\innercl#1#2{-- plot[domain=#1:#2,samples=60,smooth,variable=\u]
    ({(\RR-\rr*cos(atan(\q*sin(\u))))*cos(\u)},{\ca*(\RR-\rr*cos(atan(\q*sin(\u))))*sin(\u)-\sa*\rr*sin(atan(\q*sin(\u)))})}%
\def\torusregion{\outerc \innerc{47.30}{132.70} \innercl{227.30}{312.70} -- cycle}%
\def\torusoutline#1{\draw[#1] \outerc; \draw[#1] \innerc{199.55}{340.45}; \draw[#1] \innerc{47.30}{132.70};}%
\def\meridian#1#2{plot[domain=#2,samples=60,smooth,variable=\v]
    ({(\RR+#1*cos(\v))*cos(235)},{\ca*(\RR+#1*cos(\v))*sin(235)+\sa*#1*sin(\v)})}%
\subfloat[$\ell(b,a)=1$]{%
\begin{tikzpicture}[scale=1.05,lab/.style={font=\footnotesize,inner sep=1pt}]
  \torusoutline{thick}
  \draw[thick,blue!70!black,dashed] \meridian{0.69}{155.25:261.5};
  \draw[thick,red!70!black] (0,{\sa*\rr}) ellipse ({\RR} and {\ca*\RR});
  \draw[thick,blue!70!black,preaction={draw=white,line width=3.4pt}] \meridian{0.69}{-98.5:155.25};
  \node[lab,text=red!70!black,anchor=west] at (1.68,0.42) {$b$};
  \node[lab,text=blue!70!black,anchor=north east] at (-1.36,-1.12) {$a'$};
\end{tikzpicture}}
\hspace{1.2cm}
\subfloat[$\ell(a,b)=0$]{%
\begin{tikzpicture}[scale=1.05,lab/.style={font=\footnotesize,inner sep=1pt}]
  \torusoutline{thick}
  \draw[thick,blue!70!black,dashed] \meridian{0.55}{119.5:299.75};
  \draw[thick,blue!70!black] \meridian{0.55}{-60.25:119.5};
  \fill[red!70!black,opacity=0.08] (0,{\sa*(\rr+0.7)}) ellipse ({\RR} and {\ca*\RR});
  \draw[thick,red!70!black] (0,{\sa*(\rr+0.7)}) ellipse ({\RR} and {\ca*\RR});
  \node[lab,text=red!70!black,anchor=south] at (0,{\sa*(\rr+0.7)+\ca*\RR+0.02}) {$b'$};
  \node[lab,text=blue!70!black,anchor=west] at (-0.6,-0.72) {$a$};
\end{tikzpicture}}
\caption{Linking between the meridian $a$ and the longitude $b$ of a standard torus $T^2\subset\bR^3$, via their outward push-offs $a'$ and $b'$; dashed parts are hidden behind the torus. (a) The pushed-off meridian $a'$ encircles the tube and is linked once with $b$, so $\ell(b,a)=1$. (b) The pushed-off longitude $b'$ bounds a disk (shaded) above the torus that does not meet $a$, so $\ell(a,b)=0$. The self-linkings $\ell(a,a)$ and $\ell(b,b)$ vanish, as each cycle and its push-off are parallel.}
\label{fig:toruslink}
\end{figure}

For any $\bZ_2$-cycle $v$ on this surface, one can now push a representative of it outwards to leave $M_0$, and this defines an asymmetric linking number between two cycles $\ell(u,v)\in\bZ_2$ with $\ell(u,v)+\ell(v,u)$ being the intersection of them on $M$. When $M_0=T^2$, there is a choice of $a$ and $b$ cycles such that $\ell(a,a)=\ell(b,b)=\ell(a,b)=0$ while $\ell(b,a)=1$, as illustrated in Figure~\ref{fig:toruslink}.
Now, one can look at the Poincaré-dual of the $\bZ_2$ gauge field $A$, $\gamma_A$, and that of the spin structure $\gamma_s$,\footnote{For this purpose, one needs to choose an origin in the space of spin structures. The choice used is the one with $q(u)=0$ for any $u$ with zero self-linking.} and define a $2\times 2$ linking matrix between them. The four $\bZ_2$-valued entries turn out to be cobordism invariants: on an embedded cobordism $W^3\subset\bR^3\times[0,1]$ the extended $\bZ_2$ gauge field and spin structure have Poincaré duals which are relative surfaces in $W$, and the push-off of one of them along the positive normal of $W$ is disjoint from the other, so the linking numbers computed at the two ends of $W$ agree. They generate the $\bZ_2^4$ at each height. The holonomies and the values of $q_s$ along the $a$ and $b$ cycles on the torus representing the four generators are listed below, with $+$ and $-$ standing for trivial and non-trivial holonomy (or bounding and non-bounding spin structure)  along the cycle:
\begin{center}
\begin{tabular}{c|cc|cc|c}
 generator & $A(a)$ & $A(b)$ & $q_s(a)$ & $q_s(b)$ & non-zero entry of the linking matrix\\\hline
 $t_s$ & $+$ & $+$ & $-$ & $-$ & $\ell(\gamma_s,\gamma_s)$\\
 $t_{sa}$ & $+$ & $-$ & $-$ & $+$ & $\ell(\gamma_s,\gamma_A)$\\
 $t_{as}$ & $-$ & $+$ & $+$ & $-$ & $\ell(\gamma_A,\gamma_s)$\\
 $t_a$ & $-$ & $-$ & $+$ & $+$ & $\ell(\gamma_A,\gamma_A)$
\end{tabular}
\end{center}

Again one can have a Hopf-link-like configuration, but notice that, by bilinearity of the Whitehead product, a Hopf link whose components carry both a non-trivial spin structure and a $\bZ_2$-holonomy is cobordant to the sum of links in which each component carries only one of the two, and we still only have $\bZ_2^4$ for each pair of heights with $i<j$, generated by the four choices of a spin twist or a holonomy on each component.

Although we do not discuss the Pin$^\pm$ cases further (their groups for $d\le3$ are in Table~\ref{tab:structures} and \cite{Note}), one cautionary remark for the brave reader who wants to pursue this direction is that a Pin$^+$-structure on the normal bundle would give rise to a Pin$^-$-structure on the tangent bundle---a somewhat well-known caveat.

\section{Applications and discussions}\label{sec:applications}

We will conclude the paper with some discussions, including potential applications in physics and mathematics.

\subsection{Detecting phases in QFT and string theory}

The anyon spectrum is a strong invariant of a 3d gapped phase, and one can similarly use the spectrum of extended objects to better distinguish phases in 4d and higher.

Notice that we do not need the bulk theory to be gapped---it can have massless excitations like photons in the real world---we just want to look at defects whose world-volume theories are gapped, after decoupling the harmless center-of-mass motion. 

This condition suggests that the most interesting scenario to apply this approach is with non-supersymmetric defects, as they have a better chance of being gapped. The bulk theory can either have supersymmetry or not. When the bulk is supersymmetric, there will be Goldstinos for the broken bulk super-translation living on the worldvolume. One should decouple them and require the rest of the theory to be gapped. 

In other words, when we apply this to string theory, we should do the opposite of what one often does: instead of looking at BPS defects in a supersymmetric bulk to engineer SCFTs, we want to work with either non-supersymmetric defects (see e.g.~\cite{Sen:1999mg,Witten:1998cd} and, for more recent examples, \cite{Dierigl:2022reg,Debray:2023yrs,Kaidi:2023tqo,Kaidi:2024cbx}) or backgrounds that break supersymmetry on the worldvolume of defects.\footnote{A classification that conceptually resembles ours, but for branes in string and M-theory, which typically have gapless degrees of freedom on their worldvolume, has been studied by Sati and Schreiber \cite{Sati:2019nli,Sati:2021uhj,Sati:2025ucv}. It would be interesting to see whether the two classifications are related, e.g.~by a certain SUSY-breaking background.} 

One of the simplest examples is via the Scherk--Schwarz mechanism \cite{Scherk:1978ta,Scherk:1979zr}. Consider type-IIA string theory reduced on a small circle with the bounding spin structure, then all 32 supersymmetries will be broken. For a stack of D4-branes wrapping the circle, instead of reducing to the familiar 4d $\cN=4$ super-Yang--Mills theory, it becomes a non-supersymmetric theory that acquires a mass gap via confinement after decoupling the center-of-mass motion \cite{Witten:1998zw}.

Needless to say, these models without supersymmetry are the most realistic ones from the point of view of string phenomenology. Often, we restrict our attention to theories with supersymmetry that can protect various quantities from quantum corrections and make them computable. For the new ``order parameters'' given by the framing charges of extended operators, they are still protected even without supersymmetry, and can serve to characterize phases at low energy. 

\subsection{Bauer--Furuta invariant}

One motivation for us to expand upon the account in \cite[Sec.~3.5]{Gukov:2025dol} here is the desire to find a physical interpretation of the Bauer--Furuta invariant.

\subsubsection{Detecting the invariant}

Recall that, for a closed oriented 4-manifold $M_4$ with $b_1(M_4)=0$ and a spin$^c$ structure $\mathfrak s$, the Bauer--Furuta invariant \cite{BauerFuruta2004} is defined via the monopole map
\begin{equation}
    \mu:\quad (A,\Psi)\longmapsto \left(F^+_{A}-\sigma(\Psi),\ D_{A}\Psi\right),
\end{equation}
which sends a pair of an abelian connection $A$ (a 1-form after choosing a base point) and a positive-chirality spinor $\Psi$ to a self-dual 2-form and a negative-chirality spinor. Here $\sigma(\Psi)$ is a squaring map which for physicists is a familiar term proportional to $\bar\Psi\Gamma_{\mu\nu}\Psi$. After gauge fixing, the zero set of $\mu$ modulo a global $\U(1)$, which acts on $\Psi$ by a constant phase, is the Seiberg--Witten moduli space.

After restricting to finite-dimensional subspaces and one-point compactification, $\mu$ becomes a $\U(1)$-equivariant map between spheres, $S^{V}\to S^{W}$, whose equivariant stable homotopy class is independent of the choices. Here, 
\begin{equation}
    V-W\simeq \bC^{\,\mathrm{ind}_\bC D_A} \ominus\bR^{\,b_2^+(M_4)},
\end{equation}
 with 
\begin{equation}
\mathrm{ind}_\bC D_A=\tfrac{c_1(\mathfrak s)^2-\mathrm{sgn}(M_4)}{8}.
\end{equation} 
The class of this map
\begin{equation}
    \mathrm{BF}(M_4,\mathfrak s)\in \pi^{\U(1)}_{\mathrm{st}}\!\left(S^{V},S^{W}\right)
\end{equation}
is the Bauer--Furuta invariant. When the virtual dimension $d(M_4,\mathfrak{s})=2\,\mathrm{ind}_\bC D_A-b_2^+(M_4)-1$ of the moduli space vanishes and $b_2^+(M_4)>1$, the invariant recovers the Seiberg--Witten invariant.

This construction is very reminiscent of the defect--bulk coupling picture. Indeed, by the Pontryagin--Thom isomorphism, such a class BF$(M_4,\mathfrak s)$, after forgetting the $\U(1)$-equi\-vari\-ance, is the cobordism class of a stably framed manifold---the pre-image of $\mu$ over a regular value---$\widetilde{\mathcal M}$ of dimension $d(M_4,\mathfrak{s})+1$ (one more than the moduli space, as the $\U(1)$ is not divided out), and its class lies in the stable stem $\pi_{d(M_4,\mathfrak s)+1}(\bS)$ \cite{Bauer2004II,Kronheimer:2020}.

One can realize this via a defect coupled to bulk fields via the following procedure. First, we start with the path integral for the 4d $\cN=2$ monopole theory. The topologically twisted partition function will then be the Seiberg--Witten invariants \cite{Witten:1994cg}. Then, one can ``ungauge'' the path integral, by treating the quantum fields---$A$ after gauge fixing as well as $\Psi$---as classical backgrounds. In this infinite-dimensional space, $\widetilde{\mathcal M}$ becomes the sublocus where the Seiberg--Witten equations are satisfied and the action is minimized locally, and one can view it as a defect in this space. 

If one approximates the PDEs by algebraic ones $\widetilde{\mathcal M}=\bigcap_{i}\{f_i=0\}$ (similar to the finite-dimensional approximation used in the definition of the Bauer--Furuta invariants), then, assuming certain transversality, the normal bundle of $\widetilde{\mathcal M}$ is framed by the directions of ``steepest descent'' of the $f_i$'s.  
Therefore, one can consider various framed SPTs on $\widetilde{\mathcal M}$, and these can be used to detect the framed cobordism class of $\widetilde{\mathcal M}$. There are a couple of things to note:
\begin{itemize}
    \item The original path integral of the 4d theory does not give us a non-trivial SPT on $\widetilde{\mathcal M}$ (although it does detect the orientation of $\widetilde{\mathcal M}/\U(1)$ when it is a point via the fermion determinant \cite{Witten:1994cg}), and to detect the framed cobordism class of $\widetilde{\mathcal M}$, we are supposed to consider all possible framed SPTs on it. It would be unrealistic to expect this to be achieved by modifying the original path integral. Instead, one should just put these in ``by hand'' on $\widetilde{\mathcal M}$.
    \item The global U(1) can non-trivially act on $\widetilde{\mathcal M}$, which gives the U(1)-equivariant refinement. Naively, this falls into one of the scenarios that we didn't explore in any detail in Section~\ref{sec:symmetry} when we discuss incorporating symmetries, but one can simply ``not ungauge'' the U(1) in the path integral (e.g.~only treating $\Psi$ as classical), and then we have defects along $\widetilde{\mathcal M}/\U(1)$, with a twisted framing.\footnote{When the U(1) action is free, the framing of $\widetilde{\mathcal M}$ does not always descend to a framing of the quotient. It identifies $T\widetilde{\mathcal M}\oplus\underline{\bR}^{b_2^+(M_4)}$ with the trivial bundle $\underline{\bC}^{a}$, $a=\mathrm{ind}_\bC D_A$, on which the U(1) acts by phase rotations. On the quotient, $\underline{\bC}^{a}$ becomes $a$ copies of the line bundle $L$ associated with the circle bundle $\widetilde{\mathcal M}\to\widetilde{\mathcal M}/\U(1)$, which is in general not trivial, and the orbit direction gives one more trivial summand, so one has $T(\widetilde{\mathcal M}/\U(1))\oplus\underline{\bR}^{b_2^+(M_4)+1}\simeq a\,L$ with only an $L$-twisted framing in general. Notice that the twisted framing carries the same information as the $\U(1)$-equivariant framing of $\widetilde{\mathcal M}$, and therefore these are expected to be detected by either ``U(1)-equivariant framed SPTs''---a generalization of framed U(1)-SPTs allowing the U(1) to act on both the bulk spacetime and the defect worldvolume---on $\widetilde{\mathcal M}$, or SPTs for twisted framings on $\widetilde{\mathcal M}/\U(1)$. 
    } The SPTs on the defect for such twisted framings are still expected to detect the Bauer--Furuta invariant.
    \item At reducible connections with zero spinor field, the U(1) fixes the defect but acts on the bulk, and this falls into another case which we didn't discuss in Section~\ref{sec:symmetry}---when $G$ becomes a space-time symmetry in the bulk. In this case, one should consider framed U(1)-SPTs. Notice that this is also exactly  when the Bauer--Furuta invariants are not represented by any framed manifold \cite[Sec.~4]{Bauer2004II}.
    \item This interpretation extends directly to the family version of Bauer--Furuta invariants, as we will see later in examples. 
\end{itemize}

\subsubsection{Examples}

At lower degrees, the interesting Bauer--Furuta invariants come from $\eta$, $\eta^2$ and $\nu$ classes and therefore can be detected by the familiar invertible phases.\footnote{Notice that here $\eta\in\pi_1(\bS)$ is in the stable homotopy group (previously we used $\eta$ to denote the generator of the unstable $\pi_3(S^2)$), while $\nu\in\pi_3(\bS)$ is a generator in degree three and no longer stands for the normal bundle.} 

 For the K3 surface with the spin$^c$ structure given by the complex structure, the regular fiber $\widetilde{\mathcal M}$ is a circle with the Lie group framing, giving $\eta\in\pi_1(\bS)$. More generally, the framed bordism class of $\widetilde{\mathcal M}$ is $\eta$ for any almost complex 4-manifold with $b_1=0$, $b_2^+\equiv3\pmod4$ and an odd Seiberg--Witten invariant \cite{Bauer2004II}. 
 
 In our language, ungauging the $\U(1)$ turns each Seiberg--Witten solution into its $\U(1)$-orbit, a line defect, and $\eta$ says that it carries the non-bounding framing, which can be detected by the $(-1)^s$ theory. 
 
 The invariant is multiplicative under connected sums, $[\mu_{X_0\#X_1}]=[\mu_{X_0}]\wedge[\mu_{X_1}]$, so we can get $\eta^2$ and $\eta^3=12\nu$ in this way. They then can be detected respectively by the Arf theory and the gravitational Chern--Simons theory at level $k=\frac{1}{24}$.

For an example on the family version, consider an $S^1$ family of K3 surfaces twisted by the deck transformation of the spin structure, whose (non-equivariant) Bauer--Furuta invariant is $\eta^2$ \cite{Kronheimer:2020}. The defect now lives on $T^2=\widetilde{\mathcal M}\times S^1$, and it turns out to have a non-trivial Arf invariant (i.e.~with a periodic--periodic spin structure).

\subsubsection{Perspectives}

It might appear that the interpretation given here cannot be useful in making any predictions via quantum field theory, as the setting essentially becomes classical. However, we will attempt to argue the opposite: turning part of the quantum fields into classical/background ones might still be beneficial.

\paragraph{A classical advantage?} It has been observed that topological invariants coming from 4d $\cN=2$ theories often just reduce to the Seiberg--Witten invariants. However, if this observation is indeed universally true, it comes from quantum properties of the theory: as the partition function is invariant under RG flow, one can perform the computation at low energy, where an $\cN=2$ theory becomes a family of abelian gauge theories with BPS particles that sometimes become massless, while the Seiberg--Witten invariant is describing the simplest type of singularity with a U(1) coupled with a charged hypermultiplet.\footnote{ When multiple particles become massless simultaneously, it seems always possible to view it as a limit even though in the UV theory there is no such deformation parameter.}

As we do not have a path integral anymore in our interpretation of the Bauer--Furuta invariant, we are no longer suffering from the ``collapsing to SW'' problem. Therefore, a concrete prediction is that, for a theory whose quantum invariants associated with 4-manifolds can be captured by the Seiberg--Witten invariants, its homotopy refinement can contain information not visible to the Bauer--Furuta invariant. It would be interesting to pursue this direction further, and below we argue that the simplest class of theories to start with---abelian gauge theories with a zero-dimensional Higgs branch---unfortunately do not lead to new invariants.

\paragraph{A no-go for abelian theories.} In such cases, the moduli spaces are compact, and the monopole maps are proper, as the Weitzenb\"ock argument still applies. Therefore, we should look at a $\U(1)^r$ theory with hypermultiplets of full-rank square charge matrix $Q$ (a $\U(1)$ factor without charged matter makes the invariant vanish when $b_2^+>0$). In fact, we can first assume $\det Q=\pm1$.

However, the change of variables $B=Q^{\mathsf T}A$ turns the curvature equations into $F_B^+=Q^{\mathsf T}Q\,\sigma(\Psi)$, and the straight-line deformation of the positive definite matrix $Q^{\mathsf T}Q$ to the identity preserves compactness (the Weitzenb\"ock argument applies along the trajectory). Therefore, it gives a homotopy between the monopole map of the original theory and $r$ decoupled Seiberg--Witten systems (i.e.~the monopole map of $r$ disjoint copies of $M_4$) whose invariant is the external smash product of Bauer--Furuta invariants with $\U(1)^r$ acting factorwise \cite[Prop.~2.2]{Bauer2004II}. If $|\det Q|>1$, one gets $r$ decoupled Seiberg--Witten systems in $B$ but with restrictions for $c_1(B)$. In addition, there will be a finite subgroup of the original $\U(1)^r$ surviving. However, it acts trivially on the matter, and there is no way of using it for any refinements. These theories therefore give no new invariants of 4-manifolds.

\paragraph{Gluing by ungauging.} Nevertheless, such theories can be used to give a physics interpretation of the behavior of the Bauer--Furuta invariant under gluing. A disjoint union of 4-manifolds $X_1\sqcup X_2$ corresponds to stacking two defects, each with its own $\U(1)$ acting on the bulk, and its invariant is the smash product of the two individual ones, with $\U(1)^2$ acting factorwise \cite[Prop.~2.2]{Bauer2004II}. For a connected sum only the diagonal $\U(1)$ remains, while the other U(1)---becoming ``ungauged''---acts freely on the defect. The moduli space of $X_1\#X_2$---away from the reducibles---is then a circle bundle over the product of the two moduli spaces, with the gluing circle as fiber \cite{Witten:1994cg}. 

To give a concrete example, the moduli space $\widetilde{\mathcal M}$ for two disconnected K3 surfaces is the non-bounding $T^2$ with the free U(1)$\times$U(1) action. As $\widetilde{\mathcal M}/\U(1)^2$ is a point, the Seiberg--Witten (and hence Bauer--Furuta) invariant is 1, whereas the non-equivariant Bauer--Furuta invariant is $\eta^2$. Once the two copies are connected, the moduli space $\widetilde{\mathcal M}$ is unchanged, but now the Seiberg--Witten moduli space is $\widetilde{\mathcal M}/\U(1)\simeq S^1$, a non-bounding circle. Therefore, the Seiberg--Witten invariant is zero while the (U(1)-equivariant) Bauer--Furuta invariant becomes $\eta$.

Similarly, if we have $r$ summands, there are in total $r-1$ ungauged U(1)'s, and the fiber $T^{r-1}$ becomes bounding once $r>4$.

\paragraph{Generalizations.} The no-go theorem for the abelian theories above shows that, to have non-trivial generalizations that contain more information than the Bauer--Furuta invariant, one should consider more general theories.  For Lagrangian theories with positive-dimensional Higgs branches, the properness of the monopole map is the main issue (see e.g.~\cite{Haydys:2015,Taubes:2016voz} for the study in the case of U(1) theory with multiple spinors) and a flavor-equivariant version would be needed. Another interesting possibility is to see whether Argyres--Douglas theories with zero-dimensional Higgs branch can be used to define new invariants (cf.~\cite{Marino:1998tb,Marino:1998uy} for the sum rules from Argyres--Douglas points, and \cite{Feehan:2014gea,Feehan:2014gsa} for the mathematical side, via the cobordism of moduli spaces of $\SO(3)$ monopoles).

\subsection{Future directions}

We briefly mention a couple of other interesting future directions to pursue. 

\paragraph{Defects on lattices.} One natural continuation of this work is to construct more examples of the defects in quantum field theory or quantum gravity to test the classification, and one approach we didn't explore in this work is to utilize lattice constructions. In fact, extended objects with exotic statistics have been observed recently on lattices~\cite{Fidkowski:2021unr,Chen:2021xks,Feng:2025mdg},
and it would be interesting to see whether these are related to our classification. In the case of usual SPTs, it is those elements in the cobordism group coming from group cohomology that have the most straightforward lattice realizations, and it would be interesting to understand whether a similar phenomenon arises for the framed SPTs. 

\paragraph{Spin and statistics.} For particles, their spins determine their statistics. So far, for extended objects, we have been focusing on the ``spin'' part, and it would be interesting to understand whether there is a generalized version of the spin-statistics theorem. Without such a theorem, it would be prudent to assume that spin and statistics for higher-dimensional objects constrain each other but might not fully determine each other. This, along with the gapped condition, might serve to resolve some tension when comparing our work with those mentioned above on lattices. 

\medskip

To properly study this question and many related ones, one needs to supplement our defect-centric point of view with bulk physics, which we hope to pursue in future work.

\paragraph{Acknowledgment.} We thank Sergei Gukov, Po-Shen Hsin, and Niccol\`o Porciani for discussions. We also thank the audience at the 2026 workshop on ``Generalized Symmetries in HEP and CMP,'' where this work was first presented. The work of DP is supported by research grant 42125 from VILLUM FONDEN and the Simons Collaboration on ``New Structures in Low-dimensional Topology.'' This material is based upon work supported by the National Science Foundation under Grant No.~DMS-2424139, while DP was in residence at the Simons Laufer Mathematical Sciences Institute (SLMath) during the Fall 2026 semester. 

\providecommand{\doihref}[2]{\href{#1}{#2}}
\providecommand{\arxivfont}{\tt}

\bibliographystyle{JHEP} 
\bibliography{refs}

@article{Kondo:1964nea,
    author = "Kondo, J.",
    title = "{Resistance Minimum in Dilute Magnetic Alloys}",
    doi = "10.1143/PTP.32.37",
    journal = "Prog. Theor. Phys.",
    volume = "32",
    number = "1",
    pages = "37--49",
    year = "1964"
}

@article{PhysRevD.10.2445,
  title = {Confinement of quarks},
  author = {Wilson, Kenneth G.},
  journal = {Phys. Rev. D},
  volume = {10},
  issue = {8},
  pages = {2445--2459},
  numpages = {0},
  year = {1974},
  month = {Oct},
  publisher = {American Physical Society},
  doi = {10.1103/physrevd.10.2445},
  url = {https://link.aps.org/doi/10.1103/PhysRevD.10.2445}
}

@article{THOOFT19781,
title = {On the phase transition towards permanent quark confinement},
journal = {Nuclear Physics B},
volume = {138},
number = {1},
pages = {1-25},
year = {1978},
issn = {0550-3213},
doi = {10.1016/0550-3213(78)90153-0},
url = {https://www.sciencedirect.com/science/article/pii/0550321378901530},
author = {G. {'t Hooft}}
}

@article{Abrikosov:1956sx,
    author = "Abrikosov, A. A.",
    title = "{On the Magnetic Properties of Superconductors of the Second Group}",
    journal = "Sov. Phys. JETP",
    volume = "5",
    pages = "1174--1182",
    year = "1957"
}

@article{Nielsen:1973cs,
    author = "Nielsen, Holger Bech and Olesen, P.",
    editor = "Taylor, J. C.",
    title = "{Vortex Line Models for Dual Strings}",
    doi = "10.1016/0550-3213(73)90350-7",
    journal = "Nucl. Phys. B",
    volume = "61",
    pages = "45--61",
    year = "1973"
}

@incollection{gukov2008gauge,
  title={Gauge Theory, Ramification, And The Geometric {L}anglands Program},
  author={Gukov, Sergei and Witten, Edward},
  booktitle={Current Developments in Mathematics, 2006},
  volume={2006},
  pages={35--181},
  year = {2008},
  publisher={International Press of Boston}
}

@article{Gukov:2013zka,
    author = "Gukov, Sergei and Kapustin, Anton",
    title = "{Topological Quantum Field Theory, Nonlocal Operators, and Gapped Phases of Gauge Theories}",
    eprint = "1307.4793",
    archivePrefix = "arXiv",
    primaryClass = "hep-th",
    month = "7",
    year = {2013}
}

@article{Gukov:2025dol,
    author = "Gukov, Sergei and Hsin, Po-Shen and Pei, Du",
    title = "{Generalized Global Symmetries of $T[M]$ Theories: Part II}",
    eprint = "2511.13696",
    archivePrefix = "arXiv",
    primaryClass = "hep-th",
    month = "11",
    year = {2025}
}

@mastersthesis{porciani2023framing,
    author = "Porciani, Niccol{\`o}",
    title = "{Framing dependence of topological defects}",
    school = "Universit{\`a} di Pisa",
    year = "2023",
    note = "\url{https://etd.adm.unipi.it/t/etd-08232023-210632/}"
}

@misc{Note,
    author       = "{AI Coding Agents}",
    title        = "{Homotopy groups of finite-rank Thom spaces}",
    howpublished = "\url{https://du-pei-physics.github.io/finite-rank-thom/}",
    year         = "2026",
    note         = "AI-generated research note, supervised by D.~Pei and P.~Putrov"
}

@article{Gu:2009dr,
    author = "Gu, Zheng-Cheng and Wen, Xiao-Gang",
    title = "{Tensor-Entanglement-Filtering Renormalization Approach and Symmetry Protected Topological Order}",
    eprint = "0903.1069",
    archivePrefix = "arXiv",
    primaryClass = "cond-mat.str-el",
    doi = "10.1103/PhysRevB.80.155131",
    journal = "Phys. Rev. B",
    volume = "80",
    pages = "155131",
    year = "2009"
}

@article{fidkowski2011topological,
  title={Topological phases of fermions in one dimension},
  author={Fidkowski, Lukasz and Kitaev, Alexei},
  journal={Physical Review B—Condensed Matter and Materials Physics},
  volume={83},
  number={7},
  pages={075103},
  year = {2011},
  publisher={APS}
}

@article{Kapustin:2014tfa,
    author = "Kapustin, Anton",
    title = "{Symmetry Protected Topological Phases, Anomalies, and Cobordisms: Beyond Group Cohomology}",
    eprint = "1403.1467",
    archivePrefix = "arXiv",
    primaryClass = "cond-mat.str-el",
    month = "3",
    year = "2014"
}

@article{Kapustin:2014dxa,
    author = "Kapustin, Anton and Thorngren, Ryan and Turzillo, Alex and Wang, Zitao",
    title = "{Fermionic Symmetry Protected Topological Phases and Cobordisms}",
    eprint = "1406.7329",
    archivePrefix = "arXiv",
    primaryClass = "cond-mat.str-el",
    doi = {10.1007/jhep12(2015)052},
    journal = "JHEP",
    volume = "12",
    pages = "052",
    year = {2015}
}

@article{Freed:2016rqq,
    author = "Freed, Daniel S. and Hopkins, Michael J.",
    title = "{Reflection positivity and invertible topological phases}",
    eprint = "1604.06527",
    archivePrefix = "arXiv",
    primaryClass = "hep-th",
    doi = {10.2140/gt.2021.25.1165},
    journal = "Geom. Topol.",
    volume = "25",
    pages = "1165--1330",
    year = {2021}
}

@article{Yonekura:2018ufj,
    author = "Yonekura, Kazuya",
    title = "{On the cobordism classification of symmetry protected topological phases}",
    eprint = "1803.10796",
    archivePrefix = "arXiv",
    primaryClass = "hep-th",
    reportNumber = "IPMU-18-0040",
    doi = "10.1007/s00220-019-03439-y",
    journal = "Commun. Math. Phys.",
    volume = "368",
    number = "3",
    pages = "1121--1173",
    year = "2019"
}

@article{kervaire1956courbure,
    author = "Kervaire, Michel A.",
    title = "{Courbure int\'egrale g\'en\'eralis\'ee et homotopie}",
    journal = "Math. Ann.",
    volume = "131",
    pages = "219--252",
    year = "1956",
    doi = "10.1007/BF01342961"
}

@article{galatius2009homotopy,
    author = "Galatius, S{\o}ren and Madsen, Ib and Tillmann, Ulrike and Weiss, Michael",
    title = "{The homotopy type of the cobordism category}",
    journal = "Acta Math.",
    volume = "202",
    pages = "195--239",
    year = "2009",
    eprint = "math/0605249",
    archivePrefix = "arXiv",
    doi = "10.1007/s11511-009-0036-9"
}

@article{galatius2010monoids,
    author = "Galatius, S{\o}ren and Randal-Williams, Oscar",
    title = "{Monoids of moduli spaces of manifolds}",
    journal = "Geom. Topol.",
    volume = "14",
    pages = "1243--1302",
    year = "2010",
    eprint = "0905.2855",
    archivePrefix = "arXiv",
    primaryClass = "math.AT"
}

@article{randal2011embedded,
    author = "Randal-Williams, Oscar",
    title = "{Embedded cobordism categories and spaces of manifolds}",
    journal = "Int. Math. Res. Not.",
    volume = "2011",
    pages = "572--608",
    year = "2011",
    eprint = "0912.2505",
    archivePrefix = "arXiv",
    primaryClass = "math.AT"
}

@article{Vafa1988,
  author  = {Vafa, Cumrun},
  title   = {Toward Classification of Conformal Theories},
  journal = {Physics Letters B},
  volume  = {206},
  number  = {2},
  pages   = {421--426},
  year    = {1988},
  doi     = {10.1016/0370-2693(88)91603-6},
}

@article{Adams1966,
  author  = {Adams, J. F.},
  title   = {On the groups $J(X)$. IV},
  journal = {Topology},
  volume  = {5},
  number  = {1},
  pages   = {21--71},
  year    = {1966},
  doi     = {10.1016/0040-9383(66)90004-8}
}

@article{WittenJones,
author = {Edward Witten},
title = {{Quantum field theory and the Jones polynomial}},
volume = {121},
journal = {Communications in Mathematical Physics},
number = {3},
publisher = {Springer},
pages = {351 -- 399},
year = {1989}
}

@article{Atiyah1990Framings,
  author  = {Atiyah, M. F.},
  title   = {On framings of 3-manifolds},
  journal = {Topology},
  volume  = {29},
  number  = {1},
  pages   = {1--7},
  year    = {1990},
  doi     = {10.1016/0040-9383(90)90021-B}
}

@article{KirbyMelvin1999,
  author  = {Kirby, Rob and Melvin, Paul},
  title   = {Canonical framings for 3-manifolds},
  journal = {Turkish Journal of Mathematics},
  volume  = {23},
  number  = {1},
  pages   = {89--115},
  year    = {1999},
  eprint  = {math/9903056},
  archivePrefix = {arXiv},
  primaryClass  = {math.GT}
}

@article{Witten:1996hc,
    author = "Witten, Edward",
    title = "{Five-brane effective action in $M$-theory}",
    eprint = "hep-th/9610234",
    archivePrefix = "arXiv",
    reportNumber = "IASSNS-HEP-96-101",
    doi = "10.1016/S0393-0440(97)80160-X",
    journal = "J. Geom. Phys.",
    volume = "22",
    pages = "103--133",
    year = "1997"
}

@article{Witten:1998wy,
    author = "Witten, Edward",
    title = "{AdS/CFT correspondence and topological field theory}",
    eprint = "hep-th/9812012",
    archivePrefix = "arXiv",
    reportNumber = "IASSNS-HEP-98-96",
    doi = "10.1088/1126-6708/1998/12/012",
    journal = "JHEP",
    volume = "12",
    pages = "012",
    year = "1998"
}

@article{WITTEN1982324,
title = {An SU(2) anomaly},
journal = {Physics Letters B},
volume = {117},
number = {5},
pages = {324-328},
year = {1982},
issn = {0370-2693},
doi = {https://doi.org/10.1016/0370-2693(82)90728-6},
url = {https://www.sciencedirect.com/science/article/pii/0370269382907286},
author = {Edward Witten}
}

@article{ELITZUR1984205,
title = {Non perturbative anomalies in higher dimensions},
journal = {Nuclear Physics B},
volume = {243},
number = {2},
pages = {205-211},
year = {1984},
issn = {0550-3213},
doi = {https://doi.org/10.1016/0550-3213(84)90024-5},
url = {https://www.sciencedirect.com/science/article/pii/0550321384900245},
author = {S. Elitzur and V.P. Nair}
}

@article{Steer1976,
  author  = {Steer, Brian},
  title   = {Orbits and the homotopy class of a compactification of a classical map},
  journal = {Topology},
  volume  = {15},
  number  = {4},
  pages   = {383--393},
  year    = {1976},
  doi     = {10.1016/0040-9383(76)90032-X}
}

@article{Wood1976,
  author  = {Wood, R. M. W.},
  title   = {Framing the exceptional Lie group $G_2$},
  journal = {Topology},
  volume  = {15},
  number  = {4},
  pages   = {303--320},
  year    = {1976},
  doi     = {10.1016/0040-9383(76)90023-9}
}

@article{Gukov:2020btk,
    author = "Gukov, Sergei and Hsin, Po-Shen and Pei, Du",
    title = "{Generalized global symmetries of $T[M]$ theories. Part I}",
    eprint = "2010.15890",
    archivePrefix = "arXiv",
    primaryClass = "hep-th",
    reportNumber = "CALT-TH-2020-045",
    doi = {10.1007/jhep04(2021)232},
    journal = "JHEP",
    volume = "04",
    pages = "232",
    year = {2021}
}

@book{Whitehead1978,
  author    = {Whitehead, George W.},
  title     = {Elements of Homotopy Theory},
  series    = {Graduate Texts in Mathematics},
  volume    = {61},
  publisher = {Springer-Verlag},
  address   = {New York},
  year      = {1978},
  isbn      = {0-387-90336-4},
  doi       = {10.1007/978-1-4612-6318-0}
}

@incollection{Arkowitz1995CoHSpaces,
  author    = {Arkowitz, Martin},
  title     = {Co-{H}-Spaces},
  booktitle = {Handbook of Algebraic Topology},
  editor    = {James, I. M.},
  chapter   = {23},
  pages     = {1143--1173},
  publisher = {North-Holland},
  address   = {Amsterdam},
  year      = {1995},
  doi       = {10.1016/B978-044481779-2/50024-9}
}

@book{BuoncristianoRourkeSanderson1976,
  author    = {Buoncristiano, S. and Rourke, C. P. and Sanderson, B. J.},
  title     = {A Geometric Approach to Homology Theory},
  series    = {London Mathematical Society Lecture Note Series},
  volume    = {18},
  publisher = {Cambridge University Press},
  address   = {Cambridge},
  year      = {1976},
  doi       = {10.1017/CBO9780511662669}
}

@article{Liulevicius1963Theorem,
  author  = {Liulevicius, Arunas},
  title   = {A Theorem in Homological Algebra and Stable
             Homotopy of Projective Spaces},
  journal = {Transactions of the American Mathematical Society},
  volume  = {109},
  number  = {3},
  pages   = {540--552},
  year    = {1963},
  month   = dec
}

@article{Thom1954,
  author  = {Thom, Ren{\'e}},
  title   = {Quelques propri{\'e}t{\'e}s globales des
             vari{\'e}t{\'e}s diff{\'e}rentiables},
  journal = {Commentarii Mathematici Helvetici},
  volume  = {28},
  number  = {1},
  pages   = {17--86},
  year    = {1954},
  doi     = {10.1007/BF02566923},
  url     = {https://webhomes.maths.ed.ac.uk/~v1ranick/papers/thomcob.pdf}
}

@book{Stong1968,
  author    = {Robert E. Stong},
  title     = {Notes on Cobordism Theory},
  series    = {Mathematical Notes},
  volume    = {7},
  publisher = {Princeton University Press},
  address   = {Princeton, NJ},
  year      = {1968},
  note      = {Chapter II, pp. 14--26}
}

@article{Lashof1963,
  author  = {Richard K. Lashof},
  title   = {Poincar{\'e} Duality and Cobordism},
  journal = {Transactions of the American Mathematical Society},
  volume  = {109},
  number  = {2},
  pages   = {257--277},
  year    = {1963},
  doi     = {10.1090/S0002-9947-1963-0156357-4}
}

@incollection{GuillouMarin1986,
  author    = {Guillou, Lucien and Marin, Alexis},
  title     = {Une extension d'un th{\'e}or{\`e}me de
               {Rohlin} sur la signature},
  booktitle = {{\`A} la recherche de la topologie perdue},
  editor    = {Guillou, Lucien and Marin, Alexis},
  series    = {Progress in Mathematics},
  volume    = {62},
  pages     = {97--118},
  publisher = {Birkh{\"a}user},
  address   = {Boston},
  year      = {1986}
}

@incollection{KirbyTaylor1990,
  author    = {Kirby, Robion C. and Taylor, Laurence R.},
  title     = {{Pin} structures on low-dimensional manifolds},
  booktitle = {Geometry of Low-Dimensional Manifolds, 2},
  editor    = {Donaldson, S. K. and Thomas, C. B.},
  series    = {London Mathematical Society Lecture Note Series},
  volume    = {151},
  pages     = {177--242},
  publisher = {Cambridge University Press},
  year      = {1990}
}

@inproceedings{Sen:1999mg,
    author = "Sen, Ashoke",
    title = "{Non-{BPS} states and branes in string theory}",
    booktitle = "{Advanced School on Supersymmetry in the Theories of Fields, Strings and Branes}",
    eprint = "hep-th/9904207",
    archivePrefix = "arXiv",
    reportNumber = "MRI-PHY-P990411",
    pages = "187--234",
    month = "1",
    year = "1999"
}

@article{Witten:1998cd,
    author = "Witten, Edward",
    title = "{D-branes and K-theory}",
    eprint = "hep-th/9810188",
    archivePrefix = "arXiv",
    reportNumber = "IASSNS-HEP-98-82",
    doi = "10.1088/1126-6708/1998/12/019",
    journal = "JHEP",
    volume = "12",
    pages = "019",
    year = "1998"
}

@article{Dierigl:2022reg,
    author = "Dierigl, Markus and Heckman, Jonathan J. and Montero, Miguel and Torres, Ethan",
    title = "{IIB string theory explored: Reflection 7-branes}",
    eprint = "2212.05077",
    archivePrefix = "arXiv",
    primaryClass = "hep-th",
    reportNumber = "LMU-ASC 31/22",
    doi = "10.1103/PhysRevD.107.086015",
    journal = "Phys. Rev. D",
    volume = "107",
    number = "8",
    pages = "086015",
    year = "2023"
}

@article{Debray:2023yrs,
    author = "Debray, Arun and Dierigl, Markus and Heckman, Jonathan J. and Montero, Miguel",
    title = "{The Chronicles of IIBordia: Dualities, Bordisms, and the Swampland}",
    eprint = "2302.00007",
    archivePrefix = "arXiv",
    primaryClass = "hep-th",
    reportNumber = "LMU-ASC 06/23, IFT-UAM/CSIC-23-7",
    doi = "10.4310/ATMP.241028224804",
    journal = "Adv. Theor. Math. Phys.",
    volume = "28",
    number = "3",
    pages = "805--1025",
    year = "2024"
}

@article{Kaidi:2023tqo,
    author = "Kaidi, Justin and Ohmori, Kantaro and Tachikawa, Yuji and Yonekura, Kazuya",
    title = "{Nonsupersymmetric Heterotic Branes}",
    eprint = "2303.17623",
    archivePrefix = "arXiv",
    primaryClass = "hep-th",
    doi = "10.1103/PhysRevLett.131.121601",
    journal = "Phys. Rev. Lett.",
    volume = "131",
    number = "12",
    pages = "121601",
    year = "2023"
}

@article{Kaidi:2024cbx,
    author = "Kaidi, Justin and Tachikawa, Yuji and Yonekura, Kazuya",
    title = "{On non-supersymmetric heterotic branes}",
    eprint = "2411.04344",
    archivePrefix = "arXiv",
    primaryClass = "hep-th",
    reportNumber = "TU-1248, KYUSHU-HET-294",
    doi = "10.1007/JHEP03(2025)211",
    journal = "JHEP",
    volume = "03",
    pages = "211",
    year = "2025"
}

@article{Sati:2019nli,
    author = "Sati, Hisham and Schreiber, Urs",
    title = "{Differential Cohomotopy implies intersecting brane observables via configuration spaces and chord diagrams}",
    eprint = "1912.10425",
    archivePrefix = "arXiv",
    primaryClass = "hep-th",
    doi = "10.4310/ATMP.2022.v26.n4.a4",
    journal = "Adv. Theor. Math. Phys.",
    volume = "26",
    number = "4",
    pages = "957--1051",
    year = "2022"
}

@article{Sati:2021uhj,
    author = "Sati, Hisham and Schreiber, Urs",
    title = "{M/F-theory as Mf-theory}",
    eprint = "2103.01877",
    archivePrefix = "arXiv",
    primaryClass = "hep-th",
    doi = "10.1142/S0129055X23500289",
    journal = "Rev. Math. Phys.",
    volume = "35",
    number = "10",
    pages = "2350028",
    year = "2023"
}

@article{Sati:2025ucv,
    author = "Sati, Hisham and Schreiber, Urs",
    title = "{Engineering of anyons on M5-probes via flux quantization}",
    eprint = "2501.17927",
    archivePrefix = "arXiv",
    primaryClass = "hep-th",
    doi = "10.21468/SciPostPhysLectNotes.107",
    journal = "SciPost Phys. Lect. Notes",
    volume = "107",
    pages = "1",
    year = "2025"
}

@article{Scherk:1978ta,
    author = "Scherk, Joel and Schwarz, John H.",
    title = "{Spontaneous Breaking of Supersymmetry Through Dimensional Reduction}",
    reportNumber = "LPTENS 78/28",
    doi = "10.1016/0370-2693(79)90425-8",
    journal = "Phys. Lett. B",
    volume = "82",
    pages = "60--64",
    year = "1979"
}

@article{Scherk:1979zr,
    author = "Scherk, Joel and Schwarz, John H.",
    title = "{How to Get Masses from Extra Dimensions}",
    reportNumber = "LPTENS-79-2",
    doi = "10.1016/0550-3213(79)90592-3",
    journal = "Nucl. Phys. B",
    volume = "153",
    pages = "61--88",
    year = "1979"
}

@article{Witten:1998zw,
    author = "Witten, Edward",
    title = "{Anti-de Sitter space, thermal phase transition, and confinement in gauge theories}",
    eprint = "hep-th/9803131",
    archivePrefix = "arXiv",
    reportNumber = "IASSNS-HEP-98-21",
    doi = "10.4310/ATMP.1998.v2.n3.a3",
    journal = "Adv. Theor. Math. Phys.",
    volume = "2",
    pages = "505--532",
    year = "1998"
}

@article{BauerFuruta2004,
    author = "Bauer, Stefan and Furuta, Mikio",
    title = "{A stable cohomotopy refinement of Seiberg--Witten invariants: I}",
    eprint = "math/0204340",
    archivePrefix = "arXiv",
    primaryClass = "math.DG",
    doi = "10.1007/s00222-003-0288-5",
    journal = "Invent. Math.",
    volume = "155",
    number = "1",
    pages = "1--19",
    year = "2004"
}

@article{Bauer2004II,
    author = "Bauer, Stefan",
    title = "{A stable cohomotopy refinement of Seiberg--Witten invariants: II}",
    eprint = "math/0204267",
    archivePrefix = "arXiv",
    doi = "10.1007/s00222-003-0289-4",
    journal = "Invent. Math.",
    volume = "155",
    number = "1",
    pages = "21--40",
    year = "2004"
}

@article{Kronheimer:2020,
    author = "Kronheimer, Peter B. and Mrowka, Tomasz S.",
    title = "{The Dehn twist on a sum of two {K3} surfaces}",
    eprint = "2001.08771",
    archivePrefix = "arXiv",
    doi = "10.4310/MRL.2020.v27.n6.a8",
    journal = "Math. Res. Lett.",
    volume = "27",
    number = "6",
    pages = "1767--1783",
    year = "2020"
}

@article{Witten:1994cg,
    author = "Witten, Edward",
    title = "{Monopoles and four manifolds}",
    eprint = "hep-th/9411102",
    archivePrefix = "arXiv",
    reportNumber = "IASSNS-HEP-94-96",
    doi = "10.4310/MRL.1994.v1.n6.a13",
    journal = "Math. Res. Lett.",
    volume = "1",
    pages = "769--796",
    year = "1994"
}

@article{Haydys:2015,
    author = "Haydys, Andriy and Walpuski, Thomas",
    title = "{A compactness theorem for the Seiberg--Witten equation with multiple spinors in dimension three}",
    eprint = "1406.5683",
    archivePrefix = "arXiv",
    doi = "10.1007/s00039-015-0346-3",
    journal = "Geom. Funct. Anal.",
    volume = "25",
    pages = "1799--1821",
    year = "2015"
}

@article{Taubes:2016voz,
    author = "Taubes, Clifford Henry",
    title = "{On the behavior of sequences of solutions to U(1) Seiberg-Witten systems in dimension 4}",
    eprint = "1610.07163",
    archivePrefix = "arXiv",
    primaryClass = "math.DG",
    month = "10",
    year = "2016"
}

@article{Marino:1998tb,
    author = "Mari{\~n}o, Marcos and Moore, Gregory W. and Peradze, Grigor",
    title = "{Superconformal invariance and the geography of four-manifolds}",
    eprint = "hep-th/9812055",
    archivePrefix = "arXiv",
    reportNumber = "YCTP-P26-98",
    doi = "10.1007/s002200050694",
    journal = "Commun. Math. Phys.",
    volume = "205",
    pages = "691--735",
    year = "1999"
}

@article{Marino:1998uy,
    author = "Mari{\~n}o, Marcos and Moore, Gregory W. and Peradze, Grigor",
    title = "{Four-manifold geography and superconformal symmetry}",
    eprint = "math/9812042",
    archivePrefix = "arXiv",
    reportNumber = "YCTP-P30-98",
    month = "12",
    year = "1998"
}

@article{Feehan:2014gea,
    author = "Feehan, Paul M. N. and Leness, Thomas G.",
    title = "{The SO(3) monopole cobordism and superconformal simple type}",
    eprint = "1408.5307",
    archivePrefix = "arXiv",
    primaryClass = "math.DG",
    doi = "10.1016/j.aim.2019.106817",
    journal = "Adv. Math.",
    volume = "356",
    pages = "106817",
    year = "2019"
}

@article{Feehan:2014gsa,
    author = "Feehan, Paul M. N. and Leness, Thomas G.",
    title = "{Superconformal simple type and Witten's conjecture}",
    eprint = "1408.5085",
    archivePrefix = "arXiv",
    primaryClass = "math.DG",
    doi = "10.1016/j.aim.2019.106821",
    journal = "Adv. Math.",
    volume = "356",
    pages = "106821",
    year = "2019"
}

@article{Fidkowski:2021unr,
    author = "Fidkowski, Lukasz and Haah, Jeongwan and Hastings, Matthew B.",
    title = "{Gravitational anomaly of (3+1)-dimensional {$\mathbb{Z}_2$} toric code with fermionic charges and fermionic loop self-statistics}",
    eprint = "2110.14654",
    archivePrefix = "arXiv",
    primaryClass = "cond-mat.str-el",
    doi = "10.1103/PhysRevB.106.165135",
    journal = "Phys. Rev. B",
    volume = "106",
    number = "16",
    pages = "165135",
    year = "2022"
}

@article{Chen:2021xks,
    author = "Chen, Yu-An and Hsin, Po-Shen",
    title = "{Exactly solvable lattice Hamiltonians and gravitational anomalies}",
    eprint = "2110.14644",
    archivePrefix = "arXiv",
    primaryClass = "cond-mat.str-el",
    doi = "10.21468/SciPostPhys.14.5.089",
    journal = "SciPost Phys.",
    volume = "14",
    number = "5",
    pages = "089",
    year = "2023"
}

@article{Feng:2025mdg,
    author = "Feng, Yitao and Xue, Hanyu and Li, Yuyang and Cheng, Meng and Kobayashi, Ryohei and Hsin, Po-Shen and Chen, Yu-An",
    title = "{Anyonic Membranes and Pontryagin Statistics}",
    eprint = "2509.14314",
    archivePrefix = "arXiv",
    primaryClass = "quant-ph",
    doi = "10.1103/4jww-6b6t",
    journal = "Phys. Rev. Lett.",
    volume = "136",
    number = "8",
    pages = "086601",
    year = "2026"
}

\end{document}